\documentclass[a4paper,11pt]{article}
\pdfoutput=1 

\usepackage{jheppub}
\usepackage{subcaption}
\usepackage{float}
\usepackage{amsmath}
\usepackage{placeins}

\usepackage{amsmath,amsfonts,amssymb}
\usepackage{comment}
\usepackage{xcolor}
\usepackage{bm}

\newcommand{\be}{\begin{equation}}
\newcommand{\ee}{\end{equation}}
\newcommand{\beq}{\begin{equation}}
\newcommand{\eeq}{\end{equation}}
\newcommand{\beqa}{\begin{eqnarray}}
\newcommand{\eeqa}{\end{eqnarray}}

\newcommand{\bear}{\begin{eqnarray}}
\newcommand{\eear}{\end{eqnarray}}
\newcommand{\fig}[1]{{Fig.~\ref{#1}}}

\newcommand{\del}{\partial}

\newcommand{\Geff}{G_{\rm eff}}
\newcommand{\Msp}{M_{\rm sp}}
\newcommand{\ellsp}{\ell_{\rm sp}}
\newcommand{\MPlanck}{M_{\rm Planck}}
\newcommand{\ellPlanck}{\ell_{\rm Planck}}

\newcommand{\Vol}{\mathrm{Vol}}
\newcommand{\diag}{\operatorname{diag}}
\newcommand{\sac}{\, , \qquad}

\title{Gravitational Collapse at the Boundary}

\author[a,b,c]{David~Mateos,}
\author[b,c,d]{Alexandre~Serantes,}
\author[b,c]{Pau Sol\'e-Vilar\'o}

\affiliation[a]{Instituci\'o Catalana de Recerca i Estudis Avan\c cats (ICREA), Passeig Llu\'\i s Companys 23,  \\ \mbox{ES-08010}, Barcelona, Spain.}
\affiliation[b]{Departament de F\'\i sica Qu\`antica i Astrof\'\i sica,  Universitat de Barcelona, Mart\'\i\  i Franqu\`es 1, 
\mbox{ES-08028}, Barcelona, Spain.}
\affiliation[c]{Institut de Ci\`encies del Cosmos (ICC),  Universitat de Barcelona, Mart\'\i\  i Franqu\`es 1, 
\mbox{ES-08028}, Barcelona, Spain.}
\affiliation[d]{Department of Physics and Astronomy, Ghent University, 9000 Ghent, Belgium}

\emailAdd{dmateos@fqa.ub.edu}
\emailAdd{alexandre.serantesrubianes@ugent.be}
\emailAdd{pau.sole@fqa.ub.edu}

\abstract{Holography has provided valuable insights into the time evolution of strongly coupled gauge theories in fixed spacetimes. Here we extend this framework to dynamical spacetimes and use it to study gravitational collapse. To make the problem tractable, we approximate the boundary stress tensor by that of an ideal  fluid, thereby decoupling the four- and five-dimensional gravitational problems. This allows us to solve for the boundary dynamics independently of the bulk and follow the formation of a boundary black hole through gravitational collapse. We then reconstruct the dual bulk geometry using the fluid/gravity correspondence and show that the collapse is holographically encoded in the dynamical formation of a black funnel. Consequently, the area density of the bulk event horizon develops a divergence at the boundary horizon, even when the gradient expansion is parametrically controlled. We compare this divergence with that of entanglement entropy. In contrast, the area density of the bulk apparent horizon correctly reproduces the thermodynamic entropy density of the boundary fluid outside the black hole. 
Finally, we provide a geometrical explanation for why the formation of black droplets cannot be captured within the regime of validity of our fluid/gravity construction.
}

\begin{document} 
\maketitle

\section{Introduction and summary}
\label{intro}
Holography relates the quantum-mechanical dynamics of a strongly coupled four-dimensional (4D) gauge theory to classical gravitational dynamics in a five-dimensional (5D) asymptotically anti-de Sitter (AdS) spacetime. We will refer to the 4D metric on which the gauge theory is formulated as the ``boundary metric'' and to the 5D metric as the ``bulk metric''.

In most applications of holography, the boundary metric is taken to be non-dynamical. This includes applications to QCD and heavy-ion physics \cite{mateos2007string,Casalderrey-Solana:2011dxg,DeWolfe:2013cua,Ammon:2015wua,Busza:2018rrf} and to condensed matter physics \cite{Hartnoll:2009sz,McGreevy:2009xe,Hartnoll:2016apf,Zaanen:2015oix,Nastase:2017cxp}, typically on flat backgrounds, as well as studies of strongly coupled gauge theories in fixed black hole spacetimes \cite{Marolf:2013ioa} and cosmological backgrounds \cite{Koyama:2001rf,Marolf:2010tg,Maldacena:2012xp,Fischler:2013fba,Buchel:2016cbj,Buchel:2017pto,Chesler:2020exl,CasalderreySolana:2020vls}. In all these cases, the boundary metric affects the dynamics of the gauge theory but does not respond to it.

Despite its successes, this framework is insufficient when the boundary metric itself becomes dynamical, as is relevant for phenomena such as phase transitions in the early Universe, neutron-star mergers, inflation, reheating and, in particular, gravitational collapse. The latter is the focus of this paper. We work in the regime of semiclassical gravity, in which the gauge theory remains quantum mechanical while the metric obeys the classical Einstein equations sourced by the expectation value of the renormalised gauge-theory stress tensor:
\be
R_{\mu\nu}-\frac{1}{2}R \, g_{\mu\nu}
=
8\pi G\,\langle T_{\mu\nu}\rangle\,.
\label{eq:semiclassical}
\ee
All quantities appearing in this equation, including Newton's constant $G$, are 4D boundary quantities. For the large-$N$ theory considered here, the ultraviolet cutoff of this semiclassical description is the species scale $\ell_{\rm sp}$, discussed in Sec.~\ref{sec:dynamical-boundary}.

Within holography, this regime has been approached in several
ways: by introducing branes in the bulk, corresponding to a
UV cutoff in the gauge theory
\cite{Randall:1999vf,csaki1999cosmology,cline1999cosmological,kehagias1999mirage,
Emparan:1999wa,Chamblin:1999by,csaki2000cosmology,gubser2001ads,Emparan:1999fd,
dvali2000metastable,Emparan:2000rs,karch2001locally,
kiritsis2005holography,dong2012frw,Emparan:2020znc},
by considering predetermined bulk solutions
\cite{Apostolopoulos:2008ru,erdmenger2011holographic,
banerjee2013generalized}, or by restricting to constant-curvature
boundary geometries \cite{ghosh2020back}.

The holographic description of black holes coupled to a conformal field theory (CFT) has been extensively explored in AdS braneworlds, both in connection with Hawking evaporation \cite{Tanaka:2002rb,Emparan:2002px,Emparan:2002jp} and with the existence of large, static black holes localised on the brane \cite{Fitzpatrick:2006cd,Figueras:2011gd}. The formation of black holes through gravitational collapse in a braneworld setting was studied numerically in \cite{Wang:2016nqi}, where the full five-dimensional gravitational dynamics was evolved in the presence of a classical scalar field confined to a Randall--Sundrum brane. Of particular relevance to our work is the subsequent study of \cite{Emparan:2023dxm}, in which the gravitational collapse of holographic matter and black-hole evaporation were investigated using a braneworld construction and a large-$D$ effective theory of bulk gravity. The authors showed how the formation of a black hole on the brane is holographically encoded in the evolution of a bulk horizon that eventually reaches the brane.

Here we instead follow the approach introduced in \cite{Compere:2008us} (see also \cite{Ishibashi:2023luz,Ishibashi:2024fnm}), in which suitable boundary terms are added to the 5D gravitational action to promote the boundary metric to a dynamical field. The boundary metric obeys the semiclassical Einstein equations sourced by the holographic stress tensor. In its fully coupled formulation, this approach requires evolving the boundary and bulk geometries simultaneously and self-consistently. Two important features distinguish our formulation from the standard Randall--Sundrum construction: gravity on the boundary is not induced by the CFT, and no explicit near-boundary cutoff is introduced in the bulk. The former distinction has important implications for the holographic interpretation of black-hole entropy, as discussed in Sec.~\ref{sec:entanglement}. An explicit near-boundary regulator will nevertheless enter in Secs.~\ref{sec:entanglement} and \ref{sec:funnels} when we discuss the ultraviolet divergences of the entanglement entropy and of the area of boundary-anchored marginally outer trapped surfaces (MOTSs), respectively.

The complexity of solving the coupled 4D--5D gravitational problem with mixed boundary conditions has so far restricted this framework to highly symmetric settings, such as Friedmann--Lema\^itre--Robertson--Walker (FLRW) cosmology \cite{ecker2022holographic} and reheating \cite{ecker2023dynamical}. Extending this framework to inhomogeneous processes such as gravitational collapse remains a major challenge.

In this paper we address this challenge by introducing several simplifying assumptions that render the problem tractable. This allows us to extend the framework of \cite{ecker2022holographic} to an inhomogeneous, spherically symmetric boundary geometry and to follow the formation of a boundary black hole through gravitational collapse. Our approach complements that of \cite{Emparan:2023dxm} by exploiting a different approximation scheme and working directly with dynamical gravity at the conformal boundary. Our most important assumption is that the boundary stress tensor is well approximated by that of a fluid. This leads to two major simplifications.

First, it decouples the boundary dynamics from the bulk. The boundary metric and stress tensor can then be evolved as a closed system of Einstein and hydrodynamic equations. For this evolution we adopt the Misner--Sharp formulation \cite{misner1964relativistic}, extensively used in studies of primordial black-hole (PBH) formation \cite{Escriva:2019nsa,Escriva:2022duf}. Second, once the boundary metric and stress tensor are known, the fluid/gravity correspondence \cite{Bhattacharyya:2007vjd,Rangamani:2009xk,Hubeny:2011hd} allows us to reconstruct the dual bulk geometry perturbatively in boundary derivatives.

From an effective-field-theory viewpoint, two distinct expansions underlie our construction: that of semiclassical gravity, which compares the species scale with the characteristic curvature length of the boundary geometry, and that of hydrodynamics, which compares the local thermal length with the characteristic length scales over which the boundary fields vary. Once a boundary black hole forms, its areal radius $R_{\rm BH}$ provides a natural macroscopic scale. Parametric control of the two expansions corresponds to the limits
\begin{equation}
R_{\rm BH}/\ell_{\rm sp}\rightarrow\infty\,,
\qquad
R_{\rm BH}T_\infty\rightarrow\infty\,,
\end{equation}
where $T_\infty$ is the asymptotic temperature of the ambient plasma at the time of black-hole formation. Although conceptually distinct, these two limits can be approached simultaneously by increasing the characteristic size of the initial overdensity, as discussed in Sec.~\ref{sec_numerical_results}. In practice, we assess the validity of our approximations a posteriori by monitoring the boundary curvature, the magnitude of the hydrodynamic gradients and the deviations from the Einstein equations in the reconstructed bulk geometry.

Conceptually, our strategy uses holography to determine the bulk dual of gravitational collapse at the boundary, rather than to compute the collapse dynamics itself. As discussed in Sec.~\ref{sec:discussion}, we expect this approximation to eventually break down after black-hole formation.

We make two further simplifying assumptions: that the fluid is ideal and that its equation of state is conformal. The former simplifies both the boundary evolution and the fluid/gravity map.  The latter allows us to restrict ourselves to CFTs holographically described by 5D Einstein gravity alone, without additional dynamical fields. Together, these two assumptions make the boundary calculation formally identical to that of PBH formation in a radiation-dominated universe, allowing us to import the corresponding numerical machinery.

Having carried out the numerical simulations of the boundary gravitational collapse and reconstructed the bulk dual using the fluid/gravity correspondence, we can proceed to examine its causal structure. There are two natural definitions of the bulk event horizon (EH) in our setup, depending on the region of the boundary with respect to which it is defined. The restricted EH separates bulk points that can send a causal signal to the exterior of the boundary black hole from those that cannot, whereas the unrestricted EH is defined with respect to the entire boundary. The former is the natural horizon from the perspective of observers outside the boundary black hole and is the one considered in the literature on black funnels and droplets \cite{Hubeny:2009ru,Hubeny:2009kz,Hubeny:2009rc}, as well as in studies of the coarse-grained generalised entropy of boundary black holes \cite{Bunting:2015sfa}. The distinction between EHs defined with respect to different portions of the boundary also plays an important role in the conformal soliton flow studied in \cite{Figueras:2009iu}. As we will see, in our setup the restricted and unrestricted EHs exhibit qualitatively different behaviour during gravitational collapse, with important implications for their relation to the entropy of the boundary fluid. Unless otherwise specified, we will refer to the restricted EH simply as the bulk EH.

We also locate the bulk apparent horizon (AH) on slices of constant boundary time in the ingoing Eddington--Finkelstein (EF) coordinates of the fluid/gravity construction. On each slice, we define the AH as the outermost MOTS that is regular on the axis of symmetry and does not reach the boundary (Sec.~\ref{sec:black-funnel}). Unlike the EHs, the AH is determined locally in time. For a homogeneous plasma on a flat boundary, all three definitions yield the same planar horizon.

\begin{figure}[tp]
    \centering
    \includegraphics[width=0.80\textwidth]{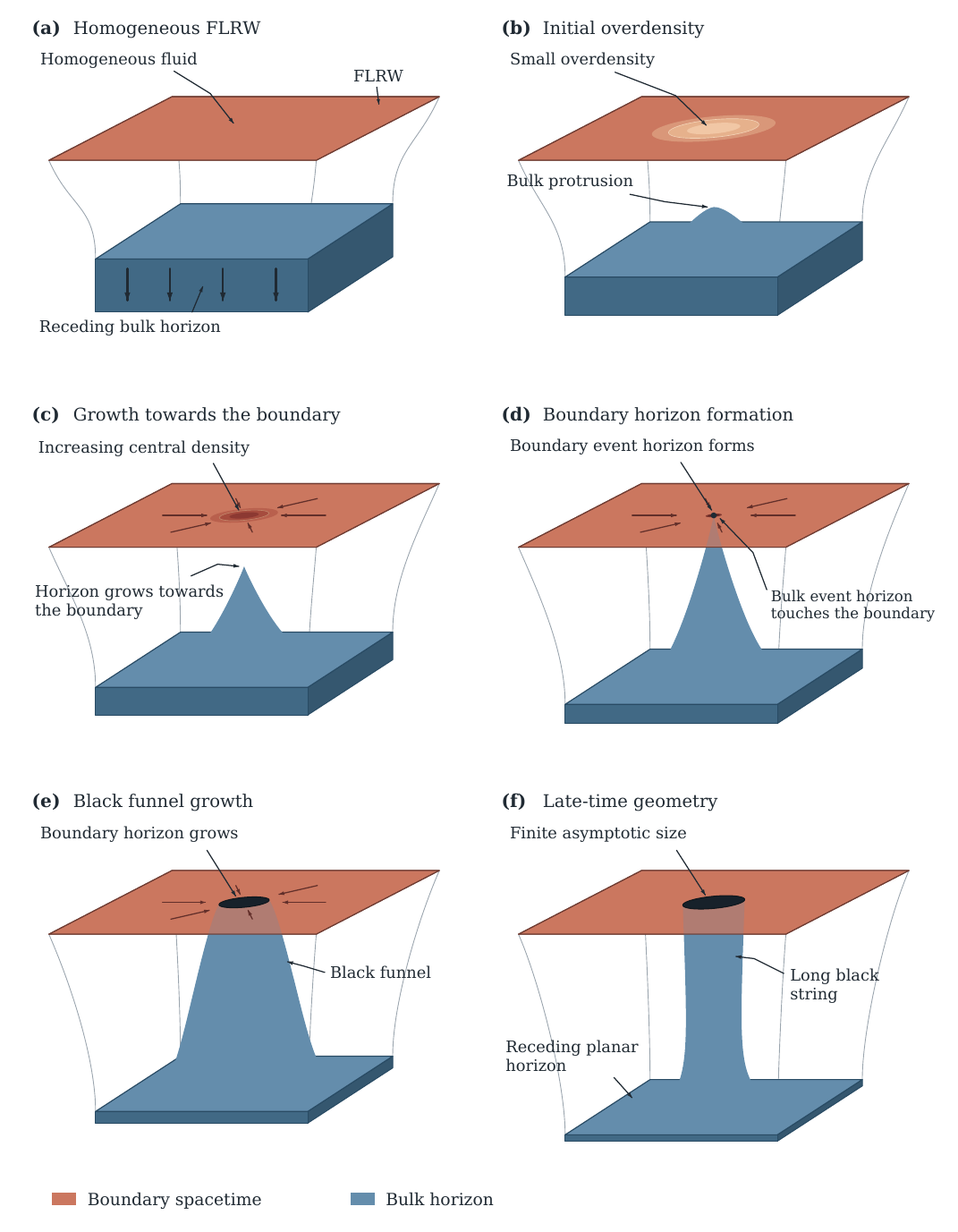}
    \caption{\small Gravitational collapse at the boundary and the associated evolution of the bulk EH. (a) Cosmological expansion causes the planar horizon dual to a homogeneous FLRW universe to recede from the boundary. (b) A central overdensity is introduced. (c) As the overdensity collapses, the bulk horizon develops a protrusion towards the boundary. (d) The bulk EH reaches the boundary as the boundary EH forms. (e) As the boundary black hole grows, the bulk EH develops into a black funnel. (f) Expected late-time evolution: an increasingly long black string connects the boundary black hole to the receding planar horizon.}
    \label{narrative}
\end{figure}

\fig{narrative} illustrates how gravitational collapse at the boundary is encoded in the evolution of the bulk EH. Initially, the boundary fluid is homogeneous except for a small, localised  overdensity. The asymptotic FLRW geometry results from our choice to let the fluid extend to spatial infinity with non-vanishing energy density (see Sec.~\ref{sec:discussion}). Cosmological expansion dilutes the ambient plasma, causing the planar portion of the bulk EH to recede from the boundary. Conversely, the increasing energy density of the collapsing overdensity causes the bulk EH to develop a protrusion that grows towards the boundary.

Within our numerical accuracy, the bulk EH reaches the boundary at the same time and location at which our approximate boundary EH first forms. An analogous phenomenon was observed in the braneworld construction of \cite{Emparan:2023dxm}. This agreement persists at all subsequent times for which we can reliably locate the bulk EH. As the boundary black hole grows, the bulk EH develops into a black funnel \cite{Hubeny:2009ru,Hubeny:2009kz}. Within the Einstein--ideal-fluid description, the boundary horizon approaches a finite asymptotic size, as established in studies of PBH formation \cite{Escriva:2019nsa,Escriva:2022duf}. Meanwhile, the planar bulk horizon continues to recede. From the bulk viewpoint, this evolution would give rise to an increasingly long black string. We expect this configuration to eventually develop a Gregory--Laflamme instability, whose potential implications for the boundary dynamics we discuss in Sec.~\ref{sec:discussion}.

Varying the amplitude of the initial overdensity allows us to explore both sides of the threshold for collapse. For subcritical perturbations, the bulk horizon develops a protrusion that never reaches the boundary, and hence no black funnel forms. The bulk EH and AH remain in close agreement throughout the evolution. On the supercritical side, approaching the threshold produces progressively smaller boundary black holes, providing a natural setting in which to investigate the black-funnel/black-droplet dichotomy \cite{Hubeny:2009ru,Hubeny:2009kz}. In a black droplet, the EH attached to the boundary black hole caps off in the bulk and remains disconnected from the deeper horizon associated with the ambient plasma, in contrast with the connected horizon of a black funnel (see Fig.~\ref{fig:funnel-droplet}). Explicit five-dimensional solutions of both types with a Schwarzschild metric at the conformal boundary were constructed numerically in \cite{Figueras:2011va,Santos:2012he,Santos:2014yja}. In Sec.~\ref{sec:droplets} we find that no droplet forms within our framework, even in our most finely tuned collapse. The inability of the fluid/gravity correspondence to describe black droplets was anticipated in \cite{Hubeny:2010ry}, and a connection between the formation of disconnected horizons and the development of caustics in characteristic numerical evolutions was suggested in \cite{Chesler:2013lia}. In Sec.~\ref{sec:anchored} we make the connection between these two observations explicit, providing a geometrical explanation for why the absence of droplets is a consequence of the limitations of the gradient expansion rather than evidence against their formation.

 Away from equilibrium, the notion of a local thermodynamic entropy density is in general not well defined. In our setup, however, the ideal-fluid approximation implies local thermal equilibrium, so it is natural to ask which bulk horizon encodes the thermodynamic entropy density. In the standard fluid/gravity gradient expansion, the perturbatively constructed EH and AH coincide through first order in gradients \cite{Booth:2009ct,Booth:2011qy}. The two horizons can differ significantly in genuinely out-of-equilibrium states, such as those of holographic field theories in de Sitter space \cite{Buchel:2016cbj,Buchel:2017pto,CasalderreySolana:2020vls,Casalderrey-Solana:2025cdy}. More strikingly, a dramatic discrepancy can arise even when hydrodynamics remains applicable, as illustrated by the conformal soliton flow of \cite{Figueras:2009iu}, for which the EH area diverges whereas the AH area remains finite.

Our collapse geometry provides another example of the latter situation. When the bulk EH reaches the boundary, its area density diverges, whereas that of the AH remains finite and reproduces the thermodynamic entropy density of the boundary fluid, as expected from the fluid/gravity correspondence. At sufficiently late times, we expect the portion of the bulk AH corresponding to the interior of the boundary black hole to approach the boundary as the fluid approaches the singularity. Before this happens, however, the hydrodynamic description breaks down in a region causally disconnected from the exterior (see Sec.~\ref{sec:bulk-AH-EH}).

The origin of the discrepancy between the bulk EH and AH becomes clear when we compare the restricted and unrestricted EHs. Whereas the restricted EH reaches the boundary, the unrestricted EH remains at finite depth and closely tracks the AH, as expected from the first-order fluid/gravity construction. Thus, the sharp discrepancy between the restricted EH and the AH originates not from a breakdown of hydrodynamics but from the exclusion of the interior of the boundary black hole from the causal definition of the restricted EH. In Sec.~\ref{sec:entanglement} we examine the relation between the area of the restricted EH and the entanglement entropy of the boundary quantum fields, and discuss its possible interpretation in terms of a coarse-grained entropy along the lines of \cite{Bunting:2015sfa}.

So far we have considered MOTSs that remain entirely in the bulk. However, the bulk geometry also contains a family of MOTSs anchored on boundary spheres. These surfaces have likewise been proposed as bulk objects encoding a coarse-grained entropy of the dual field theory \cite{Grado-White:2017nhs}.  We examine their existence and properties in Sec.~\ref{sec:anchored} and discuss their potential use as excision surfaces in fully coupled 4D--5D evolutions in Sec.~\ref{sec:discussion}.

The numerical methods developed in this work are implemented in \href{https://github.com/pasovi/hades}{\texttt{HAdES}}, a Python package publicly available on GitHub.\footnote{The version corresponding to this paper is \href{https://github.com/pasovi/hades/tree/v0.1.0}{\texttt{v0.1.0}}} Given the amplitude and width of the initial overdensity, the package evolves the boundary geometry and its matter content using the Misner--Sharp formulation, reconstructs the dual bulk metric through first order in the fluid/gravity expansion, and determines the bulk and boundary horizons, as well as the marginally outer trapped surfaces anchored on the boundary. Further details on the numerical methods and their implementation are provided in Appendices~\ref{app:code}, \ref{app:boundary-horizons} and \ref{app:bulk-horizons}.

\section{Holography with dynamical boundary gravity}
\label{sec:dynamical-boundary}

\subsection{The semiclassical framework}

The standard holographic framework computes the dynamics of out-of-equilibrium quantum matter in a fixed spacetime. The extension we pursue replaces this by the coupled system of out-of-equilibrium quantum matter plus classical dynamical gravity: the boundary metric $g_{\mu\nu}$ is promoted to a dynamical field obeying the semiclassical Einstein equations \eqref{eq:semiclassical}.  Throughout this paper, $G$ denotes the 4D Newton constant governing gravity on the boundary, whereas the 5D Newton constant governing the bulk dynamics will be denoted by $G_5$. 

Equations \eqref{eq:semiclassical} follow from the effective action \cite{Compere:2008us,Ishibashi:2023luz,Ishibashi:2024fnm}, which we write schematically as
\begin{equation}
S=\frac{1}{16\pi G}\int d^4x\,\sqrt{-g}\,R+S_{\rm GH}+W_{\rm QFT}[g],
\label{eq:action}
\end{equation}
where $S_{\rm GH}$ is the Gibbons--Hawking term and $W_{\rm QFT}[g]$ is the effective action of the quantum field theory (QFT) in the background with metric $g$, with the appropriate real-time prescription understood. We work at leading order in the gravitational derivative expansion, with a vanishing renormalised boundary cosmological constant, and $G$ denotes the renormalised Newton constant. When the field theory is holographic, $W_{\rm QFT}[g]$ is computed by the 5D renormalised on-shell bulk action
\begin{equation}
W_{\rm QFT}[g]=S_{\rm EH}^{5D}+S_{\rm GH}^{5D}+S_{\rm ct}\,,
\label{eq:bulk-action}
\end{equation}
where the first two terms are the standard 5D Einstein--Hilbert and Gibbons--Hawking actions, respectively, and $S_{\rm ct}$ contains the usual holographic counterterms \cite{deHaro:2000vlm}.

The only modification with respect to standard holography is that the 4D boundary metric is no longer prescribed a priori, but is instead evolved self-consistently with the stress tensor through \eqref{eq:semiclassical}. From the bulk perspective, promoting the boundary metric to a dynamical field amounts to coupling 4D gravity to 5D gravity through mixed boundary conditions. Indeed, in the near-boundary expansion of the bulk metric, the boundary metric is encoded in the leading, non-normalisable mode, whereas the stress tensor is encoded in the first independent subleading, normalisable mode. Standard holography fixes the former and allows the latter to respond. By contrast, when $g_{\mu\nu}$ is dynamical, \eqref{eq:semiclassical} imposes a relation between these two modes and hence a mixed boundary condition on the 5D gravitational problem.

The structure of \eqref{eq:action} also makes clear how the generalised entropy is partitioned once a black hole forms on the boundary. At leading order in the gravitational derivative expansion, the gravitational contribution is the Bekenstein--Hawking entropy of the boundary black hole \cite{Gibbons:1976ue}, whereas the QFT contribution is the entropy of the quantum fields outside it. We discuss these two contributions and their relation to the species scale in Sec.~\ref{sec:entanglement}.

\subsection{Effective-theory considerations: the species scale}

Coupling a holographic CFT to dynamical 4D gravity can introduce pathologies in the theory---for instance, tachyonic or ghost-like modes associated with the higher-derivative terms generated by the matter loops. This is acceptable because gravity coupled to a QFT is an effective theory even when the QFT itself is UV-complete: the pathologies appear at or above the cutoff of the effective description and do not afflict the regime in which we work.

In a gravitational theory coupled to a number $O(1)$ of degrees of freedom, the quantum gravity scale is the Planck scale, related to Newton's constant through 
\begin{equation}
    \ellPlanck^2 = \MPlanck^{-2} \sim G \,. 
\end{equation}
In contrast, in a gravitational theory coupled to a parametrically large number $N^2$ of light degrees of freedom, the effective gravitational cutoff is lowered from the Planck scale to the so-called species scale \cite{Veneziano:2001ah,Dvali:2007hz}
\begin{equation}
\Msp\sim \frac{\MPlanck}{N},\qquad
\ellsp\sim N\ellPlanck\,.
\label{eq:species-scale}
\end{equation}
Analyses of holographic theories of this type indicate that the pathological modes indeed appear only at or above this scale, $M_{\rm pathologies}\gtrsim \Msp$ \cite{Chesler:2020exl,Ghosh:2023gvc}.

A simple way to understand the emergence of the species scale in our setting is to require a finite backreaction of the $N^2$ quantum degrees of freedom on the boundary geometry. Since $\langle T_{\mu\nu}\rangle\sim N^2$, Eq.~\eqref{eq:semiclassical} requires the double-scaling limit
\begin{equation}
N\to\infty,\qquad
G\to0,\qquad
\Geff\equiv GN^2=\text{fixed}\,.
\label{eq:double-scaling limit}
\end{equation}
In this limit, the semiclassical equations retain a finite source. The scale governing quantum-gravity effects at the boundary is therefore not $G$ itself, which vanishes, but the effective coupling $\Geff$, which remains finite. We thus define 
\begin{equation}
    \ellsp^2= \Msp^{-2} = \frac{3}{8 \pi^2} \Geff \,.
    \label{specieslength}
\end{equation}
The numerical prefactor is simply chosen for convenience, as explained in Appendix \ref{app:dimensionless}. We will often measure boundary quantities in units of $\ellsp$. 

We will return to the species scale in Section~\ref{sec:entanglement}, where it will reappear in entanglement observables.

\section{Gravitational collapse at the boundary}
\label{sec:boundary-collapse}

\subsection{The ideal-fluid truncation}
Following gravitational collapse on the boundary in full generality would require solving the coupled 4D--5D system of Sec.~\ref{sec:dynamical-boundary} self-consistently, evolving the boundary and bulk geometries together in time. Given the theoretical complexity and computational cost of doing so for inhomogeneous configurations, we instead work in a regime in which the problem effectively decouples. We assume that the strongly coupled matter remains in the hydrodynamic regime throughout the evolution of interest, and truncate its stress tensor to the ideal conformal form
\begin{equation}
T^{(\mathrm{ideal})}_{\mu\nu}
=N^2 \Big[
\varepsilon u_\mu u_\nu
+
P(\varepsilon)\left(g_{\mu\nu}+u_\mu u_\nu\right) \Big]\,,
\qquad
P(\varepsilon)=\frac{1}{3}\varepsilon\,,
\label{eq:ideal-stress}
\end{equation}
where $u^\mu$ is the fluid four-velocity. Note that we have factored out the explicit $N^2$ scaling of the stress tensor.\footnote{In some of the literature, it is instead customary to factor out $N^2/(2\pi^2)$.} With this convention, the rescaled energy density $\varepsilon$ and  pressure $P$ in the local rest frame of the fluid are both $O(N^0)$. The conformal equation of state ensures that \eqref{eq:ideal-stress} is traceless.\footnote{Although $g_{\mu\nu}$ is a curved 4D metric, the conformal anomaly first enters at fourth order in the gradient expansion and can therefore be neglected at the order at which we work.} Conformality fixes the temperature dependence of the energy density to be $\varepsilon\propto T^4$, but does not determine the proportionality constant, which depends on the microscopic theory. Here we adopt the normalisation appropriate to a holographic CFT dual to two-derivative Einstein gravity in five dimensions:
\begin{equation}
\varepsilon=\frac{3\pi^2}{8} T^4 \,.
\label{temperature}
\end{equation}

The ideal-fluid truncation has two important advantages. First, it closes the boundary problem: the semiclassical Einstein equations \eqref{eq:semiclassical}, together with \eqref{eq:ideal-stress} and stress-tensor conservation, form a closed classical Einstein--ideal-fluid system that can be evolved independently of the bulk. Second, the resulting boundary dynamics is formally identical to the extensively studied problem of primordial black-hole formation from an overdensity in a radiation-dominated FLRW universe \cite{misner1964relativistic,Escriva:2019nsa,Escriva:2022duf}, allowing us to import the corresponding numerical machinery directly.

The bulk geometry is then reconstructed a posteriori. Once the
boundary solution is known, the dual 5D spacetime is obtained
slice by slice using the fluid/gravity correspondence through
first order in gradients, as described in Sec.~\ref{sec:bulk}.
The consistency of this procedure requires, first, that the
neglected first-order dissipative corrections to
\eqref{eq:ideal-stress} remain small, which we verify in
Sec.~\ref{sec:hydro-corrections}, and, second, that the reconstructed
bulk geometry be a good approximation to a solution of the 5D
Einstein equations, which we assess using a curvature-invariant
diagnostic in Sec.~\ref{sec:bulk-quality}.

\subsection{The Misner--Sharp formalism}

The Misner--Sharp equations were introduced in \cite{misner1964relativistic} to describe the gravitational collapse of a spherically symmetric ideal relativistic fluid. We parametrise the boundary metric and the unit-normalised fluid velocity as
\begin{align}
ds^2&=-A^2dt^2+B^2dr^2+R^2d\Omega^2,\label{eq:MS-metric}\\
u^\mu\partial_\mu&=A^{-1}\partial_t,\label{eq:MS-velocity}
\end{align}
where $A=A(t,r)$, $B=B(t,r)$, $R=R(t,r)$ is the areal radius, and $d\Omega^2=d\theta^2+\sin^2\theta\,d\phi^2$ is the metric on the unit two-sphere. The coordinates are comoving with the fluid: curves of constant $r,\theta,\phi$ coincide with fluid worldlines. We choose the radial coordinate so that $R(t,0)=0$, making $r=0$ the centre of spherical symmetry at all times. Regularity at the origin implies that $R$ is odd under $r\to-r$, whereas $A$, $B$, and the energy density $\varepsilon$ are even.

The equations of motion are the 4D Einstein equations with vanishing cosmological constant:
\begin{equation}
R_{\mu\nu}-\frac{1}{2}R\,g_{\mu\nu}
=
8\pi \Geff
\Big[
\varepsilon u_\mu u_\nu
+
P(\varepsilon)\left(g_{\mu\nu}+u_\mu u_\nu\right)
\Big]\,.
\label{eq:einstein-boundary}
\end{equation}
The Bianchi identity implies the covariant conservation of the stress tensor on the right-hand side. Note that the explicit $N^2$ scaling of the stress tensor combines with Newton's constant $G$ into the effective coupling $\Geff$, as discussed in Sec.~\ref{sec:dynamical-boundary}.

It is convenient to introduce the auxiliary fields
\begin{equation}
U\equiv\frac{1}{A}\partial_tR,\qquad \Gamma\equiv\frac{1}{B}\partial_rR,
\label{eq:UGamma}
\end{equation}
and the Misner--Sharp mass with the overall factor of $N^2$ stripped off,
\begin{equation}
M\equiv\int_0^r 4\pi R^2\varepsilon\,\partial_rR\,dr,
\label{eq:MS-mass}
\end{equation}
which measures the total energy inside a sphere of areal radius $R$. $\Gamma$ is even around $r=0$ while $U$ and $M$ are odd, and $U(t,r=0)=0$. The dimensions of the various fields are 
\begin{equation}
    [\varepsilon]=\mathrm{length}^{-4} \sac [M]=\mathrm{length}^{-1}\sac 
    [A]=[B]=[U]=[\Gamma]=1\sac [R]=\mathrm{length}\,.
\end{equation}

The time-evolution equations following from \eqref{eq:einstein-boundary} are
\begin{subequations}\label{eq:MS-evolution}
\begin{align}
\partial_t R&=AU,\label{eq:MS-evolution-a}\\
\partial_t\varepsilon&=-\frac{4}{3}A\left(\frac{2U}{R}+\frac{\partial_rU}{\partial_rR}\right)\varepsilon,\label{eq:MS-evolution-b}\\
\partial_tU&=-\frac{A}{12}\left(\frac{12 \Geff M}{R^2}+16\pi \Geff R\varepsilon+\frac{3\Gamma^2\partial_r\varepsilon}{\varepsilon\,\partial_rR}\right).\label{eq:MS-evolution-c}
\end{align}
\end{subequations}
These equations are supplemented by two constraint equations. The first determines $A$ in terms of $\varepsilon$,
\begin{equation}
\partial_r\log A+\frac{1}{4}\partial_r\log\varepsilon=0,
\label{eq:A-constraint}
\end{equation}
while the second determines $\Gamma$ in terms of $U$, $R$, and $M$,
\begin{equation}
\Gamma^2=1+U^2-\frac{2 \Geff M}{R}.
\label{eq:Gamma-constraint}
\end{equation}
The Misner--Sharp mass $M$ obeys the additional evolution equation
\begin{equation}
\partial_tM=-\frac{4\pi}{3}AR^2U\varepsilon.
\label{eq:M-evolution}
\end{equation}
Details of the numerical implementation are given in Appendix~\ref{app:code}.

As in \cite{Escriva:2019nsa}, we require the boundary spacetime to approach at large $r$ an FLRW cosmology sourced by the conformal ideal fluid:
\begin{subequations}\label{eq:FLRW-asymptotics}
\begin{align}
ds^2&\xrightarrow{r\to\infty}-dt^2+a(t)^2\left(dr^2+r^2d\Omega^2\right),\label{eq:FLRW-asymptotics-a}\\
a(t)&=a_0\sqrt{\frac{t}{t_0}},\label{eq:FLRW-asymptotics-b}\\
\varepsilon(t)&=\frac{3}{32\pi \Geff t_0^2}\left(\frac{t}{t_0}\right)^{-2}.\label{eq:FLRW-asymptotics-c}
\end{align}
\end{subequations}
Here $t_0$ is a reference time at which $a(t_0)=a_0$. The corresponding Hubble rate and Hubble radius are
\begin{equation}
H(t)=\partial_t\log a=\frac{1}{2t},
\qquad
R_{\rm H}(t)=H^{-1}=2t\,.
\end{equation}
The asymptotic solution \eqref{eq:FLRW-asymptotics} translates into the following leading large-$r$ behaviour of the Misner--Sharp variables:
\begin{equation}
\begin{aligned}
A&=1,\qquad
B=a_0\sqrt{\frac{t}{t_0}},\qquad
R=a_0\sqrt{\frac{t}{t_0}}\,r,\qquad
U=\frac{a_0}{2\sqrt{tt_0}}\,r,\\[2mm]
\Gamma&=1,\qquad
M=\frac{a_0^3}{8 \Geff \sqrt{t\,t_0^3}}\,r^3.
\end{aligned}
\label{eq:FLRW-fields}
\end{equation}
The condition $\lim_{r\to\infty}A=1$ fixes the time coordinate $t$ to coincide with the proper time of comoving observers in the asymptotic FLRW region.

Given the structure of \eqref{eq:MS-evolution}, we take the freely specified initial data to be the radial profiles of $R$, $U$, and $\varepsilon$ on the initial slice $t=t_0$. We choose
\begin{subequations}\label{eq:initial-data}
\begin{align}
R_0(r)&\equiv R(t_0,r)=a_0r,\label{eq:initial-data-a}\\[2mm]
U_0(r)&\equiv U(t_0,r)=\frac{a_0}{2t_0}r\,[1-\delta(r)],\label{eq:initial-data-b}\\
\varepsilon_0(r)&\equiv\varepsilon(t_0,r)=\frac{3}{32\pi  \Geff  t_0^2}[1+\delta(r)].\label{eq:initial-data-c}
\end{align}
\end{subequations}
Here $\delta(r)$ describes a localised perturbation of the FLRW background, characterised by an amplitude $\mathcal{A}$ and a width $r_m$:
\begin{equation}
\delta(r) = \mathcal{A}\, \left(\frac{r}{r_m}\right)^{2} e^{1-r^2/r_m^2}.
\label{eq:gaussian}
\end{equation}
The profile vanishes at the origin and peaks at $r=r_m$, where $\delta(r_m)=\mathcal{A}$.
The remaining initial data are then determined by the constraint equations. In particular, the initial value of the Misner--Sharp mass, $M_0$, follows from \eqref{eq:MS-mass}. 
The initial profile of $\Gamma$ is then fixed algebraically by \eqref{eq:Gamma-constraint},
while $A_0$ follows from \eqref{eq:A-constraint}, with its normalisation fixed by $A_0\to1$ as $r\to\infty$. Finally, using \eqref{eq:UGamma}, one obtains $B_0=\partial_rR_0/\Gamma_0$. Thus the initial data satisfy the Misner--Sharp constraints by construction. Note that in the simulations, we set $a_0=1$ such that the comoving coordinate $r$ coincides with the areal radius on the initial slice, and the evolution starts at $t_0=\ellsp$. The initial Hubble radius is then $R_{{\rm H}_0}\equiv R_{\rm H}(t_0)=2\ellsp$.

Strictly speaking, at $t_0=\ellsp$ the semiclassical approximation is not parametrically controlled, since the characteristic curvature length of the boundary geometry is comparable to the species scale. This is to be expected given the proximity to the Big Bang singularity of the asymptotic FLRW geometry, whose physics is not the subject of this work. Since we are not interested in the precise mechanism by which the initial overdensity is generated, the early part of the numerical evolution may be regarded simply as a convenient procedure for generating initial data at a later time $\ellsp\ll t_i<t_{\rm EH}$, at which the approximations underlying our construction are reliable and the boundary EH has not yet formed. The fluid and metric profiles on this later slice could equally well have been specified directly as initial data. From this perspective, our parametrisation of the overdensity at $t_0$ is simply a convenient way of labelling the different simulations. 

With this parametrisation, the initial data form a two-parameter family, labelled by the amplitude $\mathcal{A}$ and the width $r_m$ of the overdensity. A convenient measure of the strength of the perturbation follows from writing the constraint \eqref{eq:Gamma-constraint} as
\begin{equation}
\frac12U^2-\frac{\Geff M}{R}=\frac12\left(\Gamma^2-1\right).
\label{eq:shell-energy}
\end{equation}
The left-hand side is the relativistic analogue of the Newtonian energy per unit mass of a fluid shell, with the first term representing its kinetic energy and the second its gravitational potential energy. In the unperturbed, spatially flat FLRW universe, the two contributions cancel exactly, so that $\Gamma=1$ and every shell is marginally bound. Introducing the overdensity makes the shells gravitationally bound in two ways: by reducing their expansion velocity and by increasing the mass they enclose. Both effects contribute to lowering $\Gamma$ below unity. In the absence of pressure, a gravitationally bound shell would eventually stop expanding and recollapse. Pressure gradients can, however, prevent this from happening, which is why black-hole formation requires the perturbation to exceed a certain threshold.

Rather than using the amplitude $\mathcal{A}$ itself as a measure of the strength of the perturbation, we therefore use the minimum of $\Gamma$ on the initial slice, $\Gamma_{\min}$, which quantifies the gravitational binding of the most strongly bound shell. This provides a physically motivated way of comparing overdensities of different widths. As shown in Appendix~\ref{app:initial data}, to leading order in $\mathcal{A}$, $\Gamma_{\min}$ depends on $\mathcal{A}$ and $r_m$ only through the combination $\mathcal{A}\,(r_m/R_{{\rm H}_0})^2$. Thus, keeping $\Gamma_{\min}$ fixed while varying the width of the overdensity requires scaling its amplitude as $\mathcal{A}\propto r_m^{-2}$.

To determine whether a given evolution leads to black-hole formation, we monitor the boundary spacetime \eqref{eq:MS-metric} for the appearance of an AH. As shown in Appendix~\ref{app:boundary-horizons}, at fixed $t$ the AH is located at the radius $r_{\rm AH}$ satisfying
\begin{equation}
\Gamma(t,r_{\rm AH})=-U(t,r_{\rm AH}).
\label{eq:AH-boundary}
\end{equation}
Since $\Gamma>0$, the formation of an AH requires $U(t,r_{\rm AH})<0$, namely that the areal radius decrease along the fluid flow.

\subsection{Black hole formation at the boundary}
\label{sec_numerical_results}

We have explored the family of initial conditions described above in two directions, following the numerical procedure described in Appendix~\ref{app:code} to evolve the system. Our first objective is to approach the parametric regime in which both the semiclassical description of gravity on the boundary and the hydrodynamic description of the plasma are reliable. Our second objective is to explore the regime in which the boundary black hole is small compared with the thermal length of the ambient plasma while remaining large compared with the species scale.

For the first purpose, we vary the width parameter $r_m/\ellsp$ at fixed $\Gamma_{\min}=0.3$. This value of $\Gamma_{\min}$ was chosen empirically, as it leads to black-hole formation over the entire range of widths considered. The corresponding amplitudes approximately satisfy $\mathcal{A}\propto r_m^{-2}$, as anticipated above. In all these runs, the condition \eqref{eq:AH-boundary} is satisfied at a finite time, signalling the formation of a boundary AH. Table~\ref{tab:initial-data} shows that the resulting black holes obey a simple scaling: $R_{\rm AH}\propto r_m^2$ to within one per cent, with $R_{\rm AH}/R_{\rm H}\simeq0.12$ at formation in every case. Since $R_{\rm H}=2t$ in the asymptotic FLRW geometry, the boundary AH forms at $t_{\rm AH}\propto r_m^2$. Moreover, since $T_\infty\propto t^{-1/2}$, we obtain $R_{\rm AH}T_\infty\propto r_m$.

This scaling can be understood in terms of the cosmological evolution of the initial overdensity. Initially, the characteristic size of the overdensity is larger than the Hubble radius. The time at which it enters the growing Hubble radius provides a characteristic timescale for its subsequent collapse \cite{Escriva:2019nsa}. Since the physical size of the overdensity grows as $a(t)r_m\propto t^{1/2}r_m$, whereas the Hubble radius grows as $R_{\rm H}=2t$, horizon entry takes place at $t\propto r_m^2$. In the absence of an additional characteristic length scale in the Einstein--ideal-fluid dynamics, one expects the subsequent collapse timescales, including $t_{\rm AH}$, to exhibit the same scaling, in agreement with our numerical results.

Increasing $r_m$ thus allows us to approach simultaneously the two parametric limits $R_{\rm BH}/\ellsp\to\infty$ and $R_{\rm BH}T_\infty\to\infty$ discussed in Sec.~\ref{intro}. The characteristic dimensionless curvatures associated with the collapse are expected to decrease as $(\ellsp/R_{\rm AH})^2\propto r_m^{-4}$, while the corresponding hydrodynamic gradients in units of the temperature are expected to decrease as $1/(R_{\rm AH}T)\propto r_m^{-1}$. We verify the latter scaling in Sec.~\ref{sec:hydro-corrections} and the corresponding improvement in the accuracy of the bulk reconstruction in Sec.~\ref{sec:bulk-quality}. Apart from the scaling of the characteristic physical quantities, we find no qualitative dependence of the collapse dynamics on $r_m$ over the range explored.

\begin{table}
    \centering
    \begin{tabular}{ccccc}
    \hline
    $r_m/\ellsp$ & $10^3\mathcal{A}$ & $R_{\rm AH}/(10^2\ellsp)$ & $R_{\rm AH}T_\infty$ & $R_{\rm AH}/R_{\rm H}$ \\
    \hline
    10 & 7.597  & 0.9260 & 0.6295 & 0.1222 \\
    20 & 1.897  & 3.688  & 1.249  & 0.1209 \\
    30 & 0.8432 & 8.290  & 1.870  & 0.1206 \\
    40 & 0.4743 & 14.73  & 2.493  & 0.1205 \\
    50 & 0.3035 & 23.02  & 3.116  & 0.1205 \\
    \hline
    \end{tabular}
    \caption{\small Width scan at fixed $\Gamma_{\min}=0.3$, leading to black-hole formation in every case. $\mathcal{A}$ is the perturbation amplitude. The quantities $R_{\rm AH}$, $R_{\rm AH}T_\infty$ and $R_{\rm AH}/R_{\rm H}$ are evaluated at the time of formation of the boundary AH. In units of the initial Hubble radius, $r_m/R_{{\rm H}_0}=r_m/(2\ellsp)$. Note the powers of ten in the column headings.}
    \label{tab:initial-data}
\end{table}

Since $R_{\rm AH}T_\infty$ grows with $r_m$, widening the overdensity moves the resulting boundary black hole away from the second regime of interest, namely that in which the black hole is small compared with the thermal length of the ambient plasma. To approach this regime, we instead exploit the fact that small black holes can be obtained by approaching the threshold for black-hole formation, as first demonstrated for a massless scalar field in \cite{Choptuik:1992jv}, subsequently for a radiation fluid in \cite{Evans:1994pj,Koike:1995jm}, and also in the context of PBH formation \cite{Niemeyer:1997mt,Niemeyer:1999ak}. We fix $r_m=15R_{{\rm H}_0}=30\ellsp$ and vary the amplitude, measured in units of the amplitude $\mathcal{A}_0=8.4316907\times10^{-4}$ of the $\Gamma_{\min}=0.3$ run, which we will refer to as our reference run. Our purpose is not to investigate critical phenomena or to determine precisely the location of the collapse threshold of the Einstein--ideal-fluid system, but simply to generate black holes that are small compared with the thermal length of the ambient plasma.

The runs with $0.8592346\leq\mathcal{A}/\mathcal{A}_0\leq1$ listed in Table~\ref{tab:horizon-ratios} lead to black-hole formation, whereas for sufficiently small amplitudes the overdensity eventually disperses. As the amplitude is decreased towards the collapse threshold, the formation of the boundary AH is delayed, with $t_{\rm AH}$ increasing from $3.4\times10^3\ellsp$ to $3.3\times10^4\ellsp$. At the same time, the black hole that forms becomes smaller, both in absolute terms and relative to the Hubble radius and the thermal length of the ambient plasma. For the smallest amplitude listed in Table~\ref{tab:horizon-ratios}, $\mathcal{A}/\mathcal{A}_0=0.8592346$, we obtain $R_{\rm AH}T_\infty\simeq0.03$ while still having $R_{\rm AH}\simeq43\ellsp$. Whether the two approximations underlying our construction remain reliable in this regime must be assessed independently. We will return to these near-critical evolutions in Sec.~\ref{sec:droplets}.

\begin{table}[tbp]
    \centering
    \resizebox{\textwidth}{!}{
    \begin{tabular}{cccccccc}
        \hline
        $\mathcal{A}/\mathcal{A}_0$ & $t_{\rm AH}/(10^3\ellsp)$ & $R_{\rm AH}/(10^2\ellsp)$ & $R_{\rm EH}/R_{\rm AH}$ & $10^2R_{\rm AH}/R_{\rm H}$ & $R_{\rm AH}T_{\rm AH}$ & $R_{\rm AH}T_\infty$ & $T_{\rm H}/T_\infty$ \\
        \hline
        1.0       & 3.438 & 8.290  & 1.69 & 12.06   & 4.093  & 1.870   & 0.0425 \\
        0.9       & 6.948 & 5.168  & 1.92 & 3.719   & 3.232  & 0.8202  & 0.0970 \\
        0.8875    & 8.093 & 4.747  & 1.92 & 2.933   & 3.097  & 0.6981  & 0.114 \\
        0.875     & 10.04 & 4.211  & 1.90 & 2.098   & 2.917  & 0.5561  & 0.143 \\
        0.8625    & 15.27 & 3.081  & 1.84 & 1.009   & 2.495  & 0.3299  & 0.242 \\
        0.8592346 & 32.90 & 0.4318 & 1.69 & 0.06564 & 0.9340 & 0.03150 & 2.53 \\
        \hline
    \end{tabular}
    }
    \caption{\small Amplitude scan at fixed $r_m=15R_{{\rm H}_0}=30\ellsp$. The table shows the properties of the boundary horizons at the time of formation of the boundary AH, $t_{\rm AH}$, for the collapsing runs listed. The amplitude is given in units of $\mathcal{A}_0=8.4316907\times10^{-4}$, the amplitude of the reference run. $R_{\rm AH}=R(t_{\rm AH},r_{\rm AH})$ and $R_{\rm EH}=R(t_{\rm AH},r_{\rm EH})$, with $r_{\rm EH}$ being the position of the approximate EH of App.~\ref{app: boundary_EH} on the slice $t=t_{\rm AH}$. $R_{\rm H}=2t_{\rm AH}$ is the Hubble radius of the asymptotic FLRW geometry. $T_{\rm AH}=T(t_{\rm AH},r_{\rm AH})$ is the local fluid temperature at the AH and $T_\infty$ is the temperature of the plasma in the asymptotic FLRW region at $t=t_{\rm AH}$, both obtained from the energy density through \eqref{temperature}. $T_{\rm H}=1/(4\pi R_{\rm AH})$ is the Hawking temperature of a Schwarzschild black hole of radius $R_{\rm AH}$, which we use as an estimate of that of the boundary black hole. Note the powers of ten in the column headings.}
    \label{tab:horizon-ratios}
\end{table}

To study a representative collapse in detail, we focus henceforth on our reference run, with $\mathcal{A}=\mathcal{A}_0$ and $r_m=30\ellsp$. The evolved solution is used to locate the boundary AH. Since the exact EH depends on the entire future evolution of the spacetime, it cannot be determined exactly from a simulation of finite duration. We therefore estimate it by integrating a radial null geodesic backwards in time from the location of the AH at the final simulation time. The time at which this geodesic reaches the origin provides an estimate of the EH formation time (see Appendix~\ref{app:boundary-horizons}).

\begin{figure}[!tb]
    \centering
    \includegraphics[width=0.8\columnwidth]{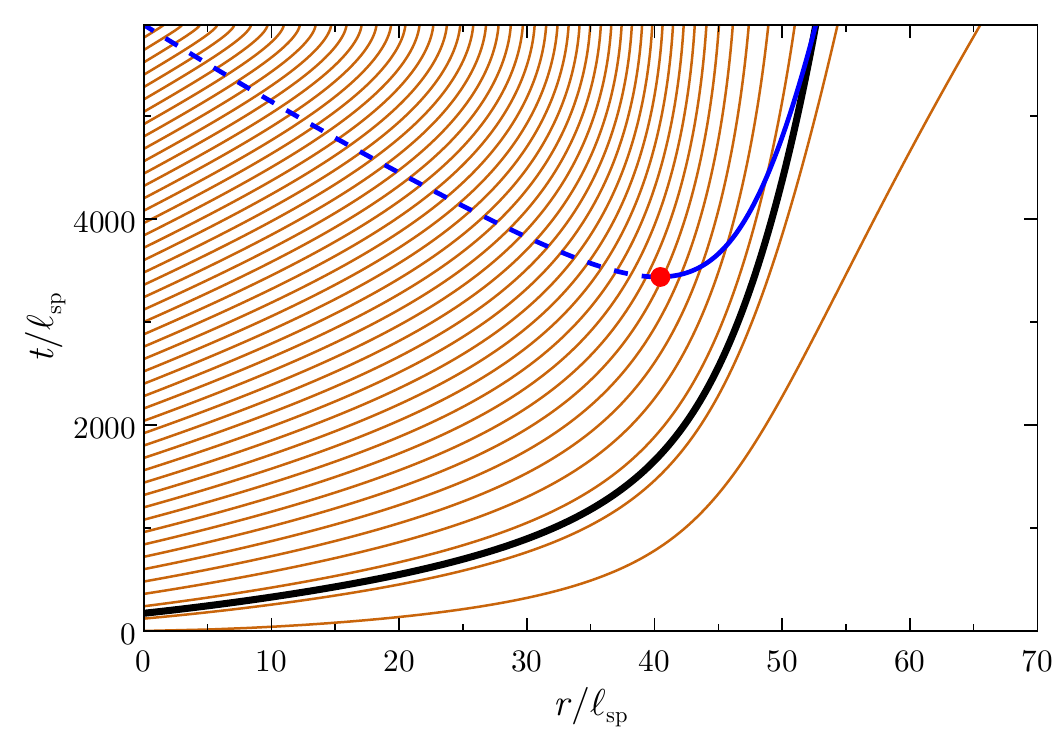}
    \caption{\small Boundary gravitational collapse for the reference run, with $r_m=15R_{{\rm H}_0}=30\ellsp$ and $\mathcal{A}=\mathcal{A}_0$. Dark-orange curves represent outgoing radial null geodesics emitted from the origin. The thick black curve represents the approximate EH, which first forms at $r=0$ at $t_{\rm EH}\simeq174\ellsp$. The blue curves represent the locus of marginally trapped surfaces. The AH first forms at the minimum value of $t$ along this locus, indicated by the red dot, at $t_{\rm AH}\simeq3438\ellsp$. The solid branch extending from this point towards larger radius is the AH. The dashed branch extending towards smaller radius is the inner boundary of the trapped region: the surfaces on this branch also have vanishing outgoing expansion and negative ingoing expansion, but are not the outermost marginally trapped surfaces.}
    \label{fig:boundary collapse}
\end{figure}

The approximate EH and the AH are shown in Fig.~\ref{fig:boundary collapse}, together with outgoing radial null geodesics emitted from the origin at different times. The geodesics shown that are emitted before the estimated EH formation time propagate to large radii, whereas those emitted afterwards remain trapped throughout the subsequent simulated evolution. For this simulation, we obtain $t_{\rm EH}\simeq174\ellsp$ and $t_{\rm AH}\simeq3438\ellsp$. The evolution can be followed until $t_{\rm final}\simeq5882\ellsp$, at which point large gradients develop inside the black hole and cause the numerical evolution to break down. An evolution scheme that excises part of the black-hole interior could potentially allow the exterior evolution to be followed to later times.

\subsection{Validity of the semiclassical and ideal-fluid approximations}
\label{sec:hydro-corrections}

As discussed in Sec.~\ref{intro}, our construction relies on two 
conceptually distinct approximations: semiclassical gravity and the 
ideal-fluid truncation of the hydrodynamic gradient expansion. 
We now assess their validity independently, starting with the former.

To assess the validity of the semiclassical description, we require
the characteristic curvature length of the boundary geometry to be
much larger than the species scale. We use the Kretschmann scalar
as a diagnostic of this condition:
\begin{equation}
K\equiv R_{\mu\nu\rho\sigma}R^{\mu\nu\rho\sigma}\,,
\qquad
\ellsp^4 K\ll1\,.
\end{equation}
For a spherically symmetric solution of the Einstein equations 
sourced by a conformal ideal fluid, this invariant can be expressed 
entirely in terms of the Misner--Sharp variables as
\begin{equation}
\label{eq:boundary-kretschmann}
K=
48\Geff^2
\left(\frac{M}{R^3}-\frac{4\pi}{3}\varepsilon\right)^2
+\frac{8}{3}(8\pi\Geff)^2\varepsilon^2\,.
\end{equation}
The two terms on the right-hand side correspond to the contributions 
of the Weyl and Ricci tensors, respectively. Since both are 
non-negative, smallness of the Kretschmann scalar in units of the 
species scale also guarantees smallness of the rescaled fluid energy 
density in the corresponding units. Indeed, using \eqref{specieslength}, 
we obtain
\begin{equation}
\ellsp^4 K\geq
\frac{32768\pi^6}{27}
\left(\ellsp^4\varepsilon\right)^2\,.
\end{equation}
The converse is not true, since the Weyl curvature can be large 
even in regions of vanishing energy density. The Kretschmann scalar 
therefore provides a more comprehensive diagnostic of the validity 
of the semiclassical approximation.

\begin{figure}[t]
    \centering
    \includegraphics[width=1\textwidth]{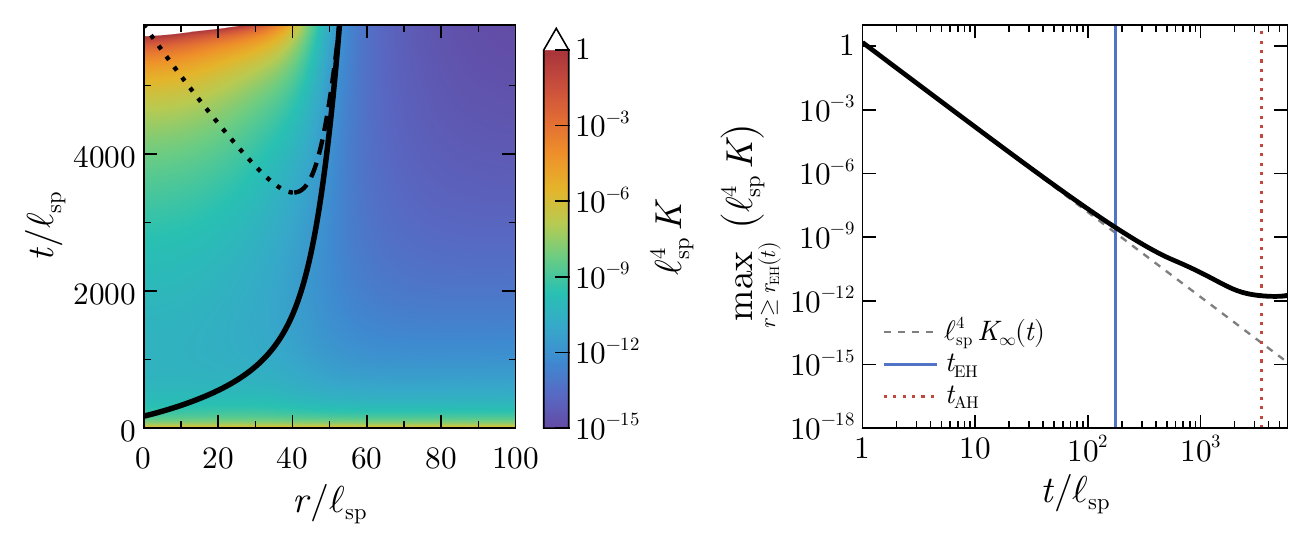}
    \caption{\small Kretschmann scalar of the boundary geometry
    in units of the species scale for the reference collapse.
    Left: spatial and temporal distribution, displayed on a
    logarithmic colour scale. White regions correspond to values above the displayed colour range. The solid, dashed and dotted black
    curves denote the boundary EH, AH and inner MOTS, respectively.
    Right: maximum over the entire spatial slice before EH
    formation and over the exterior of the EH afterwards.
    The dashed grey curve corresponds to the asymptotic FLRW result \eqref{eq:FLRW-kretschmann}. The solid blue and dotted red lines indicate the times of formation of the boundary EH and AH, respectively.}
    \label{fig:boundary-kretschmann}
\end{figure}

The results for our reference collapse are shown in
Fig.~\ref{fig:boundary-kretschmann}. The left panel shows the spatial
and temporal distribution of the Kretschmann scalar. The right panel
shows its maximum over the region outside the boundary EH at each
instant of time. Before the formation of the EH, the maximum is
taken over the entire spatial slice.

At early times, the curvature is large as a consequence of the
proximity to the Big Bang singularity of the asymptotic FLRW geometry.
Indeed, in the asymptotic region we have
\begin{equation}
\ellsp^4 K_\infty(t)=
\frac{3}{2}\left(\frac{\ellsp}{t}\right)^4\,,
\label{eq:FLRW-kretschmann}
\end{equation}
which is shown as a dashed grey line in the right panel.
Initially, the maximum of the Kretschmann scalar closely follows
this behaviour. As the universe expands, the curvature decreases
rapidly, with $\ellsp^4 K$ reaching values of order $10^{-4}$
at $t=10\ellsp$ and of order $10^{-8}$ at $t=100\ellsp$
throughout the entire spatial slice. This occurs well before the
formation of the boundary EH at $t\simeq174\ellsp$, thus supporting
our interpretation of the early cosmological evolution as a
procedure for generating initial data in the semiclassical regime.

At late times, large curvatures develop again as the collapsing
fluid approaches the black-hole singularity. However, these large
curvatures are confined to the region behind the EH. In fact, at
the time of EH formation, the maximum of $\ellsp^4 K$ in the
exterior is already of order $10^{-9}$ and decreases further during
the subsequent evolution. Thus, except for the early cosmological
evolution, the curvature diagnostic remains well within the
semiclassical regime throughout the region of interest.

We now turn to the validity of the ideal-fluid approximation.
Ideal hydrodynamics constitutes the leading term in the gradient 
expansion of the stress tensor:
\begin{equation}
T_{\mu\nu}
=
T^{(\mathrm{ideal})}_{\mu\nu}
+
\sum_{n=1}^{\infty}T^{(n)}_{\mu\nu}[\varepsilon,u^\alpha]\,.
\end{equation}
Although first-order viscous hydrodynamics can provide an accurate description even in certain situations in which gradient corrections are large (see e.g.~\cite{Casalderrey-Solana:2011dxg,Florkowski:2017olj,Romatschke:2017ejr,Berges:2020fwq}), here we are interested in the more restrictive regime in which the ideal-fluid truncation itself is reliable. To assess the validity of this truncation, we monitor the magnitude of the first-order dissipative correction $T^{(1)}_{\mu\nu}$ relative to the ideal-fluid contribution $T^{(\mathrm{ideal})}_{\mu\nu}$. Smallness of this correction provides an indication, although not a guarantee, of the reliability of the ideal-fluid approximation.
For a neutral relativistic fluid, the first-order correction takes the form
\begin{equation}
T^{(1)}_{\mu\nu}
=
-2\eta\,\sigma_{\mu\nu}
-\zeta\,\Delta_{\mu\nu}\theta\,,
\end{equation}
where
\begin{equation}
\Delta_{\mu\nu}=g_{\mu\nu}+u_\mu u_\nu
\label{projector}
\end{equation}
is the projector onto the subspace orthogonal to the fluid velocity,
\begin{equation}
\label{shear}
\sigma_{\mu\nu} = \frac{1}{2}
\left( \Delta_\mu^{\ \alpha}\Delta_\nu^{\ \beta}
+ \Delta_\mu^{\ \beta}\Delta_\nu^{\ \alpha}
- \frac{2}{3}\Delta_{\mu\nu}\Delta^{\alpha\beta}
\right)
\nabla_\alpha u_\beta
\end{equation}
is the shear tensor, and
\begin{equation}
\label{expansion}
\theta=\nabla_\alpha u^\alpha
\end{equation}
is the fluid expansion. The transport coefficients $\eta$ and $\zeta$ are the shear and bulk viscosities, respectively.
For a conformal fluid, tracelessness of the stress tensor implies $\zeta=0$. Moreover, in the absence of additional scales associated with conserved charges, conformal invariance implies that $\eta/s$ is a dimensionless constant. For holographic CFTs described by two-derivative Einstein gravity in the bulk, this constant takes the universal value \cite{Policastro:2001yc,Kovtun:2004de}
\begin{equation}
\frac{\eta}{s}=\frac{1}{4\pi}\,.
\end{equation}
To assess the magnitude of the hydrodynamic gradients, we monitor the dimensionless ratios
\begin{equation}
\tilde\theta\equiv 
100\times\frac{|\theta|}{\pi T}\,, \qquad
\tilde\sigma\equiv 
100\times\frac{\left|\sigma_{\alpha\beta}\sigma^{\alpha\beta}\right|^{1/2}}{\pi T}\,, \qquad
\tilde a\equiv
100\times\frac{\left| a_\mu a^\mu \right|^{1/2}}{\pi T}\,,
\label{eq:hydro-ratios}
\end{equation}
evaluated on the numerical solution of the Einstein--ideal-fluid system, with $T$ obtained from the energy density through \eqref{temperature}. Here
\begin{equation}
a_\mu = u^\nu \nabla_\nu u_\mu
\label{eq:acceleration}
\end{equation}
is the fluid acceleration. Since the vorticity vanishes identically in our spherically symmetric flow, these three quantities characterise all independent first-order gradients of the fluid velocity. Moreover, through the ideal-fluid equations of motion, they also provide information about the temperature gradients, as discussed in Sec.~\ref{sec: fluid-gravity construction}.

Although neither the expansion nor the acceleration contributes to $T^{(1)}_{\mu\nu}$ for a conformal fluid, we monitor $\tilde\theta$ and $\tilde a$ as complementary measures of the magnitude of the hydrodynamic gradients. Large values of these ratios may indicate that higher-order terms in the gradient expansion are not parametrically suppressed, even if the first-order dissipative correction is small. Small values of all three ratios therefore provide complementary indications of the reliability of the ideal-fluid approximation.

As mentioned in Sec.~\ref{sec_numerical_results}, the characteristic hydrodynamic gradients associated with the collapse are expected to decrease as the length scale $r_m$ of the initial perturbation is increased. For the runs of Table~\ref{tab:initial-data}, the maximum of $\tilde\sigma$ outside the boundary EH up to $t_{\rm AH}$ decreases from $12.6\%$ for $r_m=10\ellsp$ to $2.5\%$ for $r_m=50\ellsp$, following the expected scaling $1/r_m$ to within $0.3\%$.

\begin{figure}[t]
    \centering
    \includegraphics[width=1\linewidth]{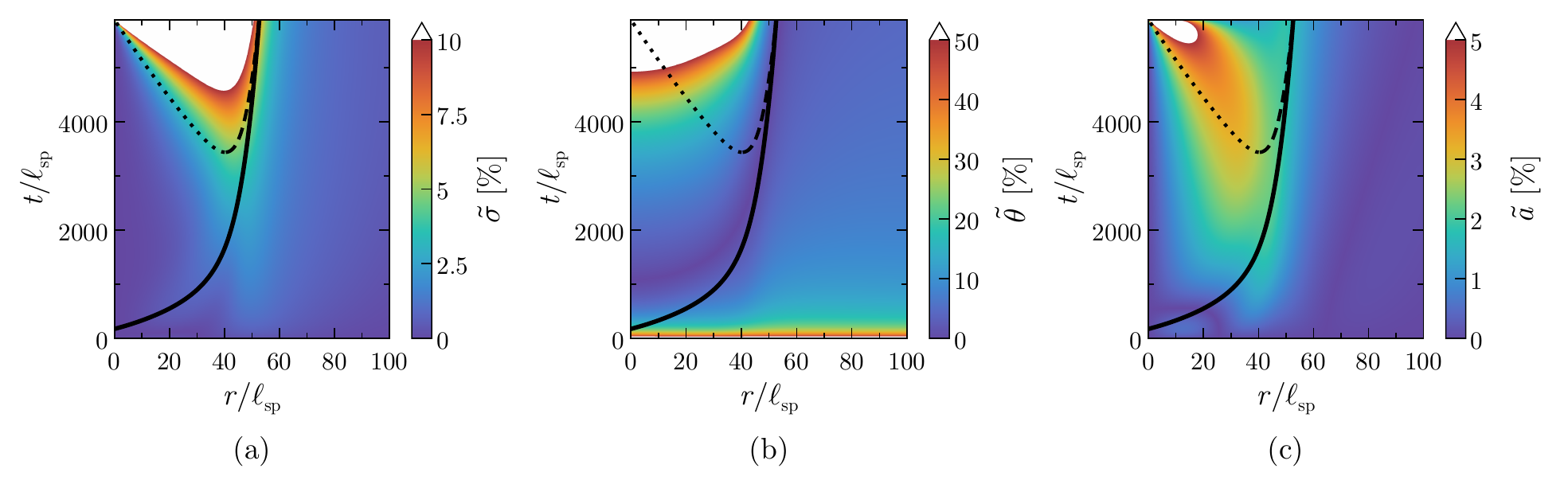}
    \caption{\small Dimensionless measures of the magnitude of hydrodynamic
    gradients, expressed as percentages: shear $\tilde{\sigma}$ in panel (a),
    expansion $\tilde{\theta}$ in panel (b), and acceleration $\tilde{a}$ in
    panel (c). White regions correspond to values above the displayed colour range. The solid, dashed and dotted black curves denote the boundary
    EH, AH and inner marginally trapped surface, respectively. Large gradients
    associated with gravitational collapse develop inside the EH, while the
    large values of $\tilde{\theta}$ at early times reflect the proximity to
    the FLRW Big Bang singularity.}
    \label{fig: Boundary quality}
\end{figure}

Focusing now on our reference collapse, Fig.~\ref{fig: Boundary quality} shows the spatial and temporal evolution of the three ratios, together with the locations of the AH and EH. Except during the early cosmological evolution, all three ratios remain small throughout the region relevant to exterior observers. As expected, the largest gradients associated with gravitational collapse develop inside the EH, in a region causally disconnected from the exterior. Far from the origin, where the geometry approaches FLRW, both $\tilde\sigma$ and $\tilde a$ approach zero, since the shear and acceleration vanish identically in FLRW, while $\tilde\theta$ decreases with time as $t^{-1/2}$. The large values of $\tilde\theta$ at early times thus simply reflect the proximity to the FLRW Big Bang singularity and occur outside the regime of interest here.

\section{The bulk dual to boundary gravitational collapse}
\label{sec:bulk}
When the boundary CFT stress tensor is well described by hydrodynamics, the dual bulk metric can be constructed systematically as a gradient expansion through the fluid/gravity correspondence \cite{Bhattacharyya:2007vjd,Rangamani:2009xk,Hubeny:2011hd}. The applicability of this approximation to black funnels has been demonstrated in \cite{Fischetti:2012vt}, where the hydrodynamic predictions for stationary flowing funnels were compared with full numerical solutions of the bulk Einstein equations. Since our boundary evolution is truncated to ideal hydrodynamics coupled to Einstein gravity, consistency fixes the corresponding order to which the bulk construction can be trusted. As we review below, the bulk metric at a given order in boundary derivatives can be constructed only if the boundary stress tensor is conserved through the preceding order. Thus, an ideal-fluid description of the boundary is consistent with constructing the bulk geometry up to and including first order in boundary derivatives. Accordingly, we retain the leading and first-order terms in the fluid/gravity expansion of the bulk spacetime.

\subsection{The fluid/gravity construction}
\label{sec: fluid-gravity construction}
We follow \cite{Bhattacharyya:2008mz} and parametrise the bulk spacetime as
\begin{equation}
\label{fg_ansatz}
ds^2=-2u_\mu dx^\mu\left(d\rho+\mathcal{V}_\nu dx^\nu\right)
+\mathcal{G}_{\mu\nu}dx^\mu dx^\nu \,,
\end{equation}
where $\rho$ is a bulk radial coordinate chosen such that the AdS boundary is located at $\rho\to\infty$, $x^\mu$ are boundary spacetime coordinates, $u^\mu\partial_\mu$ is a unit-normalised timelike vector to be identified with the fluid velocity \eqref{eq:MS-velocity}, and 
$\mathcal{G}_{\mu\nu}$ is a symmetric tensor transverse to the fluid velocity, $\mathcal{G}_{\mu\nu}u^\nu=0$.
The fluid/gravity construction proceeds by expanding $\mathcal{V}_\mu$ and $\mathcal{G}_{\mu\nu}$ in the number of boundary derivatives,
\begin{equation}
\label{fg_series}
\mathcal{V}_\mu=\sum_{n=0}^{\infty}\mathcal{V}^{(n)}_\mu,
\qquad
\mathcal{G}_{\mu\nu}=
\sum_{n=0}^{\infty}\mathcal{G}^{(n)}_{\mu\nu},
\end{equation}
where the superscript $(n)$ denotes terms containing $n$ derivatives of the boundary fields. The bulk Einstein equations can then be solved order by order in this gradient expansion.

The structure of the expansion is as follows \cite{Bhattacharyya:2007vjd,Bhattacharyya:2008mz}. At each order $n\geq1$, the bulk Einstein equations split into dynamical and constraint equations. The dynamical equations are ordinary differential equations in the radial coordinate $\rho$ that determine $\mathcal{V}^{(n)}_{\mu}$ and $\mathcal{G}^{(n)}_{\mu\nu}$, with sources constructed from $n$ boundary derivatives of lower-order data. The constraint equations, given by the mixed radial components
$E^{\rho}{}_{\nu}$ of the Einstein equations at order $n$, introduce no new unknowns. Instead, they are equivalent to conservation of the boundary stress tensor constructed from the bulk metric through order $n-1$:
\begin{equation}
\label{fg_constraints_order}
\left(E^{\rho}{}_{\nu}\right)^{(n)}=0\qquad\Longleftrightarrow\qquad
\nabla_{\mu} T^{\mu\nu}_{(n-1)}=0\,.
\end{equation}
Here $T^{\mu\nu}_{(n-1)}$ includes all hydrodynamic corrections containing up to $n-1$ derivatives. Crucially, this means that its conservation equation contains terms with up to $n$ derivatives. Consequently, the bulk metric at order $n$ can be constructed only if the boundary fluid satisfies the hydrodynamic equations of the stress tensor expanded to order $n-1$. In particular, the leading-order bulk metric imposes no hydrodynamic constraint, the first-order metric requires the ideal-fluid equations of Sec.~\ref{sec:boundary-collapse}, and the second-order metric would require the first-order viscous hydrodynamic equations. This is the precise sense in which an ideal-fluid evolution at the boundary is consistent with reconstructing the bulk metric through first order in boundary derivatives. Extending the bulk construction to second order would instead require including first-order viscous corrections in the boundary dynamics.

At leading, zeroth order in boundary derivatives, the functions entering the ansatz are
\begin{equation}
\label{fg_VG_LO}
\mathcal{V}^{(0)}_{\mu} = \frac{1}{2}\frac{\rho^2}{L^2} \left[
1-\frac{L^8}{(b \rho)^4} \right] \, u_{\mu}, \qquad
b = (\pi T)^{-1} ,
\qquad \mathcal{G}^{(0)}_{\mu\nu}
= \frac{\rho^2}{L^2} \Delta_{\mu\nu} \,.
\end{equation}
Here  $T$ is the local fluid temperature related to the energy density through \eqref{temperature},  and $\Delta_{\mu\nu}$ is the projector orthogonal to the fluid velocity introduced in \eqref{projector}. 
Substituting these expressions into the ansatz gives the leading-order bulk metric
\begin{equation}
\label{eq:bulk-leading}
ds^2
=
2A\,dt\,d\rho
-
A^2\frac{\rho^2}{L^2}
\left[
1-\frac{L^8}{(b \rho)^4}
\right]dt^2
+
\frac{\rho^2}{L^2} B^2\,dr^2
+
\frac{\rho^2}{L^2} R^2\,d\Omega^2\,.
\end{equation}
We adopt the standard holographic normalisation $G_5=\pi L^3/(2N^2)$. Hereafter we set the asymptotic AdS radius to unity, $L=1$, so that
\begin{equation}
    G_5 = \frac{\pi}{2N^2} \,.
    \label{G5}
\end{equation}
The first-order corrections $\mathcal{V}^{(1)}_{\mu}$ and $\mathcal{G}^{(1)}_{\mu\nu}$ are known in closed form for a conformal fluid on a flat boundary \cite{Bhattacharyya:2007vjd,Bhattacharyya:2008mz}. Since the curvature of the boundary metric first enters the bulk metric at second order in the gradient expansion \cite{Bhattacharyya:2008ji}, the first-order result for a curved boundary metric such as \eqref{eq:MS-metric} is obtained from the flat-space expression simply by replacing partial derivatives with covariant derivatives. The result is
\begin{equation}
\label{fg_VG_NLO}
\mathcal{V}^{(1)}_{\mu}
=
\rho\left(a_{\mu}-\frac{1}{3}\theta\,u_{\mu}\right),
\qquad
\mathcal{G}^{(1)}_{\mu\nu}
=
2\rho^2 b F(b\rho)\,\sigma_{\mu\nu}\,,
\end{equation}
where $\theta$, $\sigma_{\mu\nu}$ and $a_\mu$ are the expansion, shear tensor and acceleration defined in \eqref{expansion}, \eqref{shear} and \eqref{eq:acceleration}, respectively.\footnote{The combination $\mathcal{A}_{\mu}\equiv a_{\mu}-\frac{1}{3}\theta u_{\mu}$ appearing in $\mathcal{V}^{(1)}_{\mu}$ is the Weyl connection of conformal hydrodynamics \cite{Loganayagam:2008is}, which makes the Weyl covariance of the construction manifest.}
The function $F$ is given by
\begin{equation}
\label{F_def}
F(x)
\equiv
\int_x^\infty \frac{y^3-1}{y(y^4-1)}\,dy
=
\frac{1}{4}
\left[
\log\frac{(1+x)^2(1+x^2)}{x^4}
-2\arctan x+\pi
\right].
\end{equation}
It is regular at the horizon $x=1$ and behaves as $F(x)\to 1/x$ for large $x$. Consequently, near the AdS boundary the shear correction behaves as $2\rho\,\sigma_{\mu\nu}$ and is subleading relative to $\mathcal{G}^{(0)}_{\mu\nu}$. As at leading order, the metric is manifestly regular at $\rho=\pi T$. This follows from the fact that the coordinates in \eqref{fg_ansatz} are of ingoing Eddington--Finkelstein type, which allows the gradient expansion to remain regular across the horizon.

Notice also that the first-order expressions contain no explicit derivatives of the temperature. The ideal-fluid equations of motion have been used to trade these for gradients of the velocity through
\begin{equation}
\label{ideal_eom_T}
u^\mu\nabla_\mu\log T
=
-\frac{1}{3}\theta,
\qquad
\Delta_{\mu}^{\ \nu}\nabla_\nu\log T
=
-a_{\mu}\,.
\end{equation}
For the boundary metric \eqref{eq:MS-metric} and fluid velocity \eqref{eq:MS-velocity}, the first-order fluid gradients appearing above take the form
\begin{equation}
\label{MS_gradients}
a_{\mu}dx^\mu
=
\frac{\partial_r A}{A}\,dr,
\qquad
\theta
=
\frac{\partial_r U}{\partial_r R}
+
\frac{2U}{R},
\qquad
\sigma_{\mu\nu}dx^\mu dx^\nu
=
\frac{2}{3}\,\xi
\left(
B^2dr^2-\frac{1}{2}R^2d\Omega_2
\right),
\end{equation}
where
\begin{equation}
\label{shear_scalar}
\xi
\equiv
\frac{\partial_r U}{\partial_r R}
-
\frac{U}{R},
\qquad
\sigma_{\alpha\beta}\sigma^{\alpha\beta}
= \frac{2}{3}\xi^2 \,,
\end{equation}
is the only independent component of the shear tensor. In deriving these expressions we have used the definitions \eqref{eq:UGamma}, together with the relation
$\partial_t B/B=A\,\partial_r U/\partial_r R$, which follows from the $tr$-component of the boundary Einstein equations \eqref{eq:einstein-boundary}.

Putting everything together, the bulk metric through first order in boundary derivatives is
\begin{equation}
\label{bulk_metric_NLO}
\begin{split}
ds^2 = {}&
2A\,dt\,d\rho
-
A^2\rho^2
\left[
1-\frac{1}{(b \rho)^4}-\frac{2\theta}{3\rho}
\right]dt^2
+
2\rho\,\partial_r A\,dt\,dr
\\[2mm]
&
+
\rho^2B^2
\left[
1+\frac{4}{3}\,bF(b\rho)\,\xi
\right]dr^2
+
\rho^2R^2
\left[
1-\frac{2}{3}\,bF(b\rho)\,\xi
\right]d\Omega_2\,.
\end{split}
\end{equation}
Dropping the first-order terms reduces this expression to the leading-order metric \eqref{eq:bulk-leading}. The metric is an algebraic function of $\rho$ and of the boundary quantities $A$, $B$, $R$, $\varepsilon$, $\theta$, $\xi$, and $\partial_r A$, all of which are directly obtained from the numerical evolution described in Sec.~\ref{sec:boundary-collapse}. Unless stated otherwise, all bulk quantities and features shown in the rest of the paper are computed directly from \eqref{bulk_metric_NLO}, without further expanding them in boundary derivatives. This procedure retains certain higher-order contributions, but does not constitute a systematic calculation beyond first order in the gradient expansion.

Far from the origin, where the boundary spacetime approaches the FLRW cosmology \eqref{eq:FLRW-asymptotics} with fields \eqref{eq:FLRW-fields}, one has
\begin{equation}
a_\mu=0,
\qquad
\xi=0,
\qquad
\theta=3\dot a/a\,.
\end{equation}
Equation~\eqref{bulk_metric_NLO} then reduces to
\begin{equation}
\label{FLRW_NLO_check}
ds^2
=
2\,dt\,d\rho
-
\left(
\rho^2
-
\frac{2\dot a}{a}\,\rho
-
\frac{\pi^4T^4}{\rho^2}
\right)dt^2
+
\rho^2a^2
\left(
dr^2+r^2d\Omega_2
\right),
\qquad
T\propto \frac{1}{a}\,.
\end{equation}
This coincides with the exact bulk dual \eqref{eq:toy-bulk} of a conformal plasma on an FLRW background discussed in Appendix~\ref{app:toy}. The truncation at first order is a special consequence of conformal invariance. Because the fluid is conformal and the spatially flat FLRW geometry is Weyl-equivalent to Minkowski space, the homogeneous expanding state is itself Weyl-equivalent to a static thermal state: the expansion simply redshifts the local temperature as $T\propto a^{-1}$, without introducing shear, vorticity, or other nontrivial Weyl-covariant hydrodynamic data. For a non-conformal fluid this argument would not apply, since the FLRW expansion would represent genuine physical evolution rather than a Weyl transform of equilibrium. The first-order term $2\rho\,\dot a/a$ accounts for the corresponding Weyl connection in the bulk metric, after which no further gradient corrections are required. In particular, the EH of \eqref{FLRW_NLO_check} lies exactly at $\rho=\pi T$, as in \eqref{eq:toy-horizon}, whereas the leading-order metric reproduces this location only asymptotically at late times, as shown at the end of Appendix~\ref{app:toy}.

This exact result provides a useful benchmark for our numerical determination of the bulk horizons. In the asymptotic FLRW region, we recover their expected location to within one part in $10^4$, as discussed in App.~\ref{app:bulk EH}.

\subsection{Dynamical formation of a black funnel}
\label{sec:black-funnel}
With the reconstructed bulk metric in hand, we can follow the causal structure of the dual spacetime throughout the boundary collapse. We do so by locating the two bulk EHs and the bulk AH and tracking their evolution, with particular attention to the formation of the boundary EH. We parametrise a spatial cross-section of each horizon at fixed time as
\begin{equation}
\label{horizon_parametrization}
\rho=\sigma_{\rm H}(t,r),
\qquad
{\rm H}={\rm EH}_{\rm res},\,{\rm EH}_{\rm un},\,{\rm AH},
\end{equation}
where the subscripts ``res'' and ``un'' denote the restricted and unrestricted EHs, respectively.
Let $\mathcal{M}$ denote the bulk spacetime, $\mathcal{B}$ its entire conformal boundary, and $\mathcal{B}_{\rm ext}$ the portion of the boundary outside the boundary EH. The two bulk future EHs introduced in Sec.~\ref{intro} are defined by
\begin{equation*}
\mathcal{H}_{\rm res}=\partial J^-(\mathcal{B}_{\rm ext})\,,
\qquad
\mathcal{H}_{\rm un}=\partial J^-(\mathcal{B}) \,.
\end{equation*}
Here the causal pasts $J^-(\mathcal{B}_{\rm ext})$ and $J^-(\mathcal{B})$ are taken in the conformally completed spacetime, and their boundaries are taken relative to the bulk spacetime. As mentioned previously, unless otherwise specified we use EH to denote the restricted EH. Both EHs are located numerically by tracing future-directed null geodesics.

Moreover, we define capped MOTSs as those that are regular on the axis $r=0$, approach the homogeneous planar AH at large $r$, and do not reach the conformal boundary. The bulk AH is identified as the outermost of these surfaces. MOTSs anchored on the boundary are discussed separately in Sec.~\ref{sec:anchored}. The numerical procedures used to determine the bulk horizons are described in Appendix~\ref{app:bulk-horizons}.

\begin{figure}[t]
\centering
\includegraphics[width=0.95\columnwidth]{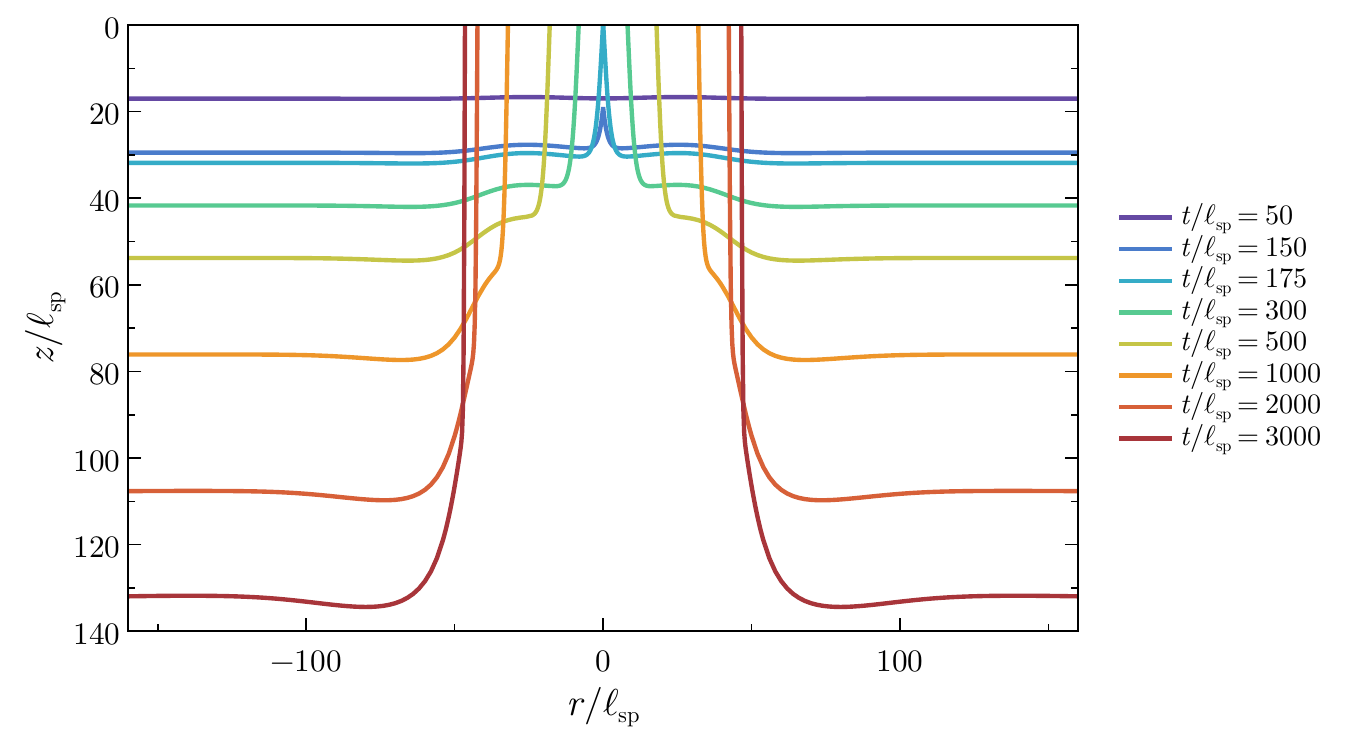}
\caption{\small Evolution of the bulk EH during gravitational collapse at the boundary, with the radial profile reflected about $r=0$ for visualisation purposes. The snapshots range from $t=50 \ellsp$ (purple) to $t=3000 \ellsp$ (dark red), with the boundary EH forming at $t\simeq174 \ellsp$. Near the origin, the bulk EH develops a protrusion that grows towards the boundary, reaches it at the time of formation of the approximate boundary EH within our numerical accuracy, and subsequently opens into a black funnel. Far from the origin, the bulk EH recedes deeper into the bulk as the asymptotic FLRW expansion dilutes the fluid.}
\label{fig:bulk-evolution}
\end{figure}

The evolution of the bulk EH is shown in Fig.~\ref{fig:bulk-evolution}. The holographic coordinate used in the figure is $z=1/\rho$, with the conformal boundary located at $z=0$, while $r$ is the boundary radial coordinate; the angular directions are suppressed by spherical symmetry. At early times the bulk EH is approximately planar, as expected when the effect of the central overdensity is small. As the collapse proceeds, two qualitatively different behaviours emerge. Far from the origin, the horizon recedes deeper into the bulk as the boundary fluid is diluted by the asymptotic FLRW expansion. Near the origin, by contrast, it develops a protrusion that grows towards the boundary, eventually reaches it, and subsequently opens up into a black funnel configuration \cite{Hubeny:2009ru,Hubeny:2009kz}.
\begin{figure}[t]
\centering
\begin{subfigure}{0.47\textwidth}
\centering
\includegraphics[width=\columnwidth]{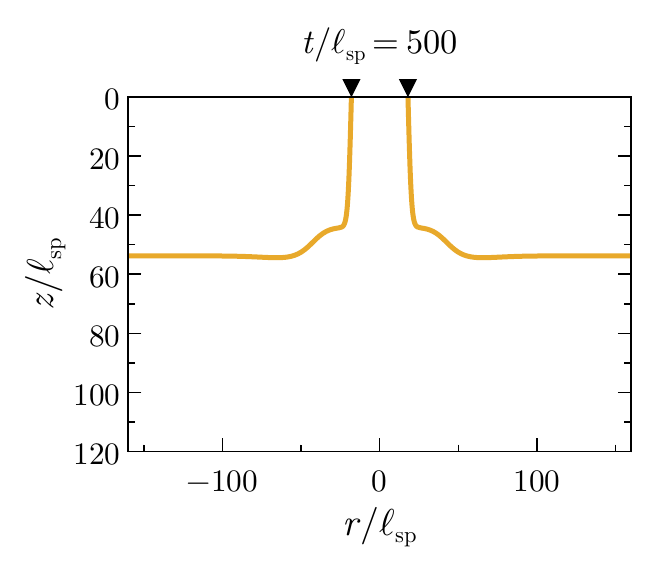}
\caption{}
\end{subfigure}\hfill
\begin{subfigure}{0.47\textwidth}
\centering
\includegraphics[width=\columnwidth]{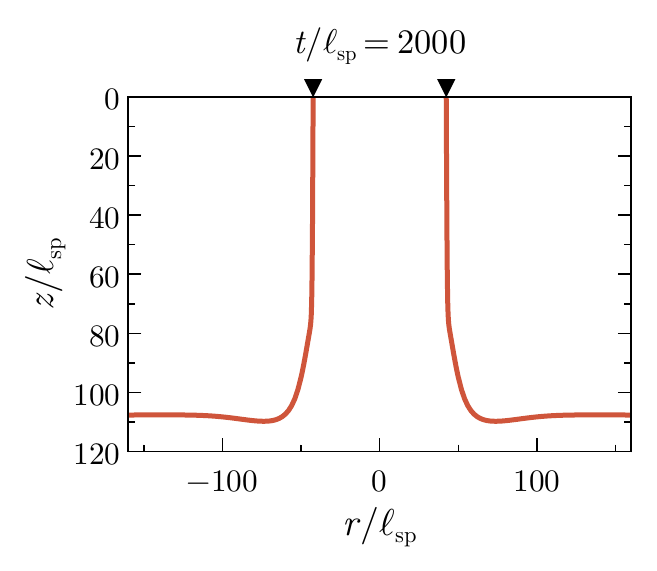}
\caption{}
\end{subfigure}
\caption{\small Comparison between the boundary and bulk EHs at an early time, $t=500\ellsp$, shortly after the formation of the boundary EH (a), and at a later time, $t=2000\ellsp$ (b). In both panels, the black inverted triangles at $z=0$ indicate the location of the approximate boundary EH, while the solid coloured curves represent the bulk EH. The intersection of the bulk EH with the conformal boundary coincides with the approximate boundary EH within our numerical accuracy.}
\label{fig:bulk-boundary-EH}
\end{figure}

This evolution closely tracks the causal structure of the boundary spacetime. Within our numerical accuracy, the bulk EH reaches the boundary at the same time, $t\simeq174\ellsp$, and at the same location, $r=0$, at which our approximate boundary EH first forms. This agreement persists at all subsequent times for which we can reliably locate the bulk EH, as illustrated in Fig.~\ref{fig:bulk-boundary-EH} for some representative times. The formation of a black hole through the intersection of a bulk horizon with a brane was also observed in the large-$D$ braneworld construction of \cite{Emparan:2023dxm}. As discussed in App.~\ref{app:bulk EH}, the accuracy of this agreement should be distinguished from the uncertainty in the location of the boundary EH itself, which arises from the finite duration of our simulation. The coincidence of the two horizons at the boundary may be related to the absence of bulk causal shortcuts established under certain assumptions by the Gao--Wald theorem \cite{Gao:2000ga}. This connection was also invoked in \cite{Bunting:2015sfa} in the context of holographic CFTs coupled perturbatively to dynamical boundary gravity. It would be interesting to investigate whether the assumptions of this theorem are satisfied in our setup.

\subsection{How good is the bulk solution?}
\label{sec:bulk-quality}

We now assess the quality of the reconstructed bulk geometry. For the holographic CFT considered here, the bulk dynamics is described by 5D Einstein gravity with a negative cosmological constant. The bulk Einstein equations therefore reduce to
\begin{equation}
\mathcal{R}_{mn}=-4G_{mn}\,,
\end{equation}
where $\mathcal{R}_{mn}$ and $G_{mn}$ are the 5D Ricci tensor and metric, respectively, and we have again set the asymptotic AdS radius to unity. It follows that an exact solution must satisfy
\begin{equation}
\mathcal{R}_{mn}\mathcal{R}^{mn}=80\,.
\end{equation}
To assess how accurately the reconstructed bulk geometry satisfies the Einstein equations, we evaluate this curvature invariant throughout the bulk and define the percentage deviation
\begin{equation}
\Delta_{\mathcal{R}^2}
=
100\times
\frac{\left|\mathcal{R}_{mn}\mathcal{R}^{mn}-80\right|}{80}\,.
\label{eq:ricci-deviation}
\end{equation}
Although agreement of this invariant with its exact value is a necessary but not sufficient condition for the Einstein equations to be satisfied, its deviation from this value provides a useful diagnostic of the quality of the fluid/gravity reconstruction.

\begin{figure}[t]
    \centering
    \begin{subfigure}[b]{0.45\textwidth}
        \centering
        \includegraphics[width=\linewidth]{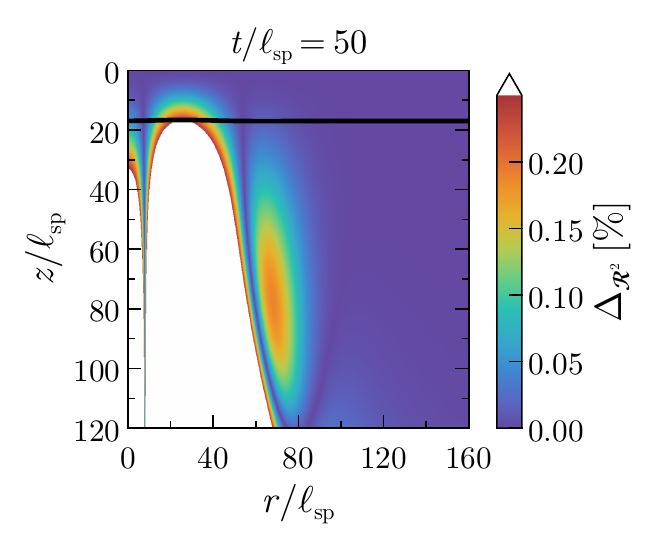}
        \caption{}
        \label{fig:riccisquared_a}
    \end{subfigure}\hfill
    \begin{subfigure}[b]{0.45\textwidth}
        \centering
        \includegraphics[width=\linewidth]{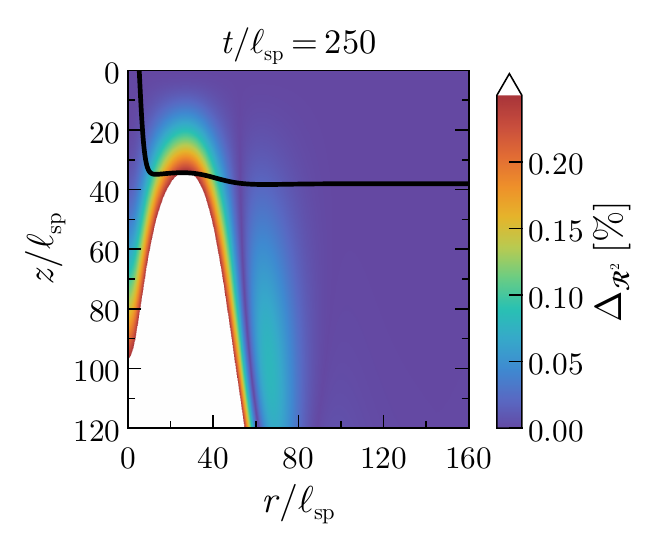}
        \caption{}
        \label{fig:riccisquared_b}
    \end{subfigure}

    \vspace{1em}

    \begin{subfigure}[b]{0.45\textwidth}
        \centering
        \includegraphics[width=\linewidth]{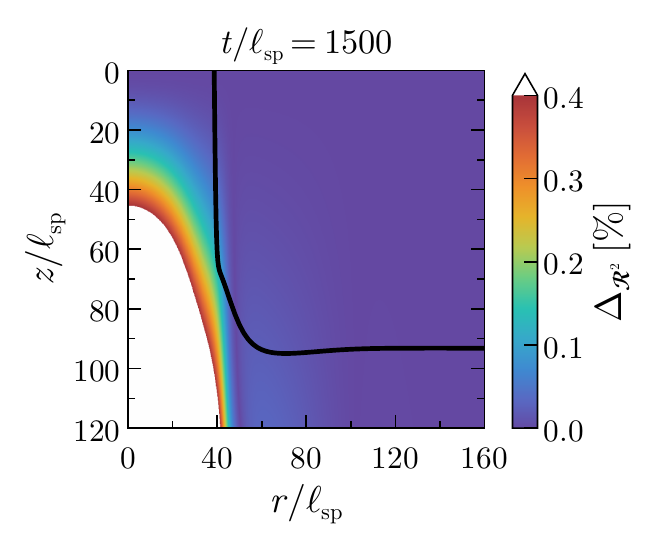}
        \caption{}
        \label{fig:riccisquared_c}
    \end{subfigure}\hfill
    \begin{subfigure}[b]{0.45\textwidth}
        \centering
        \includegraphics[width=\linewidth]{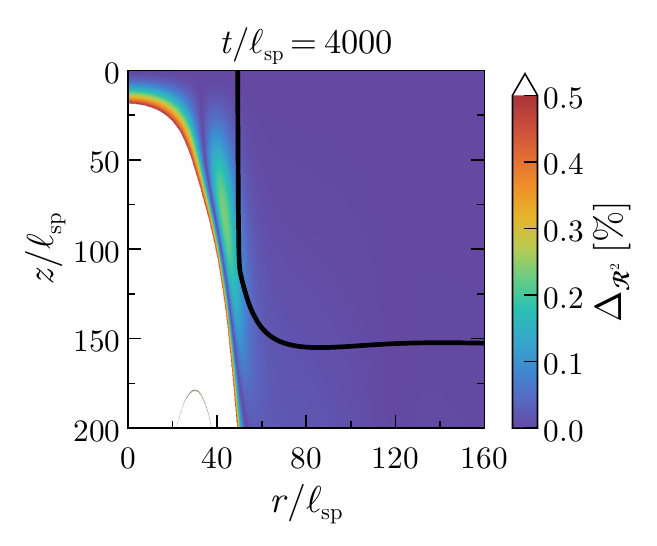}
        \caption{}
        \label{fig:riccisquared_d}
    \end{subfigure}

    \caption{\small Percentage deviation $\Delta_{\mathcal{R}^2}$ of $\mathcal{R}_{mn}\mathcal{R}^{mn}$ from its exact Einstein-gravity value, at four representative simulation times. The black curve denotes the bulk EH, and white regions correspond to values above the displayed colour range. The largest deviations occur behind the EH.}
    \label{fig:riccisquared}
\end{figure}

The results at four representative simulation times are shown in Fig.~\ref{fig:riccisquared}, with the bulk EH overlaid in black. As in the boundary analysis of Sec.~\ref{sec:hydro-corrections}, the largest deviations occur behind the bulk EH, in a region causally disconnected from the portion of the boundary outside the boundary EH. The deterioration of the fluid/gravity reconstruction in this region does not by itself signal a breakdown of the exterior reconstruction, but can affect the portions of the AH and the unrestricted EH that lie behind the restricted EH. Near the AdS boundary the deviations vanish, while throughout the region outside the EH they remain at the per cent level or below. Moreover, the error decreases as $r_m$ is increased: for the runs of Table~\ref{tab:initial-data}, the maximum outside the bulk EH at $t_{\rm AH}$ decreases from $0.50\%$ for $r_m=10\ellsp$ to $0.03\%$ for $r_m=50\ellsp$. This approaches the scaling $r_m^{-2}$ expected for a metric that solves the Einstein equations through first order in gradients, in line with the $r_m^{-1}$ scaling of the gradients described previously in Sec.~\ref{sec:hydro-corrections}.

\subsection{Event horizon versus apparent horizon}
\label{sec:bulk-AH-EH}
The bulk AH can likewise be determined on each time slice of the reconstructed geometry using the relaxation method described in App.~\ref{app: bulk AH}. The EHs and the AH are obtained by independent numerical procedures: both EHs are determined globally by tracing null geodesics and testing whether they reach the relevant region of the boundary (see App.~\ref{app:bulk EH}), whereas the AH is determined locally on each time slice by solving the marginally trapped-surface equation. The agreement between the unrestricted EH and the AH wherever they are expected to track one another therefore provides a useful cross-check of the reconstruction and the horizon-finding procedures.

\begin{figure}[t]
\centering
\includegraphics[width=0.95\columnwidth]{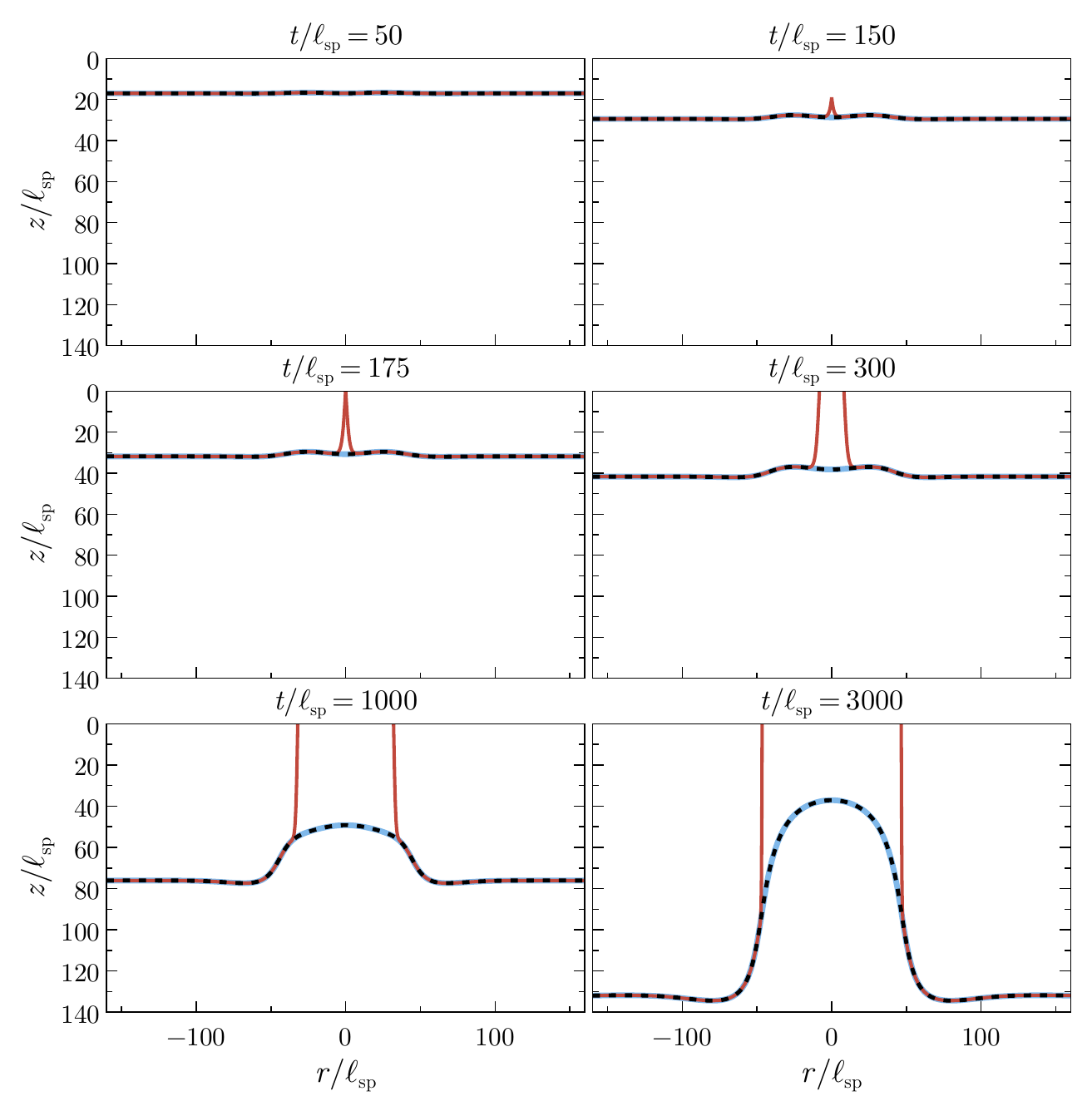}
\caption{\small Comparison of the restricted EH (solid red curves), the unrestricted EH (solid blue curves) and the bulk AH (dashed black curves) at several representative times. Away from the funnel region, all three horizons agree to high accuracy. Near the boundary black hole, the restricted EH reaches the boundary as soon as the boundary EH forms at $t\simeq174\ellsp$, whereas the AH and the unrestricted EH remain at a finite bulk depth and closely track each other throughout the evolution shown.}
\label{fig:EH_AH_evolution}
\end{figure}

Figure~\ref{fig:EH_AH_evolution} compares the restricted EH (solid red curves), the unrestricted EH (solid blue curves) and the AH (dashed black curves) at several representative times. Away from the funnel region, all three horizons agree to high accuracy. Near the boundary black hole, however, their behaviour differs markedly: while the restricted EH extends all the way to the boundary, both the AH and the unrestricted EH remain at a finite bulk depth and closely track each other over the time interval in which the EHs can be determined reliably. Their agreement in the regime of small gradients is consistent with the standard fluid/gravity result that the perturbatively constructed EH and AH coincide through first order in gradients \cite{Booth:2011qy}. To understand how the AH is expected to evolve beyond this time interval, it is useful to exploit its local character.

Indeed, as will be shown in Sec.~\ref{sec:capped-anchored}, the radial relaxation scale $1/\kappa$ of the capped AH is much shorter than the characteristic scale over which the boundary fields vary. Consequently, the position of the AH at each radial point is largely determined by the local values of the boundary fields, with little sensitivity to their values elsewhere. Its position can therefore be estimated by neglecting radial derivatives of $\sigma$ in the AH equation.\footnote{Note that this amounts to solving the equation $\mathcal{C}_0=0$ as defined in App.~\ref{app: bulk AH}.} When evaluated using the leading-order bulk metric, this condition amounts to finding the positive root of
\begin{equation}
\label{eq: local_horizon}
    1+\frac{2}{3}\theta z-\pi^4T^4z^4=0\,,
\end{equation}
with $z=1/\sigma$. When the first-order corrections to the bulk metric are included, the dependence on $\theta$ cancels through first order in gradients, yielding the simple result $\sigma\simeq\pi T$. The accuracy of this local approximation is remarkable: at $t\simeq4000\ellsp$, the position of the AH agrees with $\pi T$ to better than $10^{-4}$ everywhere.

This observation suggests a simple picture of the late-time evolution of the AH. Inside the boundary black hole, the fluid continues to contract and heat up as it approaches the singularity. As the local temperature grows without bound, we expect the corresponding portion of the bulk AH to approach the conformal boundary, with its area density per unit proper boundary volume diverging in the process.

Interestingly, in the Misner--Sharp slicing used here, the boundary singularity is expected to be reached at a finite value of the coordinate time $t$, despite the fact that the lapse tends to zero as the energy density diverges. To understand why, note that integrating \eqref{eq:A-constraint} with the normalisation $A\to1$ in the asymptotic FLRW region yields
\begin{equation}
\label{A-lapse}
A(t,r)=\left(\frac{\varepsilon_\infty(t)}{\varepsilon(t,r)}\right)^{1/4},
\end{equation}
where $\varepsilon_\infty(t)$ is the energy density in the asymptotic FLRW region, given by \eqref{eq:FLRW-asymptotics-c}. Suppose now that the energy density of a fluid element approaching the singularity grows as $\varepsilon\propto(\tau_s-\tau)^{-q}$, where $\tau$ is its proper time and $\tau_s$ is its value at the singularity. Since $\varepsilon_\infty\propto t^{-2}$, the lapse behaves as
\begin{equation}
A\propto t^{-1/2}(\tau_s-\tau)^{q/4}.
\end{equation}
Using $d\tau=A\,dt$ along the fluid worldline, we then obtain
\begin{equation}
\frac{dt}{\sqrt{t}}\propto
\frac{d\tau}{(\tau_s-\tau)^{q/4}}.
\end{equation}
Integrating both sides shows that $t$ remains finite as $\tau\to\tau_s$ provided that $q<4$. This condition is satisfied, for example, by both an isotropic, radiation-dominated FLRW crunch, for which $q=2$, and an anisotropic crunch in which the geometry asymptotically approaches a vacuum Kasner solution, for which $q=4/3$. The occurrence of singularities at finite coordinate time in this slicing is well known from simulations of primordial black-hole formation \cite{HernandezMisner1966,musco2005computations,MuscoMillerPolnarev2009,Harada1998}. A formal extrapolation of our fluid/gravity results therefore suggests that the AH approaches the AdS boundary at finite $t$. Of course, the hydrodynamic description, and with it the fluid/gravity reconstruction, breaks down before this happens. Importantly, however, this breakdown is confined to regions behind the boundary EH and the restricted bulk EH, respectively. 

The qualitatively different behaviour of the three horizons in the funnel region naturally raises the question of which of them, if any, reproduce the thermodynamic entropy density of the boundary fluid, as we now discuss.

\section{Thermodynamic entropy}
\label{sec:entropy}
Away from equilibrium, the notion of a local thermodynamic
entropy density is in general ambiguous, and correspondingly
there is no unique bulk horizon whose area must encode it.
Within the fluid/gravity correspondence, the area form of a bulk horizon can be used to construct an entropy current on the boundary \cite{Bhattacharyya:2008xc,Booth:2009ct,Booth:2011qy}.
In our setup, however, the ideal-fluid approximation implies
local thermal equilibrium and therefore provides a well-defined
entropy density on the boundary. We can thus ask which, if any,
of the three bulk horizons---the restricted EH, the unrestricted
EH and the AH---have an area density that reproduces this
quantity. Throughout this section, by AH we mean the capped
surface defined in Sec.~\ref{sec:bulk}. MOTSs anchored on the
boundary will be discussed separately in Sec.~\ref{sec:anchored}.

Before carrying out this comparison, it is useful to clarify the order in the gradient expansion at which the area should be evaluated. For the neutral conformal fluid considered here, there is no independent first-order correction to the local thermodynamic entropy density. Thus, within our approximation, the entropy current takes the form
\begin{equation}
J_s^\mu
=
N^2 s_{\rm th} u^\mu
+
\mathcal{O}(\partial^2),
\label{eq:entropy-current}
\end{equation}
where, as for the stress tensor in \eqref{eq:ideal-stress}, we have factored out the explicit $N^2$ scaling, so that $s_{\rm th}=O(N^0)$. In ideal hydrodynamics the entropy current is conserved for smooth solutions. Including the first-order viscous correction to the stress tensor would give rise to entropy production at second order in gradients,
\begin{equation}
\nabla_\mu J_s^\mu
=
\frac{2\eta}{T}
\sigma_{\mu\nu}\sigma^{\mu\nu}
+
\mathcal{O}(\partial^3)
=
\mathcal{O}(\partial^2),
\label{eq:entropy-production}
\end{equation}
where we have used the convention $T^{(1)}_{\mu\nu}=-2\eta\sigma_{\mu\nu}$. Thus the local entropy density itself receives no independent correction at first derivative order.

On the gravity side, all three horizons are determined using the bulk metric reconstructed through first order in boundary derivatives, Eq.~\eqref{bulk_metric_NLO}. However, the explicit first-order correction to their area element vanishes. Indeed, from \eqref{fg_VG_LO} and \eqref{fg_VG_NLO},
\begin{equation}
\mathcal{G}_{\mu\nu}
=
\rho^2 
\Delta_{\mu\nu}
+
2\rho^2 bF(b\rho)\sigma_{\mu\nu}
+
\mathcal{O}(\partial^2) \,.
\label{eq:G-area-expansion}
\end{equation}
For an induced metric of the form $h_{ij}=h^{(0)}_{ij}+\delta h_{ij}$, with $\delta h_{ij}=\mathcal{O}(\partial)$, the determinant satisfies
\begin{equation}
\sqrt{\det(h^{(0)}+\delta h)}
=
\sqrt{\det h^{(0)}}
\left[
1+
\frac{1}{2}
\left(h^{(0)}\right)^{ij}\delta h_{ij}
+
\mathcal{O}(\partial^2)
\right].
\label{eq:det-expansion}
\end{equation}
The first-order correction in \eqref{eq:G-area-expansion} is proportional to the shear tensor, which is transverse and traceless,
\begin{equation}
u^\nu\sigma_{\mu\nu}=0,
\qquad
\Delta^{\mu\nu}\sigma_{\mu\nu}=0.
\label{eq:shear-transverse-traceless}
\end{equation}
Since the horizon cross-section lies in the spatial subspace orthogonal to $u^\mu$, the second relation implies that the trace of its first-order metric correction vanishes. Therefore
\begin{equation}
\delta\sqrt{\det h}\big|_{\mathcal{O}(\partial)}=0.
\label{eq:no-first-order-area}
\end{equation}
Thus, although $\mathcal{G}^{(1)}_{\mu\nu}$ changes the geometry of the horizon cross-section, it does not change its area element at linear order in gradients.

This can be seen explicitly in our spherically symmetric geometry. Consider the horizon parametrisation introduced in \eqref{horizon_parametrization}. Since $dt=0$ on the cross-section and $g_{\rho\rho}=g_{\rho r}=0$ in the coordinates \eqref{fg_ansatz}, its induced metric follows directly from the spatial components of \eqref{bulk_metric_NLO}:
\begin{equation}
ds_{\rm H}^2
=
\sigma_{\rm H}^2 B^2
\left(
1+\frac{4}{3}X_{\rm H}
\right)dr^2
+
\sigma_{\rm H}^2 R^2
\left(
1-\frac{2}{3}X_{\rm H}
\right)d\Omega_2^2,
\label{eq:horizon-induced-metric}
\end{equation}
where
\begin{equation}
X_{\rm H}
\equiv
bF(b\sigma_{\rm H})\,\xi
=
\mathcal{O}(\partial).
\end{equation}
The corresponding area element is
\begin{align}
dA_{\rm H}
&=
\sigma_{\rm H}^3BR^2
\sqrt{
\left(
1+\frac{4}{3}X_{\rm H}
\right)
\left(
1-\frac{2}{3}X_{\rm H}
\right)^2
}
\,dr\,d\Omega
\nonumber\\[2mm]
&=
\sigma_{\rm H}^3BR^2
\Big[
1+\mathcal{O}(\partial^2)
\Big]
\,dr\,d\Omega,
\label{eq:horizon-area-gradient}
\end{align}
in agreement with the general argument above.

Accordingly, once the horizon location has been determined using the first-order bulk geometry, its area can consistently be evaluated using $\mathcal{G}^{(0)}_{\mu\nu}$. Keeping terms quadratic in $\mathcal{G}^{(1)}_{\mu\nu}$ would amount to retaining only part of the second-order correction while neglecting the genuine contribution from $\mathcal{G}^{(2)}_{\mu\nu}$. Notice, however, that the horizon location itself is still determined from the full first-order reconstructed metric.

For each of the three horizons, the Bekenstein--Hawking formula gives
\begin{equation}
dS_{\rm H}
=
\frac{dA_{\rm H}}{4G_5}.
\label{eq:BH-entropy}
\end{equation}
As for the boundary entropy density, we factor out the explicit $N^2$ scaling and define $s_{\rm H}=O(N^0)$ as the entropy per unit radial coordinate and unit solid angle through
\begin{equation}
dS_{\rm H}
=
N^2\,s_{\rm H}\,dr\,d\Omega.
\label{eq:horizon-radial-entropy-def}
\end{equation}
Using \eqref{G5} and \eqref{eq:horizon-area-gradient}, we then obtain
\begin{equation}
s_{\rm H}
=
\frac{B(t,r)R(t,r)^2}{2\pi}\,
\Big[\sigma_{\rm H}(t,r)\Big]^3
+\mathcal{O}(\partial^2),
\qquad
{\rm H}={\rm EH}_{\rm res},{\rm EH}_{\rm un},{\rm AH}.
\label{eq:sH}
\end{equation}

We now turn to the boundary fluid. The local thermodynamic entropy density is determined by
\begin{equation}
P=\frac{\varepsilon}{3},
\qquad
\varepsilon+P=T s_{\rm th},
\end{equation}
together with the equilibrium equation of state \eqref{temperature}, which relates the local temperature $T(t,r)$ to the local energy density $\varepsilon(t,r)$. This gives
\begin{equation}
s_{\rm th}
=
\frac{\pi^2}{2}T^3
=
\frac{(\pi T)^3}{2\pi}.
\label{eq:fluid-local-entropy}
\end{equation}
The entropy contained in the proper spatial volume element of a constant-$t$ boundary slice is therefore
\begin{equation}
dS_{\rm fluid}
=
N^2 s_{\rm th}\,B R^2\,dr\,d\Omega.
\end{equation}
Defining, in direct analogy with the bulk,
\begin{equation}
dS_{\rm fluid}
=
N^2\,s_{\rm fluid}\,dr\,d\Omega,
\end{equation}
we obtain
\begin{equation}
s_{\rm fluid}
=
\frac{B(t,r)R(t,r)^2}{2\pi} \,
\Big[\pi T(t,r)\Big]^3.
\label{eq:sbnd}
\end{equation}
Thus $s_{\rm fluid}$ and $s_{\rm H}$ are quantities of precisely the same type: entropy per unit radial coordinate and unit solid angle on the boundary and on the corresponding horizon cross-section, respectively. 
Equations \eqref{eq:sbnd} and \eqref{eq:sH} show that the two quantities differ only through the replacement $\pi T(t,r)\leftrightarrow\sigma_{\rm H}(t,r)$. Thus it is sufficient to compare
\begin{equation}
\pi T(t,r)\,,\qquad
\sigma_{{\rm EH}_{\rm res}}(t,r)\,,\qquad
\sigma_{{\rm EH}_{\rm un}}(t,r)\,,\qquad
\sigma_{\rm AH}(t,r).
\label{eq:entropy-comparison}
\end{equation}
This also makes manifest the equilibrium result: for a locally uniform black brane, whose horizon lies at $\rho=\pi T$, the bulk area density reproduces the fluid entropy density exactly.

\begin{figure}[t]
    \centering
    \begin{subfigure}[b]{0.47\textwidth}
        \centering
        \includegraphics[width=\linewidth]{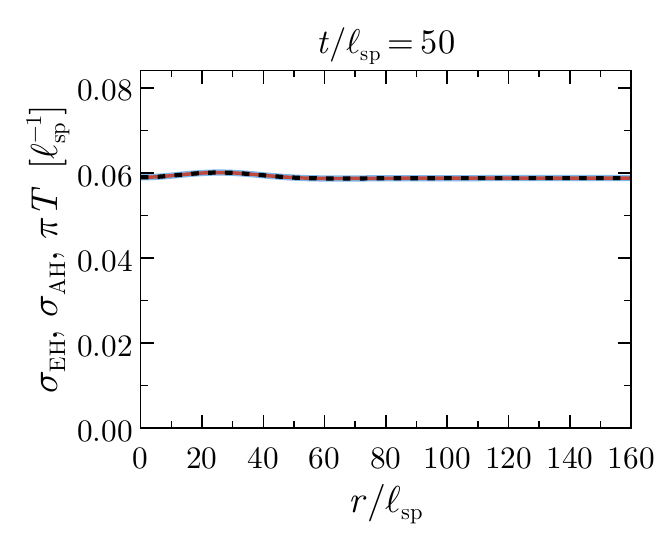}
        \caption{}
        \label{fig:entropy_a}
    \end{subfigure}\hfill
    \begin{subfigure}[b]{0.47\textwidth}
        \centering
        \includegraphics[width=\linewidth]{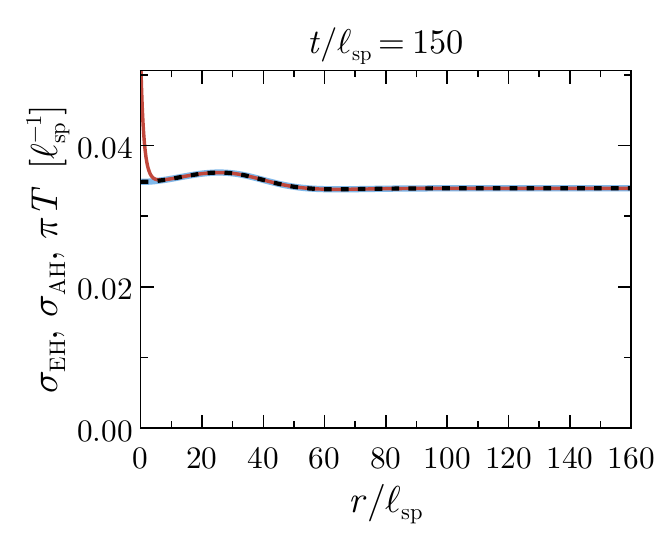}
        \caption{}
        \label{fig:entropy_b}
    \end{subfigure}

    \vspace{1em}

    \begin{subfigure}[b]{0.47\textwidth}
        \centering
        \includegraphics[width=\linewidth]{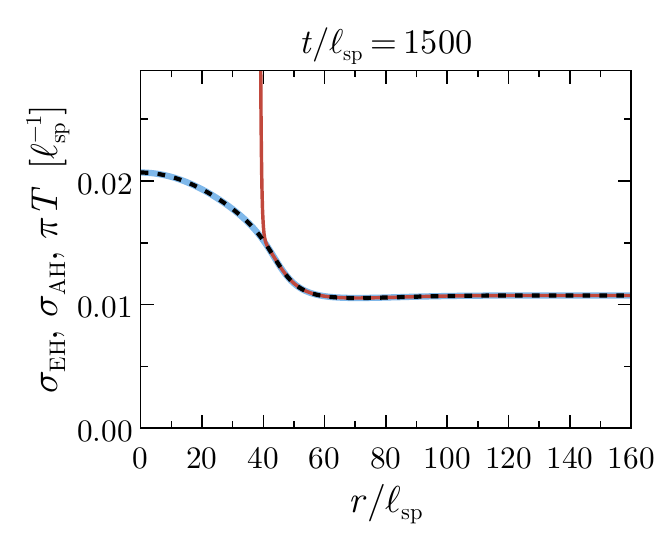}
        \caption{}
        \label{fig:entropy_c}
    \end{subfigure}\hfill
    \begin{subfigure}[b]{0.47\textwidth}
        \centering
        \includegraphics[width=\linewidth]{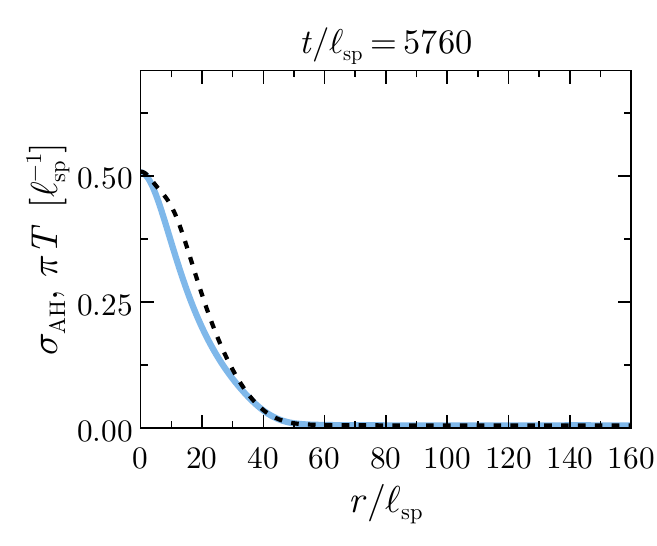}
        \caption{}
        \label{fig:entropy_d}
    \end{subfigure}
    \caption{\small Comparison of the radial entropy densities of the boundary fluid (blue), the restricted EH (red) and the bulk AH (dashed black) at four representative times. As follows from \eqref{eq:sH} and \eqref{eq:sbnd}, the corresponding entropy densities are obtained by cubing the plotted quantities and multiplying by the common factor $BR^2/(2\pi)$. At early times, all three quantities shown agree to high accuracy. As the boundary black hole forms, the EH entropy density departs from the fluid value and diverges once the bulk EH reaches the boundary, whereas the AH continues to track the finite fluid entropy density. Only towards the very end of the simulation, when gradients become large inside the boundary black hole and the fluid/gravity approximation begins to lose its validity, does an appreciable discrepancy develop between the AH and the fluid results, as illustrated in panel (d). The EH is not shown in this panel because, for $t\gtrsim5000\ellsp$, the remaining simulation time is insufficient to determine the fate of the null geodesics used to locate it.}
    \label{fig:entropy}
\end{figure}

Figure~\ref{fig:entropy} compares the entropy density of the boundary fluid with the area densities of the restricted EH and the AH at four representative times. At early times, all three quantities shown agree to high accuracy. As the boundary black hole approaches formation, however, the EH begins to depart from the fluid result, and once it reaches the boundary its area density diverges. By contrast, the AH remains at finite bulk depth and its area density continues to reproduce the fluid entropy density to high accuracy. Only towards the very end of our simulation, when gradients become large inside the boundary black hole and the fluid/gravity approximation begins to lose its validity, do these two quantities begin to differ appreciably.

The comparison with the unrestricted EH clarifies the origin of this discrepancy. As illustrated in Fig.~\ref{fig:EH_AH_evolution}, the unrestricted EH remains at finite bulk depth and agrees with the AH within our working precision. It follows from \eqref{eq:sH} that the area density of the unrestricted EH also reproduces the thermodynamic entropy density of the boundary fluid to good accuracy in the regime where the gradient expansion is reliable and the two horizons can be compared. Thus, the dramatic departure of the restricted EH from the fluid result reflects the exclusion of the interior of the boundary black hole from its causal definition, rather than a breakdown of local thermal equilibrium.

The agreement between the area densities of the AH and the unrestricted EH and the thermodynamic entropy density of the boundary fluid is consistent with the standard fluid/gravity correspondence. The advantage of the AH is that it is determined locally in time and its definition does not require a choice of boundary region. More generally, away from equilibrium, event and apparent horizons need not coincide, and several studies suggest that the AH provides a natural bulk object associated with a coarse-grained entropy of the dual field theory \cite{Booth:2005qc,Figueras:2009iu,Engelhardt:2017aux,Buchel:2017pto,Buchel:2019qcq}. Although the AH is in general foliation-dependent, the fluid/gravity construction provides a natural foliation defined by the congruence of ingoing null geodesics shot from the boundary \cite{Bhattacharyya:2007vjd}. In our setup, this is precisely the foliation selected by the ingoing Eddington--Finkelstein form of the metric \eqref{bulk_metric_NLO}. More generally, different choices of bulk slicing can be interpreted as corresponding to different coarse-grainings of the boundary state \cite{Engelhardt:2017aux}.

We emphasise that the thermodynamic entropy discussed in this section is that of the boundary quantum fields and does not include the Bekenstein--Hawking entropy of the boundary black hole.

\section{Entanglement and generalised entropy}
\label{sec:entanglement}
In this section we discuss the relation between the thermodynamic
entropy studied in the previous section and the entanglement
entropy of the boundary quantum fields. We examine how the latter
combines with the Bekenstein--Hawking entropy of the boundary
black hole to give the generalised entropy at leading order in
the gravitational derivative expansion, and discuss the relation
between these quantities and the area of the restricted bulk EH.

In terms of the 4D boundary action \eqref{eq:action}, the entropy of the quantum fields is associated with the QFT effective action $W_{\rm QFT}$, whereas the Einstein--Hilbert and Gibbons--Hawking terms give the Bekenstein--Hawking entropy of the boundary black hole,
\begin{equation}
S_{\rm BH}=\frac{A_2}{4G}\,,
\label{eq:boundary-BH-entropy}
\end{equation}
where $A_2$ is the area of a spatial cross-section of the boundary EH. More generally, the gravitational contribution to the entropy includes contributions from higher-curvature terms in the effective gravitational action \cite{Wald:1993nt}. The expression above corresponds to leading order in the gravitational derivative expansion.

The entropy of the quantum fields in the exterior region, which we denote by $S_{\rm QFT,out}$, and the gravitational contribution to the entropy are not separately cutoff-independent. Rather, the ultraviolet divergences of $S_{\rm QFT,out}$ are compensated by the renormalisation of the gravitational couplings \cite{Susskind:1994sm,Fursaev:1994ea} (see also the review \cite{Solodukhin:2011gn}), so that their combination, the generalised entropy, is independent of the ultraviolet cutoff:
\begin{equation}
S_{\rm gen}
=
\frac{A_2}{4G(\ell_{\rm UV})}
+
S_{\rm QFT,out}(\ell_{\rm UV})
+\cdots\,.
\label{eq:generalized-entropy}
\end{equation}
Here the ellipsis denotes the entropy contributions associated
with higher-curvature terms in the gravitational action.
The importance of including both the gravitational and the
quantum-field contributions was illustrated explicitly in
\cite{Emparan:2020znc}, where the first law of black-hole
thermodynamics was shown to hold for the generalised entropy
of quantum BTZ black holes but not for their gravitational
entropy alone. In what follows, $G$ without an explicit
cutoff argument denotes the renormalised Newton constant
used throughout this paper.

Holographically, the entanglement entropy (EE) of the quantum fields in the exterior region is computed by the area of the corresponding Hubeny--Rangamani--Takayanagi (HRT) surface \cite{Ryu:2006bv,Hubeny:2007xt}:
\begin{equation}
S_{\rm QFT,out}(\ell_{\rm UV})
=
\frac{A_3^{\rm HRT}(\ell_{\rm UV})}{4G_5}\,.
\label{eq:HRT-entropy}
\end{equation}
An important point is that this area computes the QFT contribution to the generalised entropy, not the generalised entropy itself. In particular, the gravitational contribution in \eqref{eq:generalized-entropy} is not automatically accounted for by the area of the HRT surface.

We expect $S_{\rm QFT,out}$ to contain an extensive contribution associated with the thermodynamic entropy of the exterior fluid. This expectation is particularly well motivated in the asymptotic FLRW region, where the bulk geometry is related by a coordinate transformation to that of a static planar black brane, as discussed in Sec.~\ref{sec: fluid-gravity construction}. For a thermal mixed state, the EE of a sufficiently large region reproduces the thermodynamic entropy to leading order in its volume, a contribution that is holographically encoded in the area of the portion of the extremal surface approaching the planar horizon \cite{Fischler:2012ca}. We therefore expect the HRT area to reproduce the extensive entropy of the asymptotic plasma. Whether it also reproduces the integral of the local thermodynamic entropy density throughout the exterior hydrodynamic region is an interesting question that we leave for future work. Since the exterior region extends to spatial infinity, the extensive entropy is infrared divergent. In the following, a common infrared regularisation of the bulk areas is understood.

We have not computed the HRT surface explicitly. Its detailed shape, however, is not needed to determine its leading ultraviolet divergence, which obeys the familiar area law for EE \cite{Bombelli:1986rw,Srednicki:1993im}. Indeed, the near-boundary metric in Fefferman--Graham coordinates takes the form
\begin{equation}
ds^2\simeq
\frac{L^2}{z^2}
\left[
dz^2+g_{\mu\nu}(x)dx^\mu dx^\nu
\right],
\qquad z\to0.
\label{eq:FG-near-boundary}
\end{equation}
The HRT surface is anchored on the boundary EH and, by virtue of its extremality, approaches the conformal boundary orthogonally with respect to the conformally rescaled bulk metric. Its leading area element is therefore
\begin{equation}
dA_3^{\rm HRT}
\simeq\frac{L^3}{z^3}\,dz\,dA_2\,,
\end{equation}
where $dA_2$ is the proper area element of the boundary horizon. Regulating the radial integral with an ultraviolet cutoff $z=\ell_{\rm UV}$ gives the leading area-law divergence
\begin{equation}
\mathrm{EE}_{\rm QFT}^{\rm div}
=
\frac{L^3}{8G_5}\frac{A_2}{\ell_{\rm UV}^2}
=
\frac{N^2}{4\pi}\frac{A_2}{\ell_{\rm UV}^2}\,,
\label{eq:EE-divergence}
\end{equation}
where we have restored the AdS radius in \eqref{G5}.

In our effective description there is a natural physical scale at which to make the separation between the gravitational and QFT contributions in \eqref{eq:generalized-entropy}: the species scale introduced in Sec.~\ref{sec:dynamical-boundary}. Parametrically,
\begin{equation}
\ell_{\rm sp}^2\sim G_{\rm eff}=GN^2\,,
\label{eq:species-EE}
\end{equation}
and therefore
\begin{equation}
G\sim\frac{\ell_{\rm sp}^2}{N^2}\,.
\label{eq:G-species}
\end{equation}
Choosing the ultraviolet cutoff to be of order the species scale, $\ell_{\rm UV}\sim\ell_{\rm sp}$, in \eqref{eq:EE-divergence} gives
\begin{equation}
\mathrm{EE}_{\rm QFT}^{\rm div}
\sim N^2\frac{A_2}{\ell_{\rm sp}^2}\,.
\label{eq:EE-species-QFT}
\end{equation}
On the other hand, using \eqref{eq:G-species}, the Bekenstein--Hawking entropy of the boundary black hole scales as
\begin{equation}
S_{\rm BH}=\frac{A_2}{4G}
\sim N^2\frac{A_2}{\ell_{\rm sp}^2}\,.
\label{eq:BH-species}
\end{equation}
Thus
\begin{equation}
\mathrm{EE}_{\rm QFT}^{\rm div}\sim S_{\rm BH}\,.
\label{eq:EE-species}
\end{equation}
The $N^2$ enhancement of the QFT entanglement entropy is compensated by the lowering of the gravitational cutoff from the Planck scale to the species scale. The connection between this parametric matching and the species problem has been discussed in \cite{Emparan:2006ni,Dvali:2008jb}. In particular, \cite{Dvali:2008jb} illustrated this mechanism explicitly for a four-dimensional holographic CFT coupled to induced gravity in a Randall--Sundrum setup.

The interpretation of black-hole entropy depends crucially on whether gravity is entirely induced by quantum matter or the gravitational action contains an independent contribution \cite{Jacobson:1994iw,Jacobson:2012ek}. In the former case, the entire black-hole entropy may be accounted for by the quantum degrees of freedom responsible for inducing gravity \cite{Frolov:1996aj}. A holographic realisation of this idea was provided by the braneworld construction of \cite{Emparan:2006ni}, in which the full entropy of a black hole localised on the brane was identified with the EE of the quantum fields across its horizon.

As emphasised in \cite{Emparan:2006ni}, this identification relies on two important properties of the braneworld construction. First, gravity on the brane is entirely induced, in the absence of an independent Einstein--Hilbert term in the original brane action. The effective Newton constant, the ultraviolet cutoff of the CFT and the number of CFT degrees of freedom are therefore related by the underlying braneworld construction, which also determines the higher-curvature terms in the induced gravitational action \cite{Myers:2013lva,Bueno:2022log}. Second, the geometry is static, and the spatial cross-section of the bulk EH on a time-reflection-symmetric slice coincides with the extremal surface computing the EE across the horizon of the black hole on the brane. The entropy of the latter, identified with the Bekenstein--Hawking entropy of the bulk black hole, is consequently equal to the EE, including contributions beyond the leading term in the gravitational derivative expansion on the brane.

Neither of these properties holds in our construction. First, the boundary gravitational action in \eqref{eq:action} is independently specified, and the renormalised Newton constant is not determined by the QFT. Consequently, there is no reason to expect the EE of the quantum fields to account for the entire entropy of the boundary black hole. The matching in \eqref{eq:EE-species} is parametric and does not establish an equality between the two entropies. Thus, even if our geometry were static and the bulk EH coincided with the extremal surface, its area would only account for the EE of the boundary quantum fields. The independent gravitational contribution to the generalised entropy would still have to be included.

Second, the dynamical nature of our geometry has important implications for the relation between the area of the restricted bulk EH and the EE. The difficulties associated with extending their identification beyond static geometries were already anticipated in \cite{Emparan:2006ni}. In our holographic setting, these difficulties can be understood geometrically: although cross-sections of the restricted EH and the HRT surface can be chosen to share the same boundary anchor, they are in general geometrically distinct surfaces. As we will now discuss, their leading area-law divergences nevertheless coincide for purely geometrical reasons. There is no reason, however, for this agreement to extend to their subleading divergences or to their ultraviolet-finite contributions.

The equality of the leading area-law divergences of
boundary-anchored MOTSs and the corresponding
extremal surfaces was established in \cite{Grado-White:2017nhs}.
In Appendix~\ref{app:leading-divergences} we give a related
geometrical argument for smooth cross-sections of the restricted
bulk EH. In our case, the null character of both the bulk and
boundary EHs ensures that the leading area element near the
conformal boundary coincides with that of the HRT surface
anchored on the same boundary sphere. Consequently,
\begin{equation}
\frac{A_3^{\rm EH,div}}{4G_5}
=
\frac{A_3^{\rm HRT,div}}{4G_5}
=
\frac{N^2}{4\pi}\frac{A_2}{\ell_{\rm UV}^2}\,.
\label{eq:EH-HRT-divergence}
\end{equation}
Here the superscript ``div'' refers exclusively to the leading
area-law divergence. This equality holds independently of the
choice of smooth bulk slicing that preserves the boundary anchor
and does not rely on any entropy interpretation of the
restricted EH.

The situation is different for the subleading ultraviolet divergences. In particular, the EE in four dimensions contains a logarithmic divergence whose coefficient is determined by the conformal anomaly and the geometry of the entangling surface \cite{Solodukhin:2008dh}. The corresponding contribution to the area of the restricted EH is instead determined by its near-boundary embedding and by the choice of bulk slicing. There is therefore no reason to expect these contributions to coincide. Analogous differences between the subleading divergences of extremal surfaces and those of other boundary-anchored surfaces have been found in \cite{Freivogel:2013zta,Grado-White:2017nhs}. Interestingly, in the presence of a Killing horizon on the boundary, the ultraviolet divergences of the area of the corresponding bulk causal horizon were shown in \cite{Bunting:2015sfa} to coincide with those of the HRT area. The argument relies, however, on a symmetry of the boundary geometry that is absent in our dynamical setup.

A further obstacle to a general identification of the restricted EH area with the EE is its slicing dependence. Even for a fixed boundary anchor, different bulk slicings select different spatial cross-sections of the restricted EH. Since the expansion of its null generators is generically nonzero in a time-dependent spacetime, the areas of these cross-sections need not coincide. In particular, a deformation of a cross-section along the null generators with compact support away from the boundary can change its area without affecting any of its ultraviolet divergences. By contrast, the HRT prescription is independent of the choice of bulk slicing. This ambiguity in the EH area is absent in the case of a Killing horizon, as in the static geometry of \cite{Emparan:2006ni}, since its null generators have vanishing expansion.

As discussed in Sec.~\ref{sec:entropy}, a similar ambiguity arises in the identification of the AH area with the thermodynamic entropy of the boundary fluid. In that case, however, the fluid/gravity construction provides a natural foliation and a natural map between the bulk horizon and the boundary, which allow us to associate a local entropy current with the area form of the horizon. Although the same foliation also selects a distinguished family of cross-sections of the restricted EH, there is no a priori reason why their areas should coincide with those of the corresponding HRT surfaces. Indeed, unlike the construction of the hydrodynamic entropy current from the area of a bulk horizon, the holographic prescription for the EE requires neither a choice of bulk foliation nor a local map between the bulk and the boundary.

Importantly, these differences need not disappear in the limit in which the semiclassical description of gravity becomes parametrically reliable. Smallness of the characteristic boundary gradients in units of the species scale does not imply that the geometry evolves slowly on the scale of the boundary black hole itself. Although the common leading area-law contribution may dominate the regulated areas in this limit, equality at this order does not imply equality of their subleading divergences or of their ultraviolet-finite contributions.

These observations do not exclude the possibility that the area of suitably chosen cross-sections of the restricted EH admits a coarse-grained entropy interpretation. A particularly relevant example is provided by \cite{Bunting:2015sfa}, where a coarse-grained generalised second law was established for a holographic CFT coupled to dynamical boundary gravity, working perturbatively around a boundary geometry possessing a Killing horizon. The QFT contribution to the generalised entropy in that construction is given by the renormalised area of a cross-section of the bulk EH selected by the causal holographic information prescription \cite{Hubeny:2012wa}. Whether a similar interpretation is applicable to the cross-sections of the restricted EH selected by our EF foliation, and how their areas compare with those of the corresponding HRT surfaces beyond the leading ultraviolet divergence, are interesting questions for future work.

\section{Marginally outer trapped surfaces anchored on the boundary}
\label{sec:anchored}

The bulk AH studied in Secs.~\ref{sec:bulk} and \ref{sec:entropy} is a capped surface: it is regular on the axis of symmetry, remains at finite bulk depth and approaches the homogeneous planar AH at large $r$. Once a black hole forms on the boundary, it is natural to ask whether the bulk also contains MOTSs that, like the restricted EH, reach the conformal boundary. More generally, boundary-anchored MOTSs are interesting because of their possible connection with a coarse-grained notion of entropy in the dual field theory \cite{Grado-White:2017nhs}.

As we will see, on the ingoing null slices of the fluid/gravity construction, a funnel-shaped MOTS exists for every boundary sphere, irrespective of the presence of a boundary black hole. These surfaces form a nested family, with no distinguished outermost member. We will also show that a droplet-type MOTS, or a droplet-type cross-section of the EH, requires the formation of caustics in the ingoing null congruence. Such caustics cannot be captured within the regime of validity of the gradient expansion at any finite order.

\begin{figure}[t]
\centering
\includegraphics[width=\textwidth]{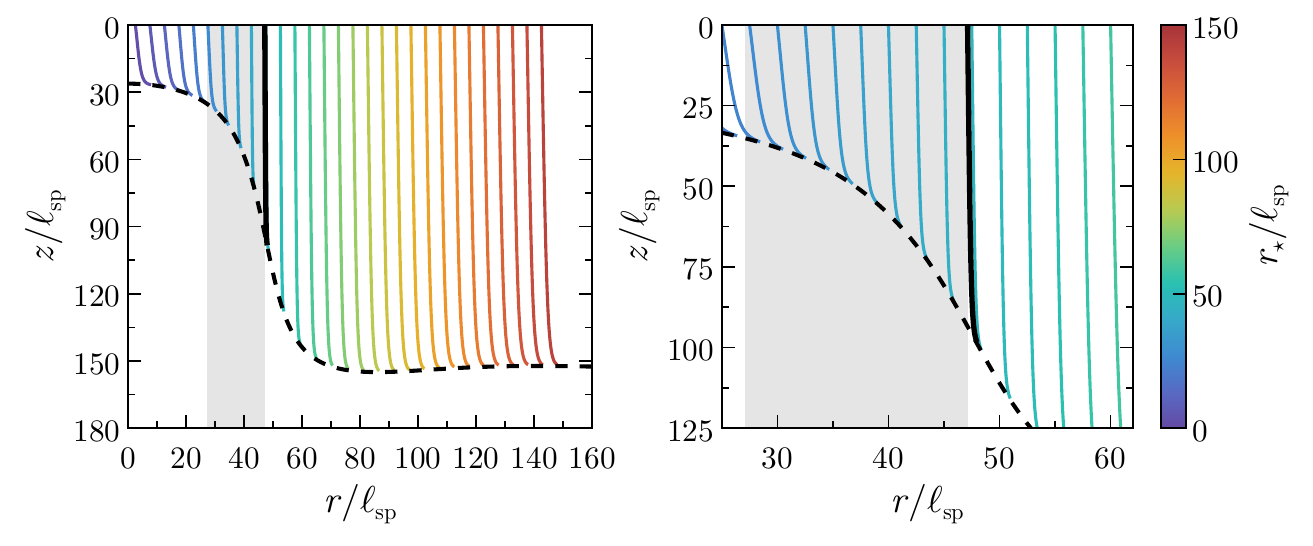}
\makebox[\textwidth][l]{\small
  \hspace{0.274\textwidth}\makebox[0pt]{(a)}
  \hspace{0.433\textwidth}\makebox[0pt]{(b)}}
\caption{\small MOTSs on the slice $t\simeq4000\ellsp$ of the reference collapse. The coloured curves show a family of funnel-type MOTSs anchored on boundary spheres of different radii $r_\star$, as indicated by the colour bar. Panel (a) displays every other member of a scan over anchor radii in the range $1\leq r_\star/\ellsp\leq150$. The solid black curve corresponds to the member anchored on the boundary AH, while the dashed black curve shows the capped bulk AH. Where the former approaches the latter to within the resolution of the figure, only the dashed curve is displayed. The shaded band indicates the region of the boundary that is trapped at this time. Panel (b) shows a close-up of this region. Note that anchored MOTSs exist irrespective of whether the anchor lies inside, on, or outside the boundary trapped region, and that all of them approach the capped AH away from their respective anchors.}
\label{fig:funnels}
\end{figure}

\subsection{Capped versus anchored surfaces}
\label{sec:capped-anchored}

Many standard results concerning MOTSs rely on the assumption that the
surfaces are closed, namely that they are compact and without boundary.
These include results concerning the relation between apparent and event
horizons~\cite{Hawking:1973uf,Wald:1984rg}, the properties of the outer
boundary of trapped regions~\cite{Kriele:1997,Andersson:2007fh}, and the
smooth evolution of MOTSs in time~\cite{Andersson:2005gq,Andersson:2007gy}. None of the bulk MOTSs considered here are compact. However, the nature of their noncompactness is fundamentally different in the capped and anchored cases.

To illustrate this distinction, imagine introducing an infrared regulator by compactifying the boundary spatial directions on a sufficiently large three-torus. The capped surfaces would then become compact and boundaryless, whereas the anchored surfaces would remain noncompact because they extend all the way to the conformal boundary. Thus, the noncompactness of the capped surfaces is essentially an infrared feature of our setup, whereas that of the anchored surfaces is intrinsic to their ultraviolet behaviour.

Let us first consider the capped AH. Its asymptotic behaviour at large $r$ is fixed by that of the planar AH dual to a homogeneous plasma in an FLRW universe. Recall from \eqref{horizon_parametrization} that, on each constant-$t$ slice, we parametrise the surface as $\rho=\sigma(r)$, or equivalently as $z=1/\sigma(r)$. Requiring the outgoing null expansion to vanish yields the second-order ordinary differential equation \eqref{eq:bulk-AH-general}. The two boundary conditions follow from regularity on the axis of symmetry, which requires $\partial_r\sigma=0$ at $r=0$, and from the requirement that the surface approach the planar AH as $r\to\infty$.

At first order in gradients, the planar AH is located at $\sigma=\pi T$. To understand how the capped AH approaches this asymptotic solution, we linearise the MOTS equation around the planar AH at large $r$. This yields two independent modes of the form $\delta\sigma\propto e^{\pm\kappa r}/r$. At leading order in the gradient expansion we find
\begin{equation}
\kappa^2=B^2\,\frac{6\pi^4T^4z^4-\theta z}{z^2}\,,
\label{eq:kappa}
\end{equation}
where the right-hand side is evaluated on the planar solution. Since $\kappa^2>0$, one mode grows exponentially with $r$, whereas the other decays exponentially. Requiring the absence of the growing mode supplies the second boundary condition.

The scale $1/\kappa$ characterises the radial coordinate distance over which the AH adjusts to variations in the boundary fields. In regions where these fields vary slowly, we can estimate a local relaxation scale by evaluating \eqref{eq:kappa} on the local root of \eqref{eq: local_horizon}. At $t\simeq4000\ellsp$ in our reference run, $\kappa$ ranges from about $1/\ellsp$ far from the collapsing region to about $8/\ellsp$ near the boundary AH. The corresponding relaxation scale is much shorter than the scale over which the boundary fields vary. As discussed in Sec.~\ref{sec:bulk-AH-EH}, this explains why the position of the AH is largely determined by the local values of the boundary fields.

The important point for our purposes is that the two boundary conditions leave no continuous free parameter in the determination of the capped surface. In this practical sense, the capped AH behaves like a closed MOTS, despite its noncompactness.

The situation is different for surfaces that reach the conformal boundary. Let $r_\star$ denote the radius of the boundary sphere on which such a surface is anchored, so that $z(r_\star)=0$ (see Fig.~\ref{fig:funnels}). As shown in App.~\ref{app:bulk anchored}, the MOTS equation admits a local solution near the boundary for any choice of $r_\star>0$, with one additional free coefficient controlling the shape of the surface. Requiring the surface to approach the planar AH at large $r$ imposes a condition on this coefficient but leaves the anchor radius $r_\star$ undetermined. Thus, unlike in the capped case, the boundary conditions allow for a continuous family of surfaces labelled by $r_\star$. We will refer to these surfaces as ``anchored MOTSs''. Their existence and properties are examined in the next subsection.

\subsection{Funnels on ingoing null slices}
\label{sec:funnels}

Figure~\ref{fig:funnels} shows the anchored MOTSs on the slice $t\simeq4000\ellsp$ of our reference collapse, computed using the method outlined in App.~\ref{app:bulk anchored}. At this time, the trapped region on the boundary is a spherical shell extending over $27.1\lesssim r/\ellsp\lesssim47.1$, whose outer edge corresponds to the boundary AH.

Remarkably, we find a funnel-shaped MOTS for every anchor radius that we have explored, $1\leq r_\star/\ellsp\leq150$, irrespective of whether the anchor lies inside, on, or outside the boundary trapped region. All these surfaces leave the conformal boundary with slope $dz/dr=B$, corresponding to an angle of $45^\circ$ with the boundary when expressed in terms of proper radial distance. Away from their respective anchors, they approach the capped AH exponentially over a characteristic radial distance of order $1/\kappa$. Moreover, the surfaces form a nested family: they do not intersect and all lie between the conformal boundary and the capped AH. Finally, note that here results obtained with the leading- and first-order bulk metrics differ by less than one per cent.

Repeating the computation of these anchored MOTSs at several times between $2000\ellsp$ and $5500\ellsp$ yields the same qualitative picture. In particular, the existence of these nested funnels does not require the presence of a boundary AH, which only forms at $t\simeq3438\ellsp$.

The existence of a continuous family of funnels can be understood analytically in the regime where the radial scale over which the MOTS varies is much shorter than both the scale of variation of the boundary fields and the distance from the axis. In this regime, we can treat the boundary fields as locally constant and neglect the $Pzz'$ term in the leading-order MOTS equation \eqref{eq:z-LO}, while retaining the $zz''$ and $z'^2$ terms. Here a prime denotes a derivative with respect to $r$. The resulting equation admits a first integral which, for a solution approaching the planar AH, takes the form
\begin{equation}
\left(\frac{z'}{B}\right)^2=(1-y)^2\Big[1+(2+\tau)\,y+(3+2\tau)\,y^2\Big]\,,\qquad y=\frac{z}{z_{\rm p}}\,,\quad \tau=\theta z_{\rm p}\,,
\label{eq:first-integral}
\end{equation}
where $z_{\rm p}$ denotes the local position of the planar AH. This equation describes a surface that leaves the conformal boundary ($y=0$) with slope $z'=B$ and approaches the planar AH ($y=1$) exponentially. The latter behaviour follows from linearising the equation around $y=1$, which yields $1-y\propto e^{-\kappa r}$, with precisely the same inverse relaxation length $\kappa$ as in \eqref{eq:kappa}. Since the equation in this approximation has no explicit dependence on $r$, translating the solution along the radial direction generates another solution with a different anchor radius. This provides a simple explanation for the continuous family of surfaces found numerically. Indeed, the numerical profiles obtained by solving the full MOTS equation agree with this analytic approximation to within a few per cent, except for anchors very close to the axis, where the neglected terms become important.

Perhaps more strikingly, a family of boundary-anchored MOTSs
already exists in pure AdS, in the absence of both a boundary
black hole and a thermal plasma. On an ingoing null slice of
Poincar\'e AdS$_5$, with spherical coordinates on the flat
boundary, the surface
\begin{equation}
z=\frac{r^2-r_\star^2}{2r_\star}
\label{eq:AdS-funnel}
\end{equation}
solves the MOTS equation exactly for any anchor radius
$r_\star>0$. Geometrically, it is the intersection of the
constant-$t$ slice with the bulk future light cone of the
boundary point $(t-r_\star,r=0)$. This light cone is a Killing
horizon of AdS associated with the dilatation symmetry
about this boundary point \cite{Banerjee:2015opa}
and hence has vanishing expansion. The presence of a thermal
plasma modifies the shape of the anchored surfaces: instead
of extending to arbitrarily large $z$ as in pure AdS, they
bend over and asymptotically approach the planar AH at a
depth $z\sim1/\pi T$.

These observations have several implications. First, the anchored MOTSs cannot be identified with the bulk AH in the usual sense. Within the family that we have found, increasing the anchor radius generates a surface that lies outside the previous one. Thus, without specifying the anchor, there is no natural criterion for selecting a particular member of the family. Moreover, the region enclosed by an anchored MOTS need not be causally disconnected from the exterior of the boundary black hole. Indeed, by choosing an anchor outside the boundary EH, one encloses portions of the bulk arbitrarily close to the boundary that can still communicate with the boundary exterior.

Second, these surfaces provide a local-in-time analogue of the restricted bulk EH, in the sense that their determination requires additional information about a boundary region. When a boundary black hole is present, two particularly natural choices are to anchor the MOTS on the boundary AH or on the boundary EH. If the boundary black hole becomes quasi-stationary, we expect these two choices to become equivalent. It would be interesting to investigate whether the corresponding anchored MOTSs also approach the restricted bulk EH in this regime.

Third, the area density of the anchored MOTSs exhibits two qualitatively different behaviours. Far from the anchor, it approaches that of the capped AH, which reproduces the thermodynamic entropy density of the boundary fluid within the regime of validity of our approximation. Near the anchor, by contrast, the area element on a constant-$t$ slice diverges as
\begin{equation}
dA_3\simeq\frac{BR^2}{z^3}\,dr\,d\Omega.
\end{equation}
Using the near-boundary relation $dz/dr=B$, we see that introducing a cutoff at $z=\ell_{\rm UV}$ yields a leading divergent contribution to the area of
\begin{equation}
A_3^{\rm div}\simeq\frac{A_2}{2\ell_{\rm UV}^2}\,,
\end{equation}
where $A_2$ is the proper area of the anchor sphere. Upon division by $4G_5$, this reproduces the leading area-law divergence of the entanglement entropy associated with the same anchor, in accordance with the general results of \cite{Grado-White:2017nhs}.

The fact that the area of these surfaces captures both the leading ultraviolet divergence of the entanglement entropy and the local thermodynamic entropy density far from the anchor is consistent with the proposal of \cite{Grado-White:2017nhs} that boundary-anchored MOTSs encode a coarse-grained notion of entropy of the associated boundary subregion. It would be interesting to investigate this connection further in our dynamical setting and, in particular, to identify the corresponding coarse-graining prescription.

\subsection{Droplets and caustics}
\label{sec:droplets-caustics}

\begin{figure}[t]
\begin{center}
\includegraphics[width=0.95\columnwidth]{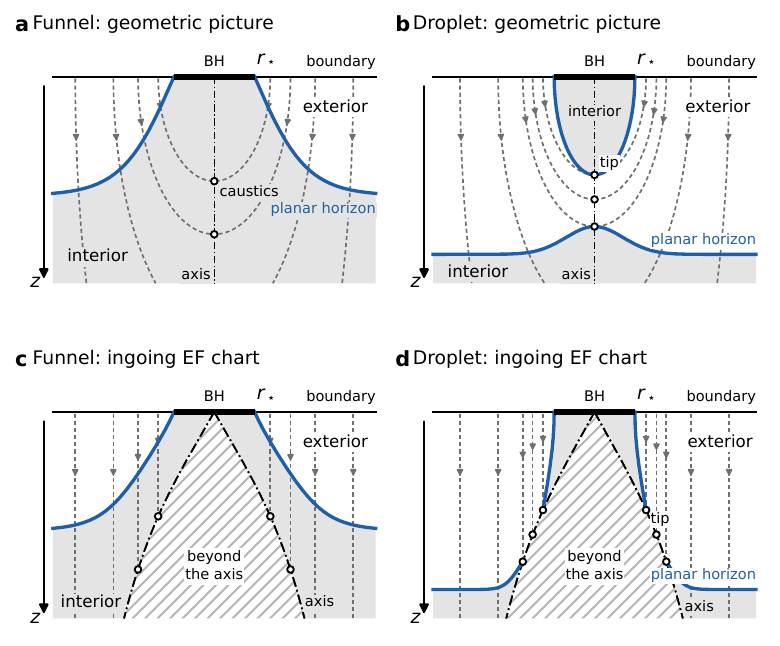}
\caption{\small Schematic representation of funnel-type (left) and droplet-type (right) surfaces anchored on the boundary at $r=r_\star$. Each panel shows a section through the axis of a spherically symmetric geometry, with antipodal points of the same sphere represented on either side of the axis. The holographic coordinate $z=1/\rho$ increases downwards. Blue curves represent the horizon cross-sections, grey regions their interiors, and the thick black segment the boundary black hole. Dashed lines represent the ingoing null generators and circles indicate caustics. The top row shows the geometrical picture, with a straight axis. The bottom row shows the same geometries in ingoing EF coordinates, in which the generators are vertical, the axis is represented by the dash-dotted curves, and the hatched regions are not covered by the null slice.}
\label{fig:funnel-droplet}
\end{center}
\end{figure}

The geometrical distinction between a funnel and a droplet is illustrated in the top row of Fig.~\ref{fig:funnel-droplet} (see \cite{Hubeny:2009ru,Hubeny:2009kz}). Whereas a funnel connects the boundary black hole to the planar horizon, a droplet remains disconnected from the latter. In spherical symmetry, a droplet-type surface anchored at $r_\star>0$ caps off on the axis of symmetry at a point that we will refer to as its tip.

The inability of the fluid/gravity correspondence to describe black droplets was anticipated in \cite{Hubeny:2010ry}. Moreover, a connection between the formation of disconnected horizons and the development of caustics in the ingoing null congruence was suggested in \cite{Chesler:2013lia} in the context of characteristic numerical evolutions in AdS. Here we will make the connection between these two observations explicit. We will first show that a droplet-type MOTS on an ingoing null slice requires the congruence that generates the slice to develop caustics on the axis of symmetry. This is a purely geometrical result, independent of the fluid/gravity approximation. We will then explain why the formation of these caustics cannot be captured within the regime of validity of the gradient expansion.

Recall that the constant-$t$ slices of the fluid/gravity construction are null hypersurfaces generated by ingoing null geodesics launched from the conformal boundary. Their tangent vector is $l_{\rm in}=-A^{-1}\partial_\rho$, and the expansion of the congruence is
\begin{equation}
\Theta_{\rm in}=-\frac{1}{A}\,\partial_\rho\log\!\left(\sqrt{g_{rr}}\,g_\Omega\right).
\label{eq:Theta-in}
\end{equation}
See App.~\ref{app: bulk AH} for further details. An important property of a null hypersurface is that the expansion of its generators at a given point is independent of the particular spatial cross-section through that point.

In an exact solution of the bulk Einstein equations, the asymptotically AdS behaviour of the metric ensures that $\Theta_{\rm in}$ is negative sufficiently close to the conformal boundary. Moreover, since $\mathcal{R}_{mn}k^mk^n=0$ for any null vector $k$ in vacuum gravity with a cosmological constant, the Raychaudhuri equation implies
\begin{equation}
\frac{d\Theta_{\rm in}}{d\lambda}\leq-\frac{1}{3}\Theta_{\rm in}^2\,,
\end{equation}
where $\lambda$ is an affine parameter along the ingoing null geodesics. Thus, the expansion remains strictly negative along each generator as long as the congruence remains regular.

It is instructive to verify this property directly for the metric reconstructed using fluid/gravity. At leading order in the gradient expansion, $\Theta_{\rm in}=-3/(A\rho)$, which is manifestly negative. Evaluating \eqref{eq:Theta-in} on the first-order metric \eqref{bulk_metric_NLO} and introducing the dimensionless variables $u=b\rho$ and $s=b\xi$, we obtain
\begin{equation}
-\frac{A}{b}\Theta_{\mathrm{in}} = \frac{3}{u} - \frac{4}{3} \frac{F(u)F'(u)s^2}{\left(1 + \frac{4}{3}sF(u)\right)\left(1 - \frac{2}{3}sF(u)\right)},
\end{equation}
where $F$ is defined in \eqref{F_def}. Since $F>0$ and $F'<0$, the second term on the right-hand side is non-negative wherever the transverse metric is positive definite. Consequently, $\Theta_{\rm in}\leq-3/(A\rho)<0$.

The negativity of $\Theta_{\rm in}$ has an important geometrical consequence. Consider a generator of the null slice that intersects a MOTS at a regular point of the congruence. At the intersection point, the generator is necessarily one of the two null normals to the MOTS. If it were crossing the surface from its interior to its exterior, it would be the outgoing null normal. The MOTS condition would then require $\Theta_{\rm in}=0$, in contradiction with the result above. Thus, along its regular portion, a generator can only cross a MOTS from its exterior to its interior and can therefore do so at most once.

Consider now a droplet-type MOTS anchored on a boundary sphere of radius $r_\star>0$, as illustrated in Fig.~\ref{fig:funnel-droplet}(b). The generator launched from the centre of the boundary initially runs along the axis of symmetry and starts inside the droplet. If the congruence remained regular all the way to the tip, this generator would cross the MOTS from its interior to its exterior, which we have just shown to be impossible. Hence, the congruence cannot remain regular all the way to the tip.

The geometrical picture is particularly transparent if we follow the generators that intersect the droplet from its exterior. These originate on boundary spheres outside the anchor sphere. As their intersection points approach the tip, the corresponding two-spheres on the MOTS shrink to zero size. Thus, at the tip, the generators launched from a boundary sphere of nonzero radius must converge to a single point on the axis of symmetry. This point is a caustic of the ingoing null congruence, at which $g_\Omega$ vanishes at finite bulk depth along generators labelled by $r>0$.

The same argument applies to a droplet-type cross-section of the EH, since a future-directed causal curve can cross the EH from its exterior to its interior but not in the opposite direction.

The role of these caustics can be further understood by comparing panels (a) and (b) of Fig.~\ref{fig:funnel-droplet}. In the funnel geometry, the generators that reach the axis do so only after crossing the horizon. In the droplet geometry, by contrast, generators can reach the axis in the exterior region between the droplet and the planar horizon. At the tip of the droplet, the convergence of the generators onto the axis occurs precisely at the horizon.

This geometrical picture has a particularly simple representation in the ingoing EF coordinates used in the fluid/gravity construction, as illustrated in the bottom row of Fig.~\ref{fig:funnel-droplet}. In these coordinates, $r$ labels the boundary sphere from which a generator is launched and remains constant along it. Thus, all generators are represented by vertical lines. Their convergence onto the axis at a nonzero value of $r$ manifests itself as the bending of the axis away from $r=0$. At such a point $g_\Omega$ vanishes and the EF chart becomes singular. The locus of these caustics is represented by the dash-dotted curves, and the hatched regions beyond them are not covered by the null slice.

We can now understand why the fluid/gravity construction employed in this work cannot capture the formation of a droplet on these slices. At any finite order in the gradient expansion, the angular component of the bulk metric takes the form
\begin{equation}
g_\Omega=\rho^2R^2[1+\mathcal{O}(\partial)]\,.
\end{equation}
For the approximation to remain reliable, the corrections to the leading-order metric must be perturbatively small. Therefore, as long as the boundary geometry is regular and $R(t,r)>0$ for $r>0$, the angular metric component cannot vanish at finite bulk depth along a generator labelled by $r>0$. The axis of symmetry consequently remains at $r=0$ throughout the region of validity of the gradient expansion. The caustic required at the tip of a droplet cannot form within this region. This is the structural reason why no droplets appear in Sec.~\ref{sec:droplets}.

One might wonder whether the formal vanishing of the first-order factor $1-\frac{2}{3}bF(b\rho)\xi$ in \eqref{bulk_metric_NLO} at sufficiently large positive shear could be interpreted as the formation of a caustic. There are two reasons why this is not the case.

First, recall that $g_\Omega$ is the square of the proper radius of the two-spheres. At a regular caustic on the axis of symmetry, the EF coordinate system breaks down but the individual geodesics remain smooth. For generators that reach the axis with finite, nonzero transverse velocity, the proper radius of the two-spheres vanishes linearly in $|\lambda-\lambda_{\rm c}|$, where $\lambda_{\rm c}$ is the affine parameter at the caustic. Consequently, $g_\Omega\propto(\lambda-\lambda_{\rm c})^2$. Since $\rho$ is linearly related to the affine parameter along each generator, this translates into a double zero $g_\Omega\propto(\rho-\rho_{\rm c})^2$. By contrast, the first-order factor $1-\frac{2}{3}bF(b\rho)\xi$ develops a simple zero, at which the proper radius vanishes with an infinite derivative with respect to the affine parameter and beyond which the angular directions acquire the wrong signature.

Second, we could equally well write the angular component of the first-order bulk metric as
\begin{equation}
g_\Omega=\rho^2R^2\exp\left[-\frac{2}{3}bF(b\rho)\xi\right].
\end{equation}
The two expressions differ only at second and higher orders in gradients, yet the latter never vanishes at finite $\rho>0$ for finite boundary fields. The appearance of a zero in one expression but not in the other therefore reflects the ambiguity in extrapolating the gradient expansion beyond its regime of validity.

In any case, for such a zero to occur outside the local brane horizon, the shear would have to satisfy $\xi/\pi T\gtrsim1.6$. By comparison, in our reference run we find $|\xi|/\pi T\leq0.09$ outside the boundary AH throughout the evolution, whereas in the near-critical run we find $\xi/\pi T\lesssim0.5$ within a few $\ellsp$ of the boundary AH. For sufficiently large negative shear, $|\xi|/\pi T\gtrsim0.8$, it is instead the radial factor $1+\frac{4}{3}bF(b\rho)\xi$ that can vanish outside the local brane horizon. This happens formally at the steep front of the near-critical run discussed in Sec.~\ref{sec:droplets} and, likewise, signals a breakdown of the gradient expansion.

Although the gradient expansion cannot reliably describe the formation of these caustics, the sign of the shear correction is suggestive. Positive shear, $\xi>0$, contracts the angular directions relative to the radial one, a tendency that may favour the convergence of the ingoing generators onto the axis. Whether the generators launched from outside the boundary black hole actually converge onto the axis before reaching the planar horizon cannot be determined within the fluid/gravity approximation.

It is interesting to contrast this limitation of the fluid/gravity approximation with that encountered in the large-$D$ effective theory developed in \cite{Emparan:2015hwa}. Whereas the latter successfully describes static black droplets, the construction of black funnels appears to be obstructed by the presence of large gradients along the horizon in the region where the black string joins the planar horizon. This limitation is specific to the effective theory employed there, since black funnels have subsequently been described using other large-$D$ formulations \cite{Emparan:2021ewh,Licht:2022rke}.

It is important to emphasise that the obstruction discussed above is specific to the ingoing null slices of the fluid/gravity construction. The topology of MOTSs can depend on the choice of slicing. A simple illustration is provided by pure AdS. On a constant-time slice in Poincar\'e coordinates, the hemisphere $r^2+z^2=r_\star^2$ is an extremal surface, so both of its null expansions vanish. Thus, for the same bulk spacetime and the same boundary anchor, different slices can contain marginal surfaces of different topologies. Our analysis therefore does not exclude the existence of droplet-type MOTSs on other slicings of the reconstructed bulk geometry. Moreover, the existence of such a MOTS would not necessarily imply the existence of a droplet-type EH, since the MOTS could be contained within the black-hole region of a funnel-type EH.

Although the EH itself is a geometrically defined hypersurface, independent of the choice of slicing, the topology of its spatial cross-sections can also depend on the slicing \cite{Shapiro:1995rr,Siino:1998dq,Husa:1999nm,Bohn:2016soe}. This issue should be distinguished from the question of whether an initially connected EH can undergo a genuine future pinch-off in the bulk. The latter is constrained by the fact that the null generators of an EH can join the horizon but cannot leave it towards the future at a regular point of the spacetime \cite{Hawking:1973uf}. Thus, a genuine separation of a funnel into a droplet and a disconnected planar horizon through a pinch-off cannot occur at a regular bulk point.

In a collapse such as ours, a droplet could form at the birth of the boundary black hole, initially disconnected from the planar horizon, or arise at a later time through a singular pinch-off of the black string connecting the boundary black hole to the receding planar horizon. The latter possibility would be reminiscent of the evolution of a black string undergoing a Gregory--Laflamme instability \cite{GregoryLaflamme1993,LehnerPretorius2010,Figueras:2022zkg}. Both scenarios have been investigated in the braneworld construction of \cite{Emparan:2023dxm} using the large-$D$ approximation. The nonlinear evolution of unstable black strings towards a singular pinch-off has also been investigated in global AdS in \cite{Emparan:2021ewh}. The reverse transition is not subject to the same obstruction: a droplet and a planar EH that are initially disconnected could merge at a later time to form a funnel.

\section{Non-collapsing and near-critical evolutions}
\label{sec:droplets}

So far we have focused on a representative collapsing solution obtained for a fixed amplitude of the initial overdensity. We now vary this amplitude in order to determine which features of the bulk evolution are specific to gravitational collapse and to explore the bulk geometry close to the threshold for black-hole formation. Although, as discussed in Sec.~\ref{sec:droplets-caustics}, the fluid/gravity construction cannot capture the formation of black droplets, the near-critical regime is particularly interesting because it allows us to explore the physical conditions under which droplets might form in an exact bulk evolution.

\begin{figure}[t]
\begin{center}
\includegraphics[width=0.7\columnwidth]{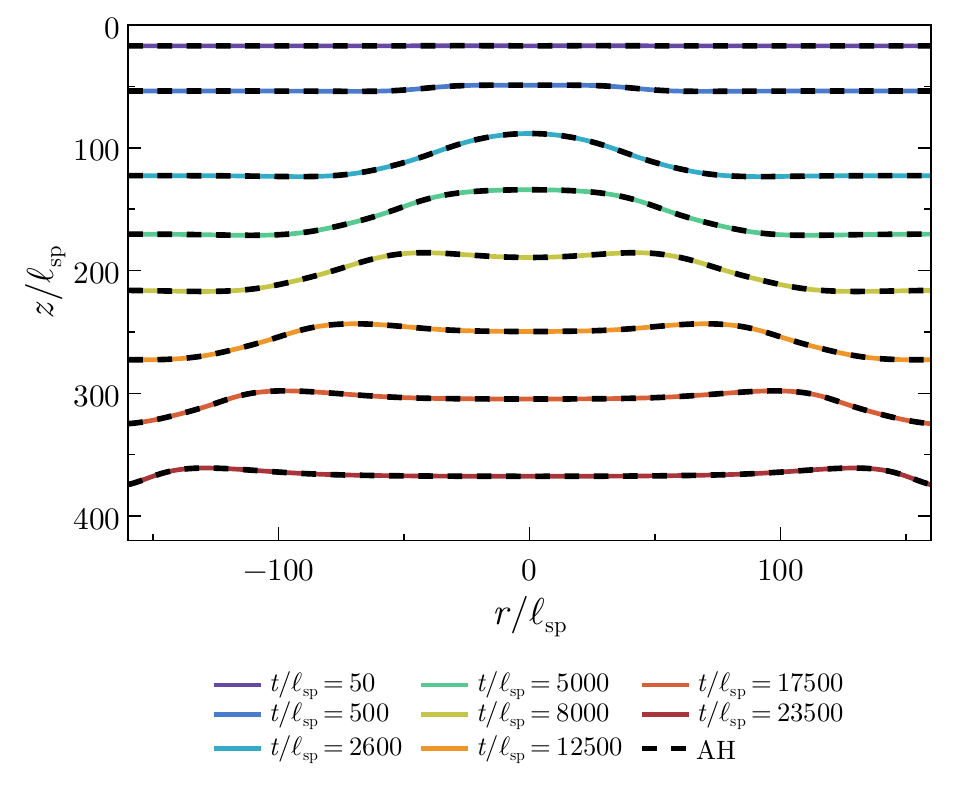}
\caption{\small Evolution of the bulk EH (solid coloured curves) and AH (dashed black curves) for a non-collapsing simulation with $\mathcal{A}/\mathcal{A}_0=0.5$. The initial overdensity gives rise to a protrusion of both horizons towards the boundary near the origin. Unlike in the collapsing solutions, neither horizon reaches the boundary and no black funnel forms. Far from the origin, both horizons recede deeper into the bulk as the cosmological expansion dilutes the fluid. The two horizons agree to a very good approximation throughout the evolution.}
\label{fig:noncollapsing}
\end{center}
\end{figure}

For sufficiently small amplitudes, no boundary black hole forms. The initial perturbation still deforms both bulk horizons near the origin, producing a protrusion towards the boundary, but neither horizon ever reaches the boundary. Consequently, no black funnel develops. Moreover, in the absence of a boundary black hole, the distinction between the two definitions of the bulk EH discussed above disappears. The bulk EH and AH agree to a very good approximation throughout the evolution, as illustrated in Fig.~\ref{fig:noncollapsing} for a simulation with $\mathcal{A}/\mathcal{A}_0=0.5$. Either horizon therefore reproduces the thermodynamic entropy density of the boundary fluid to a very good approximation. This provides a useful control case: it supports our interpretation that the sharp separation between the bulk EH and AH observed in the collapsing solutions is a consequence of the formation of the boundary black hole and the associated change in causal structure, rather than of the inhomogeneity of the bulk geometry itself.

We next consider amplitudes just above the threshold for collapse. Fine-tuning the initial perturbation towards criticality delays black-hole formation and produces a substantially smaller boundary black hole. In our most finely tuned collapsing simulation, with $\mathcal{A}/\mathcal{A}_0=0.8592346$ (last row of Table~\ref{tab:horizon-ratios}), the boundary AH only forms at $t_{\rm AH}\simeq3.3\times10^4\ellsp$. At this time, the ratio between the areal radius of the boundary AH and the Hubble radius is
\begin{equation}
\frac{R_{\rm AH}}{R_{\rm H}}=\frac{R(t_{\rm AH},r_{\rm AH})}{2t_{\rm AH}}
\simeq6.6\times10^{-4} \,,
\end{equation}
more than two orders of magnitude smaller than in our reference collapse. The boundary black hole also forms in a qualitatively different regime relative to the thermal scales of the fluid. In particular, $R_{\rm AH}T_\infty\simeq0.03$, so that the estimated Hawking temperature of the boundary black hole exceeds the temperature of the ambient plasma, $T_{\rm H}/T_\infty\simeq2.5$. Moreover, even in terms of the local fluid temperature at the AH, we find $R_{\rm AH}T_{\rm AH}<1$.

\begin{figure}
    \centering
    \includegraphics[width=\textwidth]{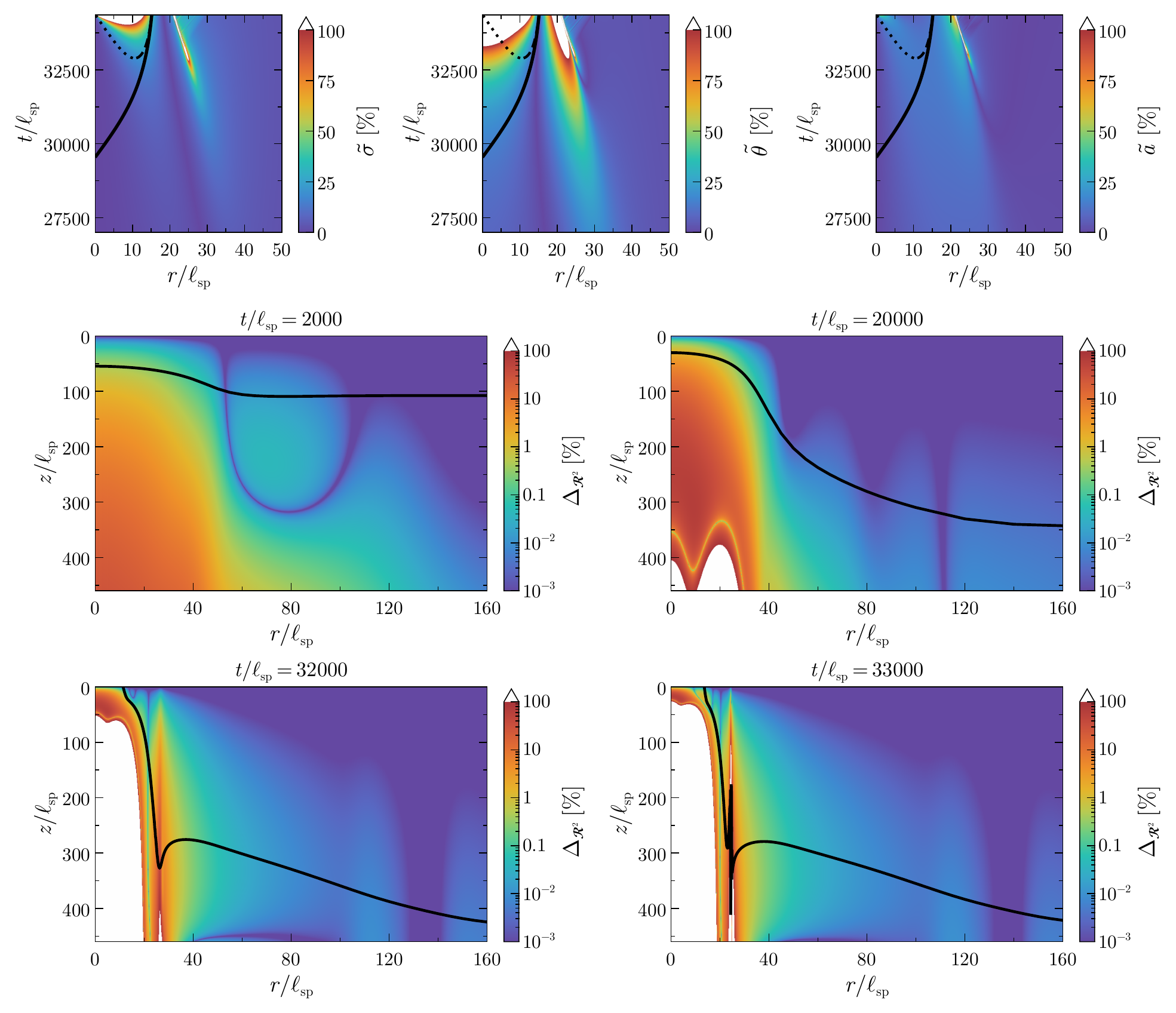}
    \caption{\small Diagnostics of the validity of the gradient expansion
    in the near-critical collapse with $\mathcal{A}/\mathcal{A}_0=0.8592346$.
    Top row: dimensionless measures of the hydrodynamic gradients
    $\tilde\sigma$ (left), $\tilde\theta$ (centre) and $\tilde a$ (right).
    The solid, dashed and dotted black curves denote the boundary EH,
    AH and inner marginally trapped surface, respectively.
    Middle and bottom rows: percentage deviation
    $\Delta_{\mathcal{R}^2}$ of $\mathcal{R}_{mn}\mathcal{R}^{mn}$ from its
    exact Einstein-gravity value at four representative times, displayed
    on a common logarithmic colour scale. The black curves denote the
    bulk EH. White regions correspond to values above the displayed
    colour range. }
    \label{fig:nearcritical-error}
\end{figure}

An important difference with respect to the reference collapse concerns the validity of the gradient expansion. As illustrated in the top row of Fig.~\ref{fig:nearcritical-error}, large gradients develop not only inside the boundary black hole but also outside it. In particular, around the time of formation of the boundary AH, a narrow region develops at $r\simeq23$--$27\ellsp$ in which all three gradient diagnostics, $\tilde\sigma$, $\tilde\theta$ and $\tilde a$, reach values of order $100\%$. This region corresponds to an areal radius $R\simeq4\times10^3\ellsp$, more than fifty times the areal radius of the boundary EH at that time, $R_{\rm EH}\simeq73\ellsp$, as follows from Table~\ref{tab:horizon-ratios}. The fact that all three diagnostics become large in the same region provides further evidence for a localised breakdown of the hydrodynamic gradient expansion. The steepening of the fluid profiles in this region and the sharp variation of the energy density across it are suggestive of shock formation. Since our numerical implementation does not incorporate shock-capturing techniques,\footnote{In the near-critical run, an added diffusion term only smooths the profiles once these steepen to the scale of the grid spacing (see Appendix~\ref{app:code}).} we will not attempt to characterise this phenomenon in detail.

The middle and bottom rows of Fig.~\ref{fig:nearcritical-error} show how the deviations of the quadratic Ricci invariant evolve in the bulk. At early times, the largest deviations occur predominantly behind the bulk EH. At late times, the narrow region of large gradients outside of the boundary EH has a clear counterpart in the bulk geometry, extending outside the bulk EH. In its vicinity the bulk EH itself becomes irregular, most visibly in the bottom-right panel. This feature, however, cannot be reliably interpreted as physical,
since the light rays that determine the bulk EH at those radii
cross the steep front, where the gradient expansion breaks down
and the first-order metric is unreliable. Away from this region, the deviations outside the bulk EH remain small. Thus, unlike in the reference collapse, the breakdown of the gradient expansion is no longer confined to the region behind the EH, but remains spatially localised in the exterior.

\begin{figure}[t]
    \centering
    \includegraphics[width=1\textwidth]{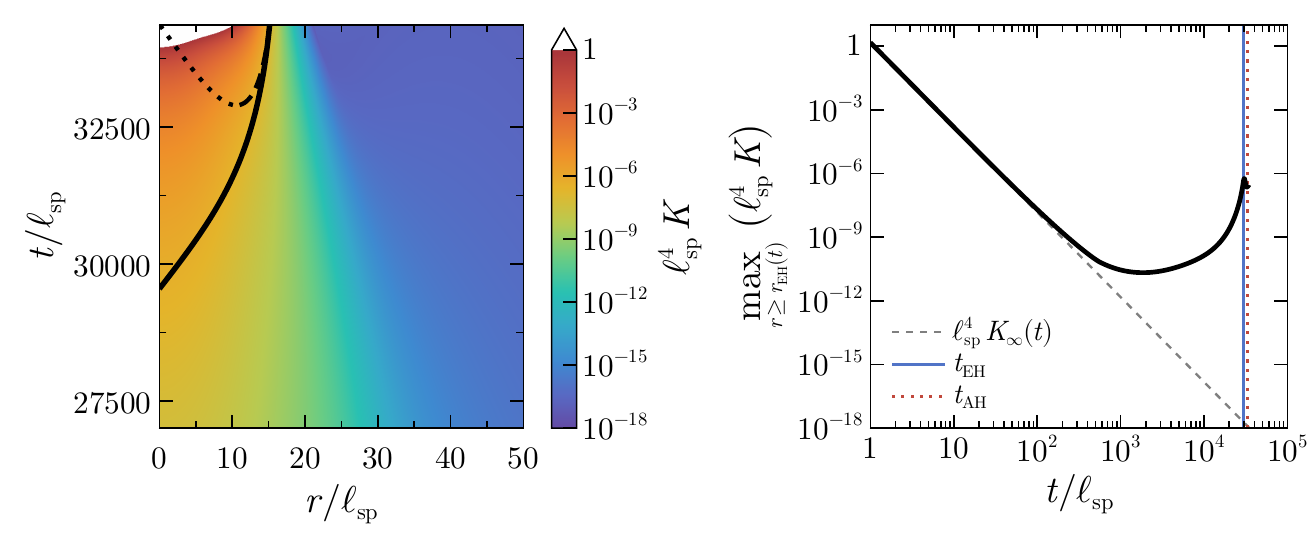}
    \caption{\small Same curvature diagnostics as in
    Fig.~\ref{fig:boundary-kretschmann}, but for the near-critical
    collapse with \mbox{$\mathcal{A}/\mathcal{A}_0=0.8592346$}. The left panel is restricted to the region around the formation of the boundary black hole, whereas the right panel covers the entire evolution. Despite the increase in curvature associated with black-hole formation, the characteristic curvature length outside the EH remains much larger than the species scale.}
    \label{fig:nearcritical-kretschmann}
\end{figure}

It is important to distinguish this breakdown of the hydrodynamic
gradient expansion from a breakdown of the semiclassical
description of gravity. Figure~\ref{fig:nearcritical-kretschmann}
shows the same curvature diagnostics as
Fig.~\ref{fig:boundary-kretschmann}, but for the near-critical
collapse. Whereas in the reference collapse the maximum of the
Kretschmann scalar outside the EH decreases after EH formation,
in the near-critical collapse it exhibits a pronounced increase
as the overdensity collapses. Nevertheless, its maximum during black-hole formation remains
below $10^{-6}$ in units of the species scale. In particular, the
region of large hydrodynamic gradients discussed above is still
a region of small curvature. A more complete assessment of the
validity of the semiclassical description near the steep front
would require examining not only the magnitude of the curvature
but also its derivatives.

The near-critical evolution thus gives access to a regime in
which the hydrodynamic gradient expansion breaks down while
the characteristic curvature length remains much larger than
the species scale. This distinction is particularly important
from the holographic viewpoint, since it suggests that this
regime could be explored through a fully coupled classical
4D--5D gravitational evolution without relying on the
fluid/gravity approximation.

The small value of $R_{\rm AH}T_\infty$ reached in this simulation makes the near-critical regime particularly interesting in connection with the possible formation of black droplets, since these are expected to be favoured, when they exist, by a small size of the boundary black hole relative to the thermal length of the ambient plasma \cite{Hubeny:2009ru,Hubeny:2009kz}. In particular, static black droplet solutions on a fixed Schwarzschild boundary were constructed for vanishing asymptotic temperature in \cite{Figueras:2011va} and for finite temperature ratios up to $T_\infty/T_{\rm H}\simeq0.93$ in \cite{Santos:2014yja}. A broader class of funnel and droplet solutions, in which the temperature of the quantum fields near the boundary horizon differs from the Hawking temperature of the boundary black hole, was explored in \cite{Fischetti:2016oyo}. The ratio $T_\infty/T_{\rm H}\simeq0.4$ reached in our near-critical collapse lies well within the range of existence of the droplets constructed in \cite{Santos:2014yja}. Although a direct comparison is precluded by the differences between the two setups, this observation provides further motivation for investigating the formation of black droplets in near-critical collapse.

\begin{figure}[t]
    \centering
    \includegraphics[width=\textwidth]{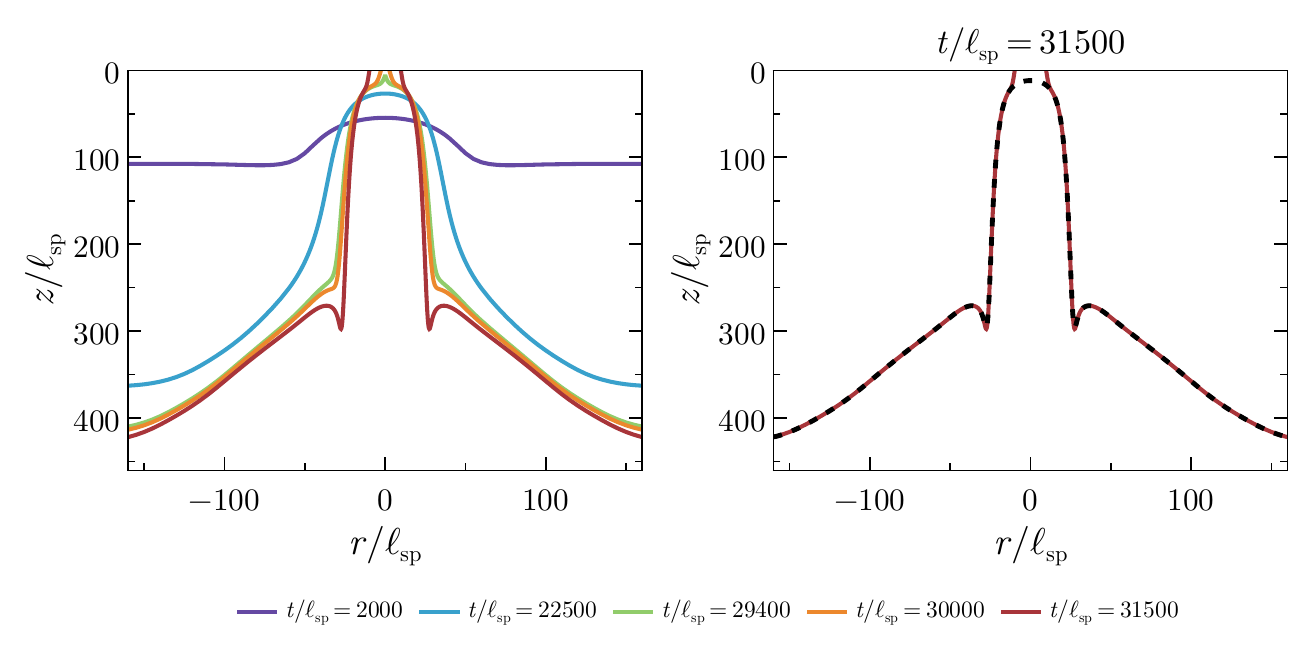}
    \makebox[0.5\textwidth]{(a)}\makebox[0.5\textwidth]{(b)}
    \caption{\small Evolution of the bulk horizons for the most finely tuned collapsing simulation, \mbox{$\mathcal{A}/\mathcal{A}_0=0.8592346$} (last row of Table~\ref{tab:horizon-ratios}). The boundary EH and AH form at $t_{\rm EH}\simeq2.95\times10^4\ellsp$ and $t_{\rm AH}\simeq3.29\times10^4\ellsp$, respectively. Panel (a) shows snapshots of the bulk EH, illustrating the formation of a black funnel despite the substantially smaller size of the boundary black hole compared with the reference collapse. Panel (b) compares the bulk EH (solid curve) and AH (dashed curve) at $t=31500\ellsp$. The narrow feature at $r\simeq27\ellsp$ is associated with the region of large gradients discussed in connection with Fig.~\ref{fig:nearcritical-error}, where the fluid/gravity approximation to first order is no longer reliable.}
    \label{fig:bulk-nearcritical}
\end{figure}

Within our fluid/gravity construction, however, the bulk EH again develops into a black funnel, as illustrated in Fig.~\ref{fig:bulk-nearcritical}. Although its shape and evolution differ appreciably from those of the reference collapse, its topology is the same. As shown in Sec.~\ref{sec:droplets-caustics}, the formation of
droplet-type horizon cross-sections on the ingoing null slices
of our construction cannot be captured within the regime of
validity of the gradient expansion at any finite order. This result should therefore not be interpreted as evidence against the formation of droplets in near-critical collapse but rather as a consequence of the limitations of the fluid/gravity approximation. Indeed, examples of black droplet formation through gravitational collapse have been found in the large-$D$ braneworld construction of \cite{Emparan:2023dxm}.

The relation between the bulk EH and AH is also qualitatively similar to that in the reference collapse. The restricted EH reaches the boundary and develops a divergent area density, whereas the AH remains at finite bulk depth throughout the time interval covered by the simulation. Away from the funnel region, the two horizons closely track each other, and their area densities reproduce the thermodynamic entropy density of the boundary fluid wherever the gradient expansion remains reliable.

Our near-critical simulations thus illustrate both the interest of approaching the threshold for black-hole formation and the limitations of our present framework. They allow us to access a regime in which the estimated Hawking temperature of the boundary black hole exceeds that of the ambient plasma, but also reveal a localised breakdown of the gradient expansion outside the black hole. Determining whether droplets can form in this regime requires going beyond the gradient expansion, for instance through a fully coupled evolution of the boundary and bulk geometries.

\section{Discussion}
\label{sec:discussion}

In this work we have introduced a holographic framework that allows us to follow gravitational collapse at the boundary and reconstruct its dual bulk geometry. The central simplification is to approximate the boundary stress tensor by that of a fluid, which in this work we take to be ideal and conformal. This reduces the coupled 4D--5D gravitational problem to two tractable steps. First, the boundary dynamics is governed by the Einstein--ideal-fluid system in the Misner--Sharp formulation, formally identical to the much-studied problem of PBH formation \cite{misner1964relativistic,Escriva:2019nsa}, which can be evolved independently of the bulk. Second, the dual bulk geometry is reconstructed a posteriori, slice by slice, to first order in the gradient expansion of the fluid/gravity correspondence. Following this procedure, we have shown how the formation of a boundary black hole is holographically encoded in the dynamical formation of a black funnel. Within our numerical accuracy, the bulk EH reaches the boundary at the same time and location at which our approximate boundary EH first forms. This agreement persists at all subsequent times for which we can reliably locate the bulk EH.  Our results complement those of \cite{Emparan:2023dxm}, who studied the holographic description of gravitational collapse using a braneworld construction and the large-$D$ approximation.

One of our main physical results concerns the holographic encoding of entropy in the presence of a dynamical boundary black hole. In this context, the distinction between the restricted and unrestricted EHs is crucial. Once the funnel reaches the boundary, the area density of the restricted EH diverges, whereas the unrestricted EH remains at finite depth and agrees with the bulk AH within our working precision, as expected in the regime of validity of the first-order fluid/gravity construction \cite{Booth:2011qy}. The bulk AH reproduces the thermodynamic entropy density of the boundary fluid within the regime of validity of our approximation, and the same is true of the unrestricted EH wherever the two horizons can be compared. Thus, the dramatic discrepancy between the restricted EH and the AH is not a consequence of time dependence per se, but rather of the choice of boundary region entering the definition of the bulk EH. The advantage of the AH as an entropy diagnostic is that it is determined locally in time and its definition does not require a choice of boundary region.

Our results are closely analogous to those found for the conformal soliton flow of \cite{Figueras:2009iu}, where the restriction to a Poincar\'e patch of the boundary of global Schwarzschild--AdS gives rise to an EH whose area diverges at late times, whereas the AH area remains finite and constant. In both cases, the discrepancy originates from restricting the portion of the boundary entering the causal definition of the bulk EH. The distinctive feature of our setup is that this restriction arises dynamically as a consequence of gravitational collapse at the boundary. Thus, although the leading-order matching between the AH area density and the fluid entropy density is already built into the fluid/gravity construction \cite{Bhattacharyya:2008xc}, our results show how a dynamical change in the causal structure of the boundary can render the restricted EH unsuitable as a diagnostic of thermodynamic entropy, even in a regime in which the hydrodynamic gradient expansion remains parametrically controlled.

As shown in Sec.~\ref{sec:entanglement}, the area of the restricted EH and that of the corresponding HRT surface exhibit identical leading ultraviolet divergences. This agreement is purely geometrical and does not imply that the restricted EH area computes the entanglement entropy of the boundary quantum fields. In particular, even for a fixed boundary anchor, the area of a cross-section of the restricted EH depends on the choice of bulk slicing. Nevertheless, suitably chosen cross-sections of this horizon may admit a coarse-grained entropy interpretation, as established under certain assumptions in \cite{Bunting:2015sfa}. A natural extension of our work would be to construct the corresponding HRT surfaces \cite{Hubeny:2007xt} and compare their areas with those of the restricted EH beyond the leading ultraviolet divergence. This would also allow us to test quantitatively whether the thermodynamic entropy accounts for the extensive contribution to the entanglement entropy of the boundary fields outside the black hole. It would also be interesting to investigate whether the coarse-grained generalised second law established perturbatively in \cite{Bunting:2015sfa} admits an extension to the fully nonlinear regime of gravitational collapse at the boundary.

The reliability of our construction rests on two assumptions. First, we assume that gravity on the boundary can be treated semiclassically. We assess the validity of this approximation by monitoring the Kretschmann scalar of the boundary geometry in units of the species scale. Second, we assume that the hydrodynamic gradient expansion underlying the fluid/gravity correspondence is reliable. We assess its validity on both sides of the duality. On the boundary, we monitor the magnitude of all independent first-order gradients of the fluid velocity: the shear, which controls the magnitude of the first-order dissipative corrections to the stress tensor, as well as the expansion and acceleration. In the bulk, we monitor the deviation of the quadratic Ricci invariant from its exact Einstein-gravity value. In our reference collapse, all these diagnostics remain small outside the respective EHs after the early cosmological evolution discussed in Sec.~\ref{sec:boundary-collapse}. The consistency between the boundary and bulk diagnostics of the gradient expansion extends to the near-critical regime, where both indicate a localised deterioration of the approximation outside the respective EHs. This lends further support to their use as indicators of the validity of the gradient expansion. Taken together, these results provide evidence for the self-consistency of our construction: although we assume from the outset that the stress tensor sourcing the boundary metric is that of an ideal fluid, in the regime of small gradients the reconstructed bulk geometry is a good approximation to a solution of the bulk Einstein equations, and its associated holographic stress tensor is well approximated by the ideal-fluid stress tensor. This is distinct from the fully coupled formulation of \cite{ecker2022holographic}, in which the boundary metric is sourced directly by the holographic stress tensor and the boundary and bulk geometries are evolved simultaneously. Our approach trades that generality for the ability to access inhomogeneous, collapsing configurations that have so far remained out of reach of the fully coupled formulation.

Our analysis also relies on a number of simplifying assumptions concerning the boundary fluid and geometry. Besides conformality, ideal hydrodynamics and spherical symmetry, we have assumed that the fluid extends all the way to spatial infinity with non-vanishing energy density, so that the boundary geometry is asymptotically FLRW. This last choice is motivated by technical convenience rather than by the physics of gravitational collapse itself, since it facilitates the application of the fluid/gravity correspondence also in the asymptotic region. If instead the fluid density were to fall off sufficiently rapidly at large radius for the boundary geometry to be asymptotically flat, maintaining control over the gradient expansion in the asymptotic region would become more challenging as the local temperature tends to zero. Although this would complicate the reconstruction of the bulk geometry, we do not expect it to qualitatively affect the physics of gravitational collapse, which is governed  by local dynamics.

A more fundamental limitation of our approach concerns the formation of black droplets. The inability of the fluid/gravity correspondence to describe these configurations was anticipated in \cite{Hubeny:2010ry}, and a connection between the formation of disconnected horizons and the development of caustics was suggested in \cite{Chesler:2013lia}. Our analysis makes the connection between these two observations explicit. As shown in Sec.~\ref{sec:droplets-caustics}, the existence of a droplet-type horizon cross-section on the ingoing null slices of the fluid/gravity construction requires the development of caustics in the ingoing null congruence. Such caustics cannot be captured within the regime of validity of the gradient expansion, irrespective of the order at which it is truncated. The absence of droplets in our simulations should therefore be interpreted as a limitation of our approach rather than as evidence against their formation.

This limitation becomes particularly relevant close to the threshold for black-hole formation, where the size of the boundary black hole can become smaller than the thermal length of the ambient plasma. In our most finely tuned collapse, the estimated Hawking temperature of the boundary black hole exceeds that of the ambient plasma, $T_{\rm H}/T_\infty\simeq2.5$. It is precisely in this regime that we observe a localised breakdown of the hydrodynamic approximation outside the boundary black hole, despite the fact that the boundary curvature remains safely below the species-scale curvature. This provides an explicit illustration of the distinction between the regimes of validity of the two approximations underlying our construction. Whether black droplets can form under these conditions remains an open question. The smallness of the boundary curvature suggests, however, that this question could be addressed within a fully coupled classical 4D--5D gravitational evolution without relying on the gradient expansion. Such an investigation is further motivated by the results of \cite{Emparan:2023dxm}, where the formation of black droplets through gravitational collapse was investigated using a braneworld construction and the large-$D$ approximation.

Even for boundary black holes that form deep within the regime of
validity of the gradient expansion, we do not expect this approximation
to remain reliable indefinitely. Within the Einstein--ideal-fluid
description, the size of the boundary black hole approaches a finite
asymptotic value, as established in numerical studies of PBH formation
\cite{Escriva:2019nsa,Escriva:2022duf}.
Meanwhile, the temperature of the ambient plasma continues to decrease.
Consequently, $R_{\rm BH}T_\infty$ decreases with time, driving the
system away from the regime of parametric control of the hydrodynamic
expansion, even though the semiclassical description of gravity may
remain valid. From the bulk viewpoint, this evolution would manifest
itself in the formation of an increasingly long black string connecting
the boundary black hole to the receding planar horizon, as illustrated
in Fig.~\ref{narrative}. The geometry of the region where the string
joins the planar horizon is reminiscent of the flowing black funnel
constructed analytically in an asymptotically flat spacetime
in \cite{Emparan:2013fha}.

The increasing elongation of the black string naturally raises the
question of its stability. An AdS black string extending from the
conformal boundary to the Poincar\'e horizon was shown in
\cite{Chamblin:1999by,Gregory:2000gf} to be unstable to Gregory--Laflamme
perturbations. The stability of black funnels has subsequently
been investigated in global AdS using the large-$D$ expansion
\cite{Licht:2022rke}. Although in our setup the string connects to
the planar horizon at finite holographic depth and the boundary
metric is itself dynamical, we expect a similar instability to
develop at sufficiently late times.

By holography, the development of such an instability in the bulk
should have a counterpart in the boundary dynamics. If this
counterpart cannot be captured by hydrodynamics, the instability
would provide a bulk manifestation of the breakdown of the fluid
description at the boundary.

An important question is whether the instability can lead to a
change in the topology of the bulk horizon. Evidence for a singular
topology-changing transition between black funnels and droplets
was found in \cite{Fischetti:2016oyo} by constructing a family of
static, detuned black funnels on a fixed Schwarzschild boundary.
The dynamical evolution of unstable black funnels towards
configurations with disconnected horizons through a singular
pinch-off in the bulk was investigated in the large-$D$ braneworld
construction of \cite{Emparan:2023dxm}.

In our setup, a particularly interesting question is what effect
the development of a bulk singularity would have on the boundary
geometry. Studies of the holographic signatures of critical
gravitational collapse in the bulk \cite{Chesler:2019ozd,Emparan:2021ewh}
suggest that bulk singularities can manifest themselves in singular
behaviour of the holographic stress tensor. Since in our case the
boundary metric is itself dynamical, this could have dramatic
consequences for the boundary geometry. Establishing whether such
an instability develops in our setup, whether it leads to the
formation of black droplets and how it affects the boundary
geometry are interesting questions for future work.

A further result concerns the MOTSs that reach the conformal boundary. On the ingoing null slices of our construction, we find a nested, one-parameter family of funnels, with one surface for each choice of anchor sphere, irrespective of the presence of a boundary black hole. Thus, in the absence of a prescribed anchor, the requirement of being outermost does not select a distinguished member of the family. Much as the definition of the restricted bulk EH requires a choice of boundary region, the selection of an anchored MOTS requires additional boundary input. When a boundary black hole is present, the boundary AH and EH provide two natural choices of anchor. Beyond their geometrical interest, these surfaces may also prove useful in fully coupled evolutions. Unlike the capped AH, a funnel-type MOTS anchored on, or slightly inside, the boundary AH provides a natural candidate for an excision surface that encloses both the boundary singularity and its extension into the bulk. If a black droplet forms instead, a characteristic formulation based on ingoing null slices would have to deal with the caustics discussed in Sec.~\ref{sec:droplets-caustics}. Closely related difficulties associated with the formation of disconnected horizons in characteristic evolutions of asymptotically AdS spacetimes were discussed in \cite{Chesler:2013lia}.

More broadly, the construction presented here is a first step in a programme aimed at using holography to study strongly coupled matter interacting with dynamical gravity. Natural extensions include relaxing the conformal and ideal-fluid assumptions to accommodate more general equations of state and transport properties, extending the analysis beyond spherical symmetry, and ultimately performing fully coupled 4D--5D gravitational evolutions. In the latter context, our reconstructed solutions may serve both as benchmarks for the numerical evolution and as a starting point for constructing physically motivated initial data.

\acknowledgments
We thank Roberto Emparan and Francesco Nitti for discussions and Don Marolf for extensive conversations. We acknowledge financial support from Grants No.~PID2022-136224NB-C22 and PID2025-169343NB-C21 from the Spanish Ministry of Science, Innovation and Universities,  from Grant No.~2021-SGR-872 funded by the Catalan Government, and from the ``Center of Excellence Maria de Maeztu 2025--2029'' award to the ICCUB, grant CEX2024-001451-M, funded by AEI/10.13039/501100011033. The work of PS was supported by a grant from the ``la Caixa'' Foundation (ID 100010434), under the fellowship code LCF/BQ/DI23/11990074.
This research is also funded by the European Union (ERC, HoloGW, Grant Agreement No.~101141909 and ERC, High-TheQ, Grant Agreement No.~101089093). Views and opinions expressed are, however, those of the authors only and do not necessarily reflect those of the European Union or the European Research Council. Neither the European Union nor the granting authority can be held responsible for them.
\par\medskip
\noindent
In the preparation of this work, we have used AI-assisted tools, specifically ChatGPT (OpenAI) and Claude (Anthropic), to improve the clarity, structure and presentation of the manuscript, to assist in the discussion and formulation of certain arguments, to prepare some of the figures, and to refine our original numerical code. All AI-assisted contributions have been critically reviewed by the authors, who take full responsibility for the scientific content, numerical results and conclusions of this work.

\begin{appendix}

\section{Choice of dimensionless variables}
\label{app:dimensionless}
The motivation for the numerical factor in our definition \eqref{specieslength} of the species length is as follows. In our numerical code we choose dimensionless units such that the leading-order bulk metric  takes the form 
\begin{equation}
L^{-2}ds^2=-\tilde A^2\tilde\rho^2\left(1-\frac{\tilde\varepsilon}{\tilde\rho^4}\right)d\tilde t^2+2\tilde A\,d\tilde t\,d\tilde\rho+\tilde\rho^2\tilde B^2d\tilde r^2+\tilde\rho^2\tilde R^2d\Omega^2\,,
\label{eq:dimensionless-bulk}
\end{equation}
where tildes denote dimensionless quantities. In order for this to match \eqref{eq:bulk-leading}, let us assume that 
\begin{equation}
\ellsp\equiv\alpha\sqrt{\Geff} \,,
\label{eq:ell4}
\end{equation}
where $\alpha$ is a positive real number. Then we define the boundary dimensionless quantities 
\begin{subequations}
\label{eq:dimensionless-defs}
\begin{align}
t&=\ellsp \tilde t,\qquad r=\ellsp \tilde r,\qquad R=\ellsp \tilde R,\label{eq:dimensionless-defs-a}\\[3mm]
A&=\tilde A,\qquad B=\tilde B,\qquad U=\tilde U,\qquad\Gamma=\tilde\Gamma,\label{eq:dimensionless-defs-b}\\[1mm]
\varepsilon&=\frac{\tilde\varepsilon}{\ellsp^2\Geff}=\frac{\tilde\varepsilon}{\alpha^2\Geff^2},\qquad
M=\frac{\ellsp\tilde M}{\Geff}=\frac{\alpha\tilde M}{\sqrt{\Geff}}.\label{eq:dimensionless-defs-c}
\end{align}
\end{subequations}
In the bulk we introduce the dimensionless holographic coordinate $\tilde \rho$ through
\begin{equation}
    \rho=\frac{L^2}{\ellsp}\, \tilde \rho \,.
\end{equation}
Finally, we use the equation of state \eqref{temperature} to relate $T$ and $\tilde \varepsilon$. Expressing the metric  \eqref{eq:bulk-leading} in terms of the dimensionless quantities above and using this relation we obtain
\begin{equation}
L^{-2}ds^2=-\tilde A^2\tilde\rho^2\left(1-\frac{8\pi^2}{3}\frac{\ellsp^2}{\Geff}\frac{\tilde\varepsilon}{\tilde\rho^4}\right)d\tilde t^2+2\tilde A\,d\tilde t\,d\tilde\rho+\tilde\rho^2\tilde B^2d\tilde r^2+\tilde\rho^2\tilde R^2d\Omega^2,
\end{equation}
This matches \eqref{eq:dimensionless-bulk} provided $\alpha^2=3/8\pi^2$, as in \eqref{specieslength}. 
Note that, since $\tilde\varepsilon=\ellsp^2\Geff\,\varepsilon=\tfrac{8\pi^2}{3}\,\ellsp^4\,\varepsilon$, the relation \eqref{temperature} between the energy density and the temperature becomes
\begin{equation}
\tilde\varepsilon=(\pi T\ellsp)^4
\label{eq:eps-tilde-T}
\end{equation}
in dimensionless variables. Thus the local horizon of \eqref{eq:dimensionless-bulk}, $\tilde\rho=\tilde\varepsilon^{1/4}$, lies at $\rho=L^2\pi T$ as in \eqref{eq:bulk-leading}.

\section{Initial data and \texorpdfstring{$\Gamma_{\min}$}{Gamma min}}
\label{app:initial data}

On the initial slice, the areal radius is unperturbed, $R=a_0r$, and the FLRW background satisfies $U=H_0R$ and $2\Geff M/R=H_0^2R^2$, with $H_0=1/R_{{\rm H}_0}$. Relative to this background, the perturbation \eqref{eq:initial-data} reduces the expansion velocity and increases the enclosed mass, so that
\begin{equation}
U=H_0R(1-\delta)\,,\qquad
\frac{2\Geff M}{R}=H_0^2R^2(1+\bar\delta)\,,
\end{equation}
where
\begin{equation}
\bar\delta(R)=\frac{3}{R^3}\int_0^R\delta(\widetilde R)\,\widetilde R^2\,d\widetilde R
\end{equation}
is the average density contrast within the sphere of areal radius $R$. Substituting these expressions into the constraint \eqref{eq:Gamma-constraint}, the background contributions cancel, yielding
\begin{equation}
\Gamma^2-1=-\left(\frac{R}{R_{{\rm H}_0}}\right)^2\left(2\delta+\bar\delta-\delta^2\right).
\label{eq:Gamma-linear}
\end{equation}
The terms $2\delta-\delta^2$ and $\bar\delta$ arise from the reduction in the expansion velocity and the increase in the enclosed mass, respectively. Both effects contribute to increasing the gravitational binding of the fluid shells.

For the amplitudes considered in this work, $\mathcal{A}\lesssim10^{-2}$, the quadratic term $\delta^2$ is negligible. Since both $\delta$ and $\bar\delta$ are proportional to $\mathcal{A}$ and depend on $r$ only through the ratio $r/r_m$, it follows that, to leading order in $\mathcal{A}$ and with our choice $a_0=1$, the minimum of $\Gamma$ depends on the amplitude and the width of the perturbation only through the combination $\mathcal{A}(r_m/R_{{\rm H}_0})^2$. For the profile \eqref{eq:gaussian} we obtain
\begin{equation}
\Gamma_{\min}^2\simeq1-4.80\,\mathcal{A}\left(\frac{r_m}{R_{{\rm H}_0}}\right)^2,
\label{eq:Gamma-min}
\end{equation}
with the minimum attained at $r\simeq1.55\,r_m$, outside the peak of the overdensity. This relation reproduces the amplitudes in Table~\ref{tab:initial-data} to within $0.2\%$ and gives $\Gamma_{\min}\simeq0.47$ for our most finely tuned run.

\section{Numerical implementation of the gravitational collapse}
\label{app:code}
We solve the Einstein--ideal-fluid system numerically in the dimensionless variables of Appendix~\ref{app:dimensionless}, on a uniform spatial grid covering $\tilde r\in[0,160]$ with spacing $\Delta\tilde r=0.032$. For our most finely tuned run, $\mathcal{A}/\mathcal{A}_0=0.8592346$, which must be followed for a much longer time, we doubled the domain to $\tilde r\in[0,320]$ while keeping the same spacing; all other runs use $[0,160]$. The outer boundary is therefore located at a distance much larger than the dimensionless Hubble radius $\tilde R_{\rm H}=2\tilde t$ at the initial time $\tilde t=\tilde t_0=1$.

Spatial derivatives are computed using fourth-order accurate centred finite-difference stencils, except at the last two grid points, where the stencils are skewed. At the first two grid points, centred stencils are implemented by extending the fields across the origin according to their parity. Spatial integrals are evaluated with a fourth-order accurate scheme based on local polynomial interpolation, again taking into account the parity of the integrand at the origin.

The initial data are specified by~\eqref{eq:initial-data}. We evolve~\eqref{eq:MS-evolution} for $\tilde R$, $\tilde U$ and $\tilde\varepsilon$ using an explicit fourth-order Runge--Kutta method with time step $\Delta\tilde t=\Delta\tilde r/10$. At each stage, we first determine $A$ using~\eqref{A-lapse}, replacing the asymptotic energy density by its value at the outermost grid point, thereby imposing the gauge condition $A(\tilde t,\tilde r_{\max})=1$, with $\tilde r_{\max}=160$ or $320$. We then integrate~\eqref{eq:MS-mass} to obtain $\tilde M$, from which $\Gamma$ follows algebraically through~\eqref{eq:Gamma-constraint}. At each stage, we also apply eighth-derivative Kreiss--Oliger dissipation with coefficient $\sigma_{\rm KO}=0.1$ to all three evolved fields. 

The most finely tuned run, $\mathcal{A}/\mathcal{A}_0=0.8592346$, differs from this description in three aspects. First, we use an adaptive time step to reduce computational costs, set at every step to one tenth of the shortest coordinate light-crossing time of a grid cell,
\begin{equation}
\label{eq: timestep}
\Delta\tilde{t}
= \frac{\Delta\tilde{r}}{10}
\min_{\tilde{r}}\left(\frac{1}{\lambda}\right),
\qquad
\lambda \equiv \frac{A}{B},
\end{equation}
where $\lambda$ is the local radial coordinate speed of light.
The time step equals $\Delta\tilde{r}/10$ at the initial time and grows approximately as $\sqrt{\tilde{t}}$. It is reduced further when needed so that $\tilde\varepsilon$ changes by less than $2\%$ and $\tilde U$ by less than $0.2\,\Gamma$ in one step. Note that we also rescale the Kreiss--Oliger dissipation coefficient by a factor $\min\left(1,\Delta\tilde r/(10\Delta\tilde t)\right)$. Second, we impose $\partial_{\tilde r}\tilde\varepsilon=0$ at the outermost grid point, as in \cite{Escriva:2019nsa,Escriva:2022duf}, which suppresses the slow drift of the energy density at the outer edge away from its FLRW value during such a long evolution. Finally, to prolong the numerical evolution, we introduce an
additional diffusion term that smooths the fluid profiles locally
once the steep front discussed in Sec.~\ref{sec:droplets} develops variations on the scale of the grid spacing. To determine where diffusion is needed, we monitor the normalised second difference of the energy density and velocity profiles at each grid point $j$,
\begin{equation}
s_j = \max_{f=\tilde{\varepsilon},\tilde{U}}
\frac{|f_{j+1}-2f_j+f_{j-1}|}
{|f_{j+1}|+2|f_j|+|f_{j-1}|}\,.
\end{equation}
The normalisation ensures that $0\leq s_j\leq 1$, even when a
field changes sign. At each interface $i+\frac{1}{2}$, we take
the maximum of this quantity over the four nearest grid points
and define
\begin{equation}
s_{i+\frac{1}{2}} =
\max(s_{i-1},s_i,s_{i+1},s_{i+2}),
\qquad
\nu_{i+\frac{1}{2}} =
3\max(s_{i+\frac{1}{2}}-0.01,0)\,.
\end{equation}
Thus, diffusion is activated for both fields whenever the
normalised second difference of either exceeds $1\%$ in the
vicinity of the interface.

Specifically, for $f=\tilde{\varepsilon},\tilde{U}$, we add to
the right-hand side of the corresponding evolution equation at grid point $i$ the term
\begin{equation}
\frac{1}{\Delta\tilde{r}}
\left[
\nu_{i+\frac{1}{2}}\lambda_{i+\frac{1}{2}}(f_{i+1}-f_i)
-
\nu_{i-\frac{1}{2}}\lambda_{i-\frac{1}{2}}(f_i-f_{i-1})
\right],
\end{equation}
where $\lambda_{i+\frac{1}{2}}$ is the average of $\lambda$, as defined in \eqref{eq: timestep}, at grid points $i$ and $i+1$. This is a discretisation of
$\Delta\tilde{r}\,\partial_{\tilde{r}}
(\nu\lambda\,\partial_{\tilde{r}}f)$, a diffusion term
proportional to the grid spacing. This term first becomes active at $t\simeq3.32\times10^4\ellsp$, about $300\ellsp$ after the formation of the boundary AH, and from then on it acts on fewer than twenty grid points at the steep front discussed in Sec.~\ref{sec:droplets}, located by then at $r\simeq21$--$24\ellsp$. It therefore has no effect on the formation of the boundary AH. The purpose of this term is to prolong the evolution, which otherwise breaks down at $t\simeq3.36\times10^4\ellsp$. Up to that time, the relative difference in $\tilde\varepsilon$ between the evolutions with and without the additional diffusion term remains below $10^{-5}$  everywhere except at the front itself, $21\lesssim r/\ellsp\lesssim26$, and both yield the same boundary AH within our numerical accuracy. Across the front itself, the detailed profiles of the fields depend on the diffusion prescription, with a width set by the grid spacing, whereas the position of the front is insensitive to it.

As mentioned previously, the numerical procedures described in this appendix and those in Apps.~\ref{app:boundary-horizons} and \ref{app:bulk-horizons} are collected in the Python package \href{https://github.com/pasovi/hades}{\texttt{HAdES}}. The evolution described here is its routine \texttt{collapse}, which takes the amplitude in units of $\mathcal{A}_0$ and the width in units of $R_{{\rm H}_0}$ as inputs, along with a default grid, time step and dissipation corresponding to those of the reference run analysed in this work. The results presented in this paper were initially obtained with earlier Mathematica and Julia implementations of the same algorithms. In the appendices that follow, we indicate which routine of the code can be used to compute each of the quantities described there.

\section{Boundary horizons}
\label{app:boundary-horizons}

\subsection{Apparent horizon}

Consider the ingoing and outgoing radial null congruences
\begin{subequations}\label{eq:null-congruences}
\begin{align}
l_{\rm in}^\mu\partial_\mu
&=
\frac{1}{2\gamma}
\left(
A^{-1}\partial_t-B^{-1}\partial_r
\right),
\label{eq:null-congruences-a}\\
l_{\rm out}^\mu\partial_\mu
&=
\gamma
\left(
A^{-1}\partial_t+B^{-1}\partial_r
\right),
\label{eq:null-congruences-b}
\end{align}
\end{subequations}
normalised such that $l_{\rm in}\cdot l_{\rm out}=-1$. Their expansions,
\begin{equation}
\theta_i
=
\left(
g^{\alpha\beta}
+l_{\rm in}^\alpha l_{\rm out}^\beta
+l_{\rm out}^\alpha l_{\rm in}^\beta
\right)
\nabla_\alpha l_{i,\beta},
\qquad
i={\rm in,out},
\label{eq:null-expansions}
\end{equation}
are
\begin{equation}
\theta_{\rm in}
=
\frac{1}{\gamma R}(U-\Gamma),
\qquad
\theta_{\rm out}
=
\frac{2\gamma}{R}(U+\Gamma).
\label{eq:null-expansions-result}
\end{equation}

A marginally trapped surface satisfies $\theta_{\rm out}=0$ and therefore lies at
\begin{equation}
\Gamma=-U.
\end{equation}
Since $\Gamma>0$, this condition requires $U<0$: the areal radius must be decreasing along the fluid flow. Combining $\Gamma=-U$ with \eqref{eq:Gamma-constraint} gives the familiar Misner--Sharp condition
\begin{equation}
R=2\Geff M
\end{equation}
on the apparent horizon.

There is also a marginally anti-trapped surface, defined by $\theta_{\rm in}=0$, at sufficiently large radius. In the asymptotic FLRW region this condition becomes $\Gamma=U$, which is satisfied at
\begin{equation}
r=\frac{2\sqrt{tt_0}}{a_0}.
\end{equation}
Its areal radius is precisely the Hubble radius,
\begin{equation}
R_{\rm H}(t)=2t.
\end{equation}

\subsection{Event horizon}
\label{app: boundary_EH}
As explained in Sec. \ref{sec_numerical_results}, because the numerical evolution cannot be extended to arbitrarily late times, the exact event horizon cannot be determined directly. We therefore construct a proxy by taking the location of the apparent horizon at the final simulation time $t=t_{\rm final}$ and integrating the corresponding outgoing radial null geodesic backwards in time. The equation integrated in this procedure is
\begin{equation}
    \frac{dr}{dt}=\frac{A}{B},
\end{equation}
which the outgoing radial null rays of \eqref{eq:MS-metric} obey. We call the resulting curve $r_{\rm EH}(t)$, and the formation time is hence defined by
\begin{equation}
r_{\rm EH}(t_{\rm EH})=0.
\end{equation}
Since the AH lies inside the black hole, this curve lies on or inside the true EH, such that $t_{\rm EH}$ is an upper bound on the formation time. However, note that this bound is not sharp since the AH is still growing at $t_{\rm final}$ (see Fig.~\ref{fig:boundary collapse}, the black hole is still accreting when the simulation ends). Both boundary horizons are computed by the class \texttt{BoundaryHorizons} of \texttt{HAdES}.

\section{Bulk horizons}
\label{app:bulk-horizons}

\subsection{Apparent horizon}
\label{app: bulk AH}

We locate the bulk apparent horizon on each constant-$t$ slice as a
spherically symmetric marginally outer trapped surface. We parametrise its
spatial cross-section by
\begin{equation}
\rho=\sigma(r).
\end{equation}
Thus the surface is spanned by the angular directions together with the
radial tangent vector $\partial_r+\sigma'(r)\partial_\rho$. A normal one-form
must therefore be of the form
\begin{equation}
l \propto dt+\beta\left(d\rho-\sigma' dr\right),
\end{equation}
where the two values of $\beta$ obtained by imposing the null condition
correspond to the ingoing and outgoing null normals.

In the ingoing Eddington--Finkelstein-type coordinates of
\eqref{fg_ansatz}, one of these roots is simply $\beta=0$; we identify the
corresponding null normal with $l_{\rm in}$. To write the second root in a
form that applies to both the leading- and first-order bulk metrics, consider
a general metric whose $(t,r,\rho)$ sector is
\begin{equation}
2A\,dt\,d\rho
+g_{tt}dt^2
+2g_{tr}dt\,dr
+g_{rr}dr^2,
\end{equation}
and whose angular part is $g_\Omega d\Omega_2^2$. The outgoing null normal
$l_{\rm out}$ is then obtained from
\begin{equation}
\beta_{\rm out}
=
-\frac{2A\,g_{rr}}
{g_{tr}^2-g_{rr}g_{tt}
 +2A\,g_{tr}\sigma'
 +A^2\sigma'^2}.
\label{eq:bulk-AH-normal}
\end{equation}

The apparent horizon is determined by requiring the outgoing expansion to
vanish. Normalising the null normals so that
$l_{\rm in}\cdot l_{\rm out}=-1$, we define
\begin{equation}
\Theta_{\rm out}
=
\left(
g^{AB}
+l_{\rm in}^A l_{\rm out}^B
+l_{\rm out}^A l_{\rm in}^B
\right)
\nabla_A l_{{\rm out},B}.
\label{eq:bulk-AH-expansion}
\end{equation}
This is the direct bulk analogue of the boundary expansion
\eqref{eq:null-expansions}. We use a capital $\Theta$ here to distinguish it from the fluid expansion $\theta$ defined in \eqref{expansion}.

Evaluating \eqref{eq:bulk-AH-expansion} on $\rho=\sigma(r)$ and imposing
$\Theta_{\rm out}=0$ gives a second-order ordinary differential equation for
$\sigma(r)$. Since the overall normalisation of $l_{\rm out}$ does not affect
the condition $\Theta_{\rm out}=0$, we choose it so that the coefficient of
$\sigma''$ is unity. The resulting equation is
\begin{equation}
\sigma''
+\mathcal C_2\,\sigma'^2
+\mathcal C_1\,\sigma'
+\mathcal C_0
=0,
\label{eq:bulk-AH-general}
\end{equation}
where
\begin{align}
\mathcal C_2
&=
\frac{\partial_\rho g_\Omega}{2g_\Omega}
-\frac{3\,\partial_\rho g_{rr}}{4g_{rr}},
\\[1mm]
\mathcal C_1
&=
\frac{\partial_r g_\Omega}{g_\Omega}
-\frac{
A\,\partial_r g_{rr}
+2g_{tr}\partial_\rho g_{rr}
-2g_{rr}\left(\partial_rA+\partial_\rho g_{tr}\right)
}{
2A\,g_{rr}
},
\\[1mm]
\mathcal C_0
&=
\frac{1}{4A^2g_\Omega g_{rr}}
\Big[
4Ag_{rr}
\left(
g_{tr}\partial_r g_\Omega
-g_{rr}\partial_t g_\Omega
\right)
-2Ag_\Omega g_{tr}\partial_r g_{rr}
\nonumber\\
&\hspace{2.5cm}
+\left(g_{rr}g_{tt}-g_{tr}^2\right)
\left(
2g_{rr}\partial_\rho g_\Omega
+g_\Omega\partial_\rho g_{rr}
\right)
\nonumber\\[2mm]
&\hspace{2.5cm}
-2Ag_\Omega g_{rr}\partial_t g_{rr}
+4Ag_\Omega g_{rr}\partial_r g_{tr}
\Big]\,.
\end{align}
All metric functions and their derivatives are evaluated at
$\rho=\sigma(r)$.

For the leading-order bulk metric \eqref{eq:bulk-leading}, this equation
simplifies considerably. Using
\begin{equation}
\frac{\partial_t B}{B}
+
2\frac{\partial_t R}{R}
=
A\theta,
\end{equation}
with $\theta$ given in \eqref{MS_gradients}, we obtain
\begin{align}
\partial_r^2\sigma
&+
\left(
\frac{\partial_rA}{A}
+\frac{2\partial_rR}{R}
+\frac{\partial_r\Gamma}{\Gamma}
-\frac{\partial_r^2R}{\partial_rR}
\right)\partial_r\sigma
-\frac{(\partial_r\sigma)^2}{2\sigma}
+\frac{3\pi^4T^4(\partial_rR)^2}{2\Gamma^2}\sigma^{-1}
\nonumber\\
&\quad
-\frac{
\partial_rR
\left(
2U\partial_rR+R\partial_rU
\right)
}{
R\Gamma^2
}\sigma^2
-\frac{3(\partial_rR)^2}{2\Gamma^2}\sigma^3
=0.
\label{eq:bulk-AH-ODE}
\end{align}
At a given boundary time $t$, the quantities
$R$, $U$, $T$, $A$, $\Gamma$ and their spatial derivatives are known from
the boundary evolution, so \eqref{eq:bulk-AH-ODE} is an ordinary
differential equation for the single unknown function $\sigma(r)$.

For the first-order metric \eqref{bulk_metric_NLO}, we instead substitute
\begin{align}
g_{tt}
&=
-A^2\rho^2
\left[
1-\left(\frac{\pi T}{\rho}\right)^4
-\frac{2\theta}{3\rho}
\right],
\\
g_{tr}
&=
\rho\,\partial_rA,
\\
g_{rr}
&=
\rho^2B^2
\left[
1+\frac{4}{3}bF(b\rho)\xi
\right],
\\
g_\Omega
&=
\rho^2R^2
\left[
1-\frac{2}{3}bF(b\rho)\xi
\right]
\end{align}
into \eqref{eq:bulk-AH-general}, together with the corresponding first
derivatives. The resulting equation also contains
$\partial_t\xi$, $\partial_tT$, $\partial_tB$, $\partial_tR$, $\partial_r^2A$ and
$F'(b\rho)$; it does not involve $\partial_t\theta$, since $g_{tt}$ enters only undifferentiated. Its explicit expression is lengthy and not particularly
illuminating, so we generate it symbolically rather than display it.

At either order we solve the resulting nonlinear boundary-value problem using a relaxation (Newton--Kantorovich) method. On each slice we discretise $\sigma$ on a uniform grid that is staggered about the axis, $r_i=(i-\frac{1}{2})\,\delta r$, extending well inside the FLRW region to $r_{\max}=160\,\ellsp$, and we approximate its radial derivatives by fourth-order centred finite differences. The two boundary conditions of Sec.~\ref{sec:capped-anchored} are imposed as $\partial_r\sigma=0$ at $r=0$ and at $r=r_{\max}$, by reflecting the grid evenly about both points, so that the value of $\sigma$ at the outer edge is not prescribed. Starting from the local estimate \eqref{eq: local_horizon}, namely the root of $\mathcal{C}_0=0$ at each $r$, we iterate Newton's method with the exact Jacobian and a backtracking line search until the residual of \eqref{eq:bulk-AH-general} is below $10^{-10}\,\ellsp^{-3}$ at every grid point, about six orders of magnitude below its largest term. For the reference run this takes between two and six iterations for $t\lesssim5500\,\ellsp$. We use $\delta r=0.1\,\ellsp$, and $\delta r=0.02\,\ellsp$ for the slices of Sec.~\ref{sec:funnels}, since varying $\delta r$ between $0.08$ and $0.01\,\ellsp$ changes the solution by less than $4\times10^{-9}$ in relative terms. Note that this procedure is the routine \texttt{apparent\_horizon} of \texttt{HAdES}, with $\delta r=0.1\,\ellsp$ and the residual tolerance quoted above as defaults. There, the order of the bulk metric is chosen when the bulk geometry is constructed.

In the homogeneous FLRW region, $\del_r \sigma = 0$ and \eqref{eq:bulk-AH-general} reduces to $\mathcal{C}_0=0$, which is \eqref{eq: local_horizon} with $\theta = 3H$. With the first-order metric its solution is $\sigma = \pi T$, the exact horizon ~\eqref{eq:toy-horizon} of the FLRW bulk solution \eqref{FLRW_NLO_check}. With the leading-order metric the horizon is displaced into the bulk,

\begin{equation}
\label{eq:LOoffset}
\frac{\pi T}{\sigma}=\left(1+\frac{2H}{\sigma}\right)^{1/4}
\simeq 1+\frac{H}{2\pi T}\,,
\end{equation}

an offset that decays as $t^{-1/2}$. This limit fixes the large-$r$ behaviour of the numerical solution and checks the solver at both orders.

\subsection{Boundary-anchored surfaces}
\label{app:bulk anchored}

The same equation \eqref{eq:bulk-AH-general} governs MOTSs that reach the conformal boundary. Here it is convenient to use $z=1/\sigma$, in terms of which it reads
\begin{equation}
z''=\frac{2z'^2}{z}+\mathcal{C}_2\,\frac{z'^2}{z^2}-\mathcal{C}_1\,z'+\mathcal{C}_0\,z^2\,,
\label{eq:z-form}
\end{equation}
with the coefficients evaluated at $\rho=1/z$. At leading order this becomes
\begin{equation}
z\,z''+P\,z\,z'+B^2\theta\,z+\frac{3}{2}B^2-\frac{3}{2}z'^2-\frac{3}{2}\pi^4T^4B^2z^4=0\,,\qquad
P\equiv\frac{\partial_rA}{A}+\frac{2\partial_rR}{R}-\frac{\partial_rB}{B}\,.
\label{eq:z-LO}
\end{equation}
Near a point $r_\star$ at which $z\to0$, the leading terms balance only if $z'(r_\star)=\pm B(r_\star)$. For surfaces whose exterior contains the boundary region $r>r_\star$, the upper sign applies and, using the leading-order bulk metric, the local solution takes the form
\begin{equation}
z=B_\star x+b_\star x^2+c_\star x^3+x^4\left(d+L_\star\log x\right)+\ldots\,,\qquad x=r-r_\star\,,
\label{eq:anchor-expansion}
\end{equation}
with $b_\star=\frac{1}{4}\left(B^2\theta+BP+3\partial_rB\right)\big|_{r_\star}$, and $c_\star$ and $L_\star$ also fixed by the background. The coefficient $d$ is free, since the order $x^4$ is resonant. Thus, neither $r_\star$ nor $d$ are fixed locally. At large $r$, linearising about the planar AH gives $\delta z\propto e^{\pm\kappa r}/r$ with $\kappa$ given by \eqref{eq:kappa}; excluding the growing mode imposes one condition and leaves a one-parameter family labelled by $r_\star$. In pure AdS, \eqref{eq:z-LO} with $A=B=1$, $R=r$, $\theta=0$ and $T=0$ is solved exactly by \eqref{eq:AdS-funnel}.

Since the growing mode amplifies errors by a factor $\exp\int\kappa\,dr$, which for the parameters of Fig.~\ref{fig:funnels} reaches $10^{93}$ between the boundary AH and the edge of the grid, shooting outward from the anchor is not viable. We therefore solve a two-point boundary-value problem, with the same relaxation method as for the capped AH. For an anchor $r_\star$, we write 
\begin{equation}
    z(r)=(r-r_\star)\,w(r)
\end{equation} 
on the interval $r_\star\leq r\leq r_\star+\ell$ and discretise $w$ on a uniform grid with fourth-order finite differences, centred in the interior and one-sided next to the two ends. At the anchor we impose $w(r_\star)=B(r_\star)$, which is the condition that \eqref{eq:z-form} be satisfied at $z=0$ with the upper sign of the slope. At the outer end we impose $z=z_{\rm cap}$, where $z_{\rm cap}(r)$ is the capped AH computed beforehand on the same slice; this excludes the growing mode. We take $\ell=\max(20\,\ellsp,10\,x_{\rm w})$ and a grid spacing $\min(0.004\,\ellsp,x_{\rm w}/100)$, where $x_{\rm w}=z_{\rm cap}(r_\star)/B(r_\star)$ is the width over which the surface rises. The interval then spans about $24$ decay lengths or more, except for anchors within $20\,\ellsp$ of the outer edge of the grid, for which it ends at the edge. The initial guess is the capped AH surface at that time slice, joined smoothly to a wall of slope $B$ that rises from the anchor. Newton's method with the exact Jacobian and a backtracking line search converges in three to seven iterations to a residual of \eqref{eq:z-form} of $10^{-7}\,\ellsp^{-1}$, which is the round-off level of $z''$; the individual terms are of order $B^2/z\sim10^2$--$10^3\,\ellsp^{-1}$. This procedure is the routine \texttt{anchored\_horizon} of \texttt{HAdES}, with the values quoted here as defaults. It converges for every anchor on the slices used in Sec.~\ref{sec:funnels}. Close to the end of the run, $t\gtrsim5800\,\ellsp$, the fields deep inside the boundary trapped region become too steep and it fails for anchors well inside the boundary AH. As a check, integrating \eqref{eq:z-form} inward from the capped AH, the direction in which the growing mode decays, reaches the boundary at some $r_\star$ with $z'/B=1$ to ten digits, and reproduces the surface relaxed for that anchor to $3\times10^{-5}\,\ellsp$.

\subsection{Event horizon}
\label{app:bulk EH}

We first describe how we locate the restricted bulk EH defined in Sec.~\ref{sec:black-funnel} by tracing future-directed null geodesics of the first-order bulk metric \eqref{bulk_metric_NLO} and, for comparison, of its leading-order truncation \eqref{eq:bulk-leading}. A bulk point lies outside the EH if at least one such geodesic from it reaches the conformal boundary outside the boundary EH; by spherical symmetry it is sufficient to consider geodesics at fixed angles.

We integrate Hamilton's equations for $H=\frac{1}{2}g^{AB}p_Ap_B$ with the boundary time $t$ as parameter. Both metrics have $g_{\rho\rho}=g_{r\rho}=0$, so the null constraint $H=0$ is linear in $p_t$ and determines it uniquely. The state then reduces to
\begin{equation}
\left(r,\,\rho,\,\frac{p_r}{p_\rho}\right),
\qquad
\frac{p_r}{p_\rho}=\frac{g_{rr}\,\dot r+g_{tr}}{A}\,,
\end{equation}
the ray is null at every step, and each value of the coordinate velocity $\dot r=dr/dt$ labels exactly one future-directed null direction. The only radial null direction not covered by this parametrisation is that of the ingoing null generators of the constant-$t$ slices, which move away from the boundary. We use an adaptive fifth-order Runge--Kutta method (Dormand--Prince) with relative tolerance $10^{-8}$ and absolute tolerance $10^{-10}$. The boundary fields $A$, $B$, $R$, $\varepsilon$, $\theta$, $\xi$ and $\partial_rA/A$ are represented by cubic splines in $(t,r)$ on the grid of stored snapshots. All metric derivatives are computed consistently from these
splines, thereby preserving the Hamiltonian structure of the geodesic equations. This matters for the rays that skim the horizon, which amplify any inconsistency between the metric and its derivatives exponentially.

A ray is followed until one of four things happens: it reaches $z=10^{-6}\,\ellsp$, which represents the conformal boundary, at a point $(t_b,r_b)$ outside the boundary black hole, where $t_b<t_{\rm EH}(r_b)$ and $t_{\rm EH}(r)$ is the boundary EH of App.~\ref{app:boundary-horizons}; it reaches $z=10^{-6}\,\ellsp$ inside the boundary black hole, $t_b>t_{\rm EH}(r_b)$ \footnote{Note that the bulk EH changes by less than $10^{-4}$ in relative terms, which is the accuracy to which we locate $z_{\rm EH}$ at each $(t,r)$ (see below), when the rays are stopped at $z=10^{-8}\,\ellsp$ instead of $10^{-6}\,\ellsp$. Thus, the threshold value used is small enough. Stopping them at $10^{-4}\,\ellsp$ changes the bulk EH only at radii within $0.002\,\ellsp$ of the boundary EH, by less than $1\%$ where $z_{\rm EH}>0.03\,\ellsp$ and by a factor of order one where $z_{\rm EH}<0.003\,\ellsp$.}; it falls deeper than $z=500\,\ellsp$ ($2000$--$3000\,\ellsp$ in the runs of Sec.~\ref{sec:droplets}, whose horizons lie deeper); or the boundary data end, which occurs at $t_{\rm final}\simeq5882\,\ellsp$ and $r = 160\,\ellsp$ for the reference run. Note that rays may cross $r=0$. For the purposes of our numerical classification, we regard
the ray as escaping in the first case and as trapped in the other three.

\begin{figure}[!tb]
\begin{center}
\includegraphics[width=0.7\columnwidth]{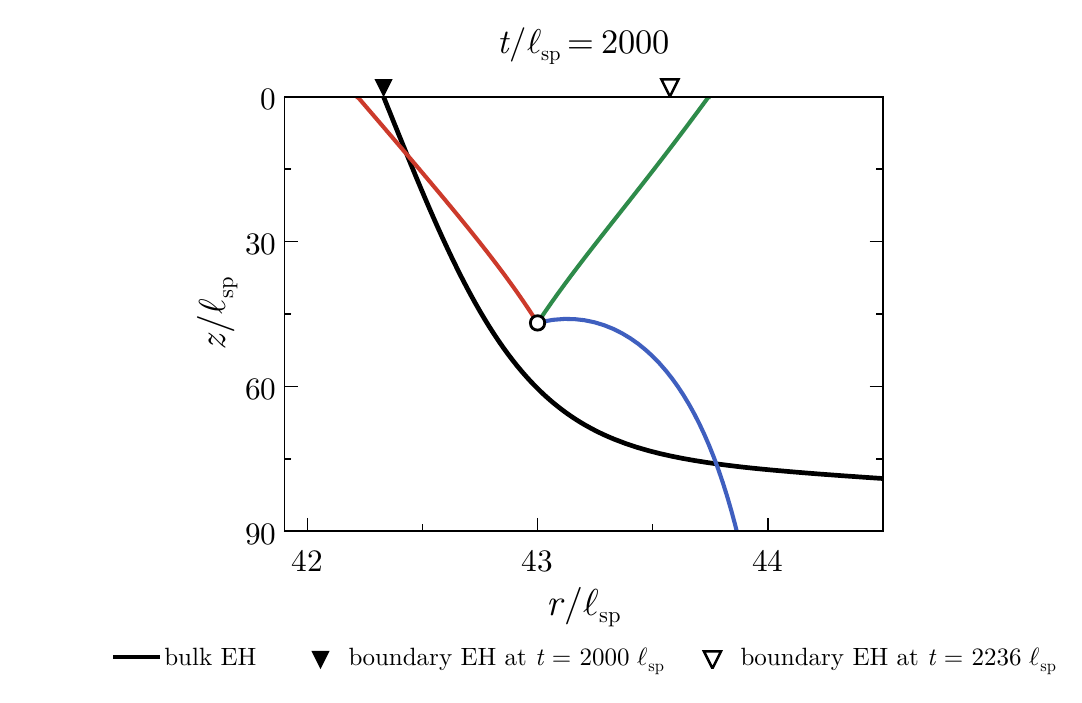}
\caption{\small
Three of the 61 rays of the first step, traced from the bulk point $(t,r,z)=(2000,43,46.8)\,\ellsp$ of the reference run (white dot), with $\dot r=-0.5$ (red), $0.5$ (green) and $0.8$ (blue) in units of $A/B$. Since the red ray reaches the boundary inside the boundary black hole and the blue ray falls deeper than $z=500\,\ellsp$, both are trapped. The green ray reaches the boundary at $t=2236\,\ellsp$, outside the boundary EH at that time, and therefore escapes. Hence, the point is classified as lying outside the bulk EH.
}
\label{fig:bulk-EH-search}
\end{center}
\end{figure}

A bulk point $(t,r,z)$ lies outside the EH if the ray escapes for at least one value of $\dot r$, and we look for such a value in three steps. In the first step we trace 61 rays with equally spaced values of $\dot r$ in the interval $-3A/B\leq\dot r\leq3A/B$, that is, $0.1\,A/B$ apart, where $A/B$ is the radial coordinate speed of light on the boundary at $(t,r)$. Up to first-order corrections, rays with $|\dot r|>A/B$ start by moving away from the boundary. Three of these rays are shown in Fig.~\ref{fig:bulk-EH-search}. We have checked that widening the interval up to tenfold, $|\dot r|\leq30A/B$, does not change the results discussed here. If the ray that remains in the bulk for the longest time is the first or the last of the 61 traced, the interval is extended by $3A/B$ on each side and the same number of rays are traced again. If one of the rays escapes, then the point lies outside the EH. If none does, the values of $\dot r$ for which the ray escapes, if there are any, form an interval narrower than $0.1\,A/B$ that lies between two of the values tried. The next two steps look for this interval in the two places where it can be.

For a bulk point close to the boundary black hole, the values of $\dot r$ for which the ray escapes are flanked by two different kinds of trapped rays: on one side the ray reaches the boundary inside the boundary black hole, and on the other it falls deeper than $z=500\,\ellsp$, such as for the red and blue rays of Fig.~\ref{fig:bulk-EH-search}, whose values of $\dot r$ lie on either side of that of the green ray. The second step therefore applies to every pair of consecutive values of $\dot r$, among the 61, whose rays end in these two different ways, since an escaping ray may be found between them. Here, we trace nine further rays with equally spaced values of $\dot r$ between those of the pair. If none of them escapes, two consecutive rays among these eleven again end in the two possible different ways, with values of $\dot r$ now $0.01\,A/B$ apart, and we repeat the operation on them. The procedure is performed four times in total, after which the rays traced are $10^{-5}A/B$ apart.

For a bulk point far from the boundary black hole, the values of $\dot r$ for which the ray escapes are flanked on both sides by rays that fall deeper than $z=500\,\ellsp$, and among these the ones that remain in the bulk longest are those whose $\dot r$ is closest to the escaping values. The third step therefore applies to every value of $\dot r$, among the 61, whose ray remains in the bulk for a longer time than the rays of the two adjacent values, since an escaping ray may be found next to it; if there are more than three such values, we take the three whose rays remain longest. Once again, we trace nine further rays with equally spaced values of $\dot r$ between the two adjacent values. If none of them escapes, we take the one that remains in the bulk longest together with its two adjacent values, and repeat the operation. This is performed up to six times in total, after which the rays traced are $6\times10^{-6}A/B$ apart. These second and third steps described here are both carried out for every bulk point, whether or not it is close to the boundary black hole. Overall, a point in the bulk is classified as lying inside the bulk EH if no ray has escaped at the end of the three steps.

To locate the EH at fixed $(t,r)$ we start from a point that lies outside it, at $z=2\times10^{-6}\,\ellsp$ which is twice the depth at which rays are stopped, and one that lies inside it at $z=2.5/\pi T$ (or deeper if necessary). We classify the point halfway between them, which replaces the one of the two that has the same classification, and repeat until the two depths differ by less than $10^{-4}$ in relative terms. At the end of the procedure, $z_{\rm EH}$ is defined as their midpoint. If the point at $z=2\times10^{-6}\,\ellsp$ already lies inside the EH, we take the EH to have reached the boundary at that $(t,r)$. With this choice the bulk EH reaches the boundary within $2\times10^{-3}\,\ellsp$ in $t$ and $10^{-4}\,\ellsp$ in $r$ of the boundary EH. Repeating the procedure over $r$ and interpolating yields the profiles shown in the main text.

The interval of values of $\dot r$ for which the ray escapes shrinks to zero width as $z$ approaches $z_{\rm EH}$, in proportion to $z_{\rm EH}-z$. At $z=(1-10^{-4})\,z_{\rm EH}$, the closest that the procedure above comes to the EH, its width is between $3\times10^{-5}$ and $4\times10^{-4}A/B$, depending on the bulk point, which is at least three times the final separation between the rays traced. Accordingly, $z_{\rm EH}$ changes by less than $3\times10^{-5}$ in relative terms when the second and third steps are continued until the rays are $10^{-9}A/B$ apart, when the tolerances of the integrator are divided by a hundred, or when rays are followed down to $z=2000\,\ellsp$ instead of $500\,\ellsp$. It changes by at most $6\times10^{-4}$ when the grid spacing of the boundary simulation is halved or doubled, or when only every second radial grid point of the snapshots is used to build the splines.

The finite duration of the boundary simulation introduces two sources of uncertainty in the determination of the restricted bulk EH, which affect its location in opposite directions. First, a ray that is still in the bulk at $t_{\rm final}$ is classified as trapped, even though it is unknown whether it may have escaped at a later time, $t>t_{\rm final}$. Hence, this leads to an underestimate of
$z_{\rm EH}$ at sufficiently late times. In the asymptotic region this error can be measured directly, since the exact value $z_{\rm EH}=1/\pi T$ is known. There, the EH is found to be shallower than its expected value by $5\times10^{-4}$ in relative terms at $t=5000\,\ellsp$, while for  $t\leq4800\,\ellsp$ it is by less than $10^{-4}$, the accuracy to which we locate $z_{\rm EH}$. Second, the boundary EH that determines whether a ray escapes is the proxy of App.~\ref{app:boundary-horizons}, which lies on or inside the true boundary EH. Since the bulk EH reaches the boundary on whichever curve is used for this purpose, the portion of the bulk EH close to the boundary EH inherits the uncertainty in the location of this proxy, which leads to an overestimate of $z_{\rm EH}$ there.

To illustrate the magnitude of the latter effect, it can be checked that had the boundary simulation been terminated at $t=5800\,\ellsp$, the resulting bulk EH would have reached the boundary at $t=176.2\,\ellsp$ instead of $174.4\,\ellsp$. At $t=2000\,\ellsp$ and at a radial coordinate distance of $1\,\ellsp$ from the boundary EH, the value of $z_{\rm EH}$ would have thus increased by approximately $0.5\%$, whereas in the homogeneous region it would have remained unchanged within our numerical accuracy. These numbers illustrate how the bulk EH responds to a displacement of the boundary proxy, but they do not constitute a bound on its error, since the boundary AH is still growing at $t_{\rm final}$.

When it comes to the unrestricted EH, we locate it using the same numerical procedure with the defining difference that here a ray reaching $z=10^{-6}\,\ellsp$ is classified as escaping, irrespective of whether it reaches the boundary inside or outside the boundary black hole. Thus, the determination of the unrestricted EH is still subject to the first source of uncertainty discussed above, associated with the finite time available to determine the fate of the null geodesics, but not to the second, associated with the approximate location of the boundary EH.

In the homogeneous region the EH of the first-order metric lies at $z=1/\pi T$, the exact FLRW value, to one part in $10^4$, and agrees with the AH to the same accuracy. However, at leading order it lies deeper by about $8\%$ at $t=50\,\ellsp$ and $1\%$ at $t=3000\,\ellsp$, and differs from the AH at second order in $H/\pi T$ by $5\times10^{-3}$ and $10^{-4}$ at those times. The procedure described here is the routine \texttt{event\_horizon} of \texttt{HAdES}, with the values quoted as defaults.

\section{Leading area-law divergences of the restricted EH and the HRT surface}
\label{app:leading-divergences}
In this appendix we establish the equality of the leading ultraviolet divergences of the areas of a spatial cross-section of the restricted bulk EH and of the HRT surface anchored on the same cross-section of the boundary EH.

Let $F(z,x^\mu)=0$ be a local description of the restricted bulk EH in Fefferman--Graham coordinates near the conformal boundary. Assuming that the horizon is smooth in the conformally completed geometry, its null character implies, at $z=0$,
\begin{equation}
(\partial_z F)^2
+
g^{\mu\nu}\partial_\mu F\,\partial_\nu F
=0\,.
\end{equation}
Since $F(0,x^\mu)=0$ describes the boundary EH, which is itself null, the second term vanishes. It follows that
\begin{equation}
\left.\partial_zF\right|_{z=0}=0\,.
\end{equation}
Thus the tangent space to the restricted bulk EH at the boundary contains the holographic radial direction $\partial_z$ as well as the null generator $k$ of the boundary EH.

A spatial cross-section of the bulk EH anchored on a given cross-section of the boundary EH need not approach the boundary orthogonally. Rather, its radial tangent vector at the boundary can be written, up to components tangent to the anchor sphere, as $v=\partial_z+\alpha k$, where $\alpha$ depends on the choice of bulk slicing. However, since $k$ is null and orthogonal to both $\partial_z$ and the anchor sphere in the conformally rescaled metric, the leading induced area element is independent of $\alpha$. Consequently,
\begin{equation}
dA_3^{\rm EH}
\simeq\frac{L^3}{z^3}\,dz\,dA_2\,.
\end{equation}
This coincides with the leading area element of the HRT surface, which approaches the conformal boundary orthogonally by virtue of its extremality. Integrating both area elements with the same ultraviolet cutoff therefore yields \eqref{eq:EH-HRT-divergence}.

\section{Self-consistent FLRW universe and its hydrodynamic limit}
\label{app:toy}
In this appendix we consider a homogeneous example in which the logic of
the construction used in the main text can be followed analytically.
The exact holographic description of cosmological evolution with a
dynamical FLRW boundary metric was developed in
\cite{Apostolopoulos:2008ru}. Here we revisit this construction in
coordinates adapted to our purposes, with particular emphasis on its
hydrodynamic limit. The starting point is an exact bulk solution whose
boundary metric is FLRW and whose holographic stress tensor is known
explicitly. We then impose the 4D Einstein equations on this boundary
metric, thereby obtaining a fully self-consistent boundary--bulk
solution. At late times, the exact holographic stress tensor approaches
that of an ideal conformal fluid. This allows us to compare the exact
solution with the approximate procedure used in the main text: evolve
the boundary using Einstein--ideal-fluid dynamics and subsequently
reconstruct the bulk using fluid/gravity.

Consider the spatially flat FLRW boundary metric
\begin{equation}
ds_{(4)}^2
=
-dt^2+a(t)^2d\vec x^{\,2}.
\label{eq:toy-FLRW}
\end{equation}
For an arbitrary scale factor $a(t)$, an asymptotically AdS$_5$ bulk
geometry inducing this metric at the boundary is \cite{Apostolopoulos:2008ru}
\begin{equation}
ds^2
=
-\left[
\frac{\rho^2}{L^2}
-\frac{2\dot a}{a}\rho
-\frac{L^6\pi^4T_0^4}{a^4\rho^2}
\right]dt^2
+
2\,dt\,d\rho
+
\frac{\rho^2}{L^2}a^2d\vec x^{\,2},
\label{eq:toy-bulk}
\end{equation}
where $T_0$ is a positive constant.

The origin of \eqref{eq:toy-bulk} is particularly simple. Starting from
the AdS$_5$--Schwarzschild black brane
\begin{equation}
ds^2
=
-\left(
\frac{\mathcal R^2}{L^2}
-\frac{L^6\pi^4T_0^4}{\mathcal R^2}
\right)d\mathcal T^2
+
2\,d\mathcal T\,d\mathcal R
+
\frac{\mathcal R^2}{L^2}d\vec x^{\,2},
\label{eq:Schwarzschild-brane}
\end{equation}
and performing the coordinate transformation
\begin{equation}
d\mathcal T=\frac{dt}{a(t)},
\qquad
\mathcal R=a(t)\rho,
\label{eq:toy-coordinate-transform}
\end{equation}
one obtains \eqref{eq:toy-bulk}. Thus \eqref{eq:toy-bulk} is simply the
AdS$_5$--Schwarzschild geometry written in coordinates adapted to an
expanding FLRW boundary.

This observation immediately determines its causal structure. The
Schwarzschild horizon at $\mathcal R=L^2\pi T_0$ becomes
\begin{equation}
\rho=\rho_h(t)
\equiv
\frac{L^2\pi T_0}{a(t)}
=
L^2\pi T(t),
\qquad
T(t)\equiv\frac{T_0}{a(t)}.
\label{eq:toy-horizon}
\end{equation}
Thus the recession of the bulk horizon in the FLRW coordinates is simply
the gravitational counterpart of the cosmological redshift
$T\propto a^{-1}$.

Holographic renormalisation gives a homogeneous and isotropic stress tensor,
which we write using the same convention as in the main text,
\begin{equation}
\langle T^\mu_{\ \nu}\rangle
=
N^2\,\diag(-\varepsilon,P,P,P).
\label{eq:toy-stress}
\end{equation}
In the holographic renormalisation scheme of Ref.~\cite{Apostolopoulos:2008ru}, the rescaled energy density and pressure are 
\begin{subequations}
\label{eq:toy-energy-pressure}
\begin{align}
\varepsilon
&=
\frac{3\pi^2}{8}T^4
+
\frac{3}{32\pi^2}H^4,
\label{eq:toy-energy}
\\[2mm]
P
&=
\frac{\pi^2}{8}T^4
-
\frac{1}{32\pi^2}
\left(
3H^4+4H^2\dot H
\right),
\label{eq:toy-pressure}
\end{align}
\end{subequations}
where
\begin{equation}
H\equiv\frac{\dot a}{a},
\qquad
T=\frac{T_0}{a}.
\end{equation}
The first terms in \eqref{eq:toy-energy-pressure} are precisely those of
the ideal conformal fluid used in the main text, whereas the remaining
terms are higher-derivative curvature contributions.

In particular, the exact stress tensor is not traceless:
\begin{equation}
\langle T^\mu_{\ \mu}\rangle
=
-\frac{3N^2}{8\pi^2}
H^2\left(H^2+\dot H\right),
\label{eq:toy-anomaly}
\end{equation}
as a consequence of the 4D conformal anomaly. Notice that
this contribution is fourth order in derivatives and is therefore beyond
the order retained in the hydrodynamic approximation of the main text.

For $a=1$, one has $H=0$ and the solution reduces to the ordinary thermal
black brane in flat space. In this limit,
\begin{equation}
\varepsilon
=
\frac{3\pi^2}{8}T_0^4,
\qquad
s_{\rm th}
=
\frac{4\varepsilon}{3T_0}
=
\frac{\pi^2}{2}T_0^3,
\label{eq:toy-entropy-equilibrium}
\end{equation}
in agreement with the conventions of Sec.~\ref{sec:boundary-collapse} and
with the Bekenstein--Hawking formula using
$G_5=\pi L^3/(2N^2)$.

We now impose the additional requirement that the boundary geometry itself
be dynamical and satisfy the 4D Einstein equations sourced
by \eqref{eq:toy-stress}. This is the step that makes the solution
self-consistent in the sense relevant for this work. Since the geometry
and the stress tensor are homogeneous and isotropic, the only independent
Einstein equation may be taken to be the Friedmann constraint,
\begin{equation}
H^2
=
\frac{8\pi\Geff}{3}\,\varepsilon.
\label{eq:toy-Friedmann}
\end{equation}
Substituting \eqref{eq:toy-energy} gives
\begin{equation}
H^2
=
\frac{\Geff}{4\pi}
\left(
4\pi^4T^4+H^4
\right).
\label{eq:toy-Hamiltonian-H}
\end{equation}
Using $T=T_0/a$, this can equivalently be written as
\begin{equation}
a^2\dot a^2
-
\frac{\Geff}{4\pi}
\left(
4\pi^4T_0^4+\dot a^4
\right)
=
0.
\label{eq:toy-Hamiltonian}
\end{equation}
This equation determines the scale factor of the fully
self-consistent solution. Throughout this appendix we consider
the branch that reduces continuously to the standard
radiation-dominated FLRW solution in the low-curvature limit.

The connection with ideal hydrodynamics becomes transparent at late times.
As the Universe expands,
\begin{equation}
\frac{H}{T}\rightarrow0 \,,
\end{equation}
so the curvature contribution proportional to $H^4$ in
\eqref{eq:toy-energy} becomes parametrically small compared with the
thermal contribution proportional to $T^4$. Solving
\eqref{eq:toy-Hamiltonian} at large $t$ gives
\begin{equation}
a(t)
=
\sqrt{2}\,\pi^{3/4}T_0\,\Geff^{1/4}t^{1/2}
\left[
1
-\frac{\Geff}{64\pi t^2}
-\frac{25\Geff^2}{24576\pi^2t^4}
+\cdots
\right],
\label{eq:toy-a-late}
\end{equation}
where the freedom to shift the origin of $t$ has been used to eliminate
the corresponding integration constant. The associated energy density and
pressure are
\begin{subequations}
\label{eq:toy-epsilon-P}
\begin{align}
\varepsilon(t)
&=
\frac{3}{32\pi\Geff t^2}
\left[
1+\frac{\Geff}{8\pi t^2}+\cdots
\right],
\label{eq:toy-epsilon-P-a}
\\[2mm]
P(t)
&=
\frac{\varepsilon(t)}{3}
\left[
1+\mathcal{O}\left(\frac{\Geff}{t^2}\right)
\right].
\label{eq:toy-epsilon-P-b}
\end{align}
\end{subequations}
Thus, at late times the exact holographic matter approaches conformal
radiation, and the self-consistent geometry approaches the standard
radiation-dominated FLRW solution.

It is instructive to recover the same leading behaviour directly from the
ideal-fluid approximation used in the main text. For an ideal conformal
fluid, stress-tensor conservation gives
\begin{equation}
\dot\varepsilon+4H\varepsilon=0,
\end{equation}
and therefore
\begin{equation}
\varepsilon=\frac{\varepsilon_0}{a^4}.
\end{equation}
For the normalisation appropriate to the present solution,
\begin{equation}
\varepsilon_0
=
\frac{3\pi^2}{8}T_0^4.
\end{equation}
The Friedmann equation then becomes
\begin{equation}
a^2\dot a^2
-
\frac{8\pi\Geff}{3}\varepsilon_0
=
0.
\label{eq:toy-radiation-Hamiltonian}
\end{equation}
Its expanding solution coincides with the leading term of
\eqref{eq:toy-a-late}. Thus the Einstein--ideal-fluid evolution used in
the main text reproduces the leading late-time boundary dynamics of the
fully self-consistent holographic solution. The subleading terms in
\eqref{eq:toy-a-late} quantify corrections that are absent in the
ideal-fluid truncation.

The entropy provides a second useful comparison. The area of the exact
bulk EH gives
\begin{align}
S
&=
\Vol(\mathbb{R}^3)
\frac{a(t)^3\rho_h(t)^3}{4L^3G_5}
\nonumber\\
&=
\Vol(\mathbb{R}^3)
\frac{L^3\pi^3T_0^3}{4G_5}
\nonumber\\
&=
N^2\Vol(\mathbb{R}^3)
\frac{\pi^2}{2}T_0^3,
\label{eq:toy-total-entropy}
\end{align}
where in the last equality we used $G_5=\pi L^3/(2N^2)$. The total
entropy is therefore exactly constant, as expected.

Dividing by the proper boundary volume and factoring out $N^2$, as in
Sec.~\ref{sec:entropy}, gives the exact entropy density
\begin{equation}
s_{\rm exact}(t)
=
\frac{\pi^2}{2}
\left(
\frac{T_0}{a(t)}
\right)^3.
\label{eq:toy-exact-entropy-density}
\end{equation}
Using \eqref{eq:toy-a-late}, its late-time expansion is
\begin{equation}
s_{\rm exact}(t)
=
\frac{1}{
2^{5/2}\pi^{1/4}\Geff^{3/4}t^{3/2}
}
\left[
1+\frac{3\Geff}{64\pi t^2}+\cdots
\right].
\label{eq:toy-entropy-late-a}
\end{equation}
By contrast, the ideal-fluid solution gives
\begin{equation}
s_{\rm ideal}(t)
=
\frac{1}{
2^{5/2}\pi^{1/4}\Geff^{3/4}t^{3/2}
},
\label{eq:toy-entropy-late-b}
\end{equation}
so the two agree at leading order at late times, consistently with the
entropy analysis of Sec.~\ref{sec:entropy}.

Finally, we can use this solution to test the bulk reconstruction itself.
If the boundary is first evolved with the Einstein--ideal-fluid equations
and the bulk is then reconstructed at leading order in fluid/gravity, the
resulting EH is
\begin{equation}
\rho_h^{(0)}(t)
=
\frac{L^2\pi^{1/4}}
{\sqrt{2}\,\Geff^{1/4}t^{1/2}}
\left[
1
-
\frac{\Geff^{1/4}}
{2\sqrt{2}\,\pi^{1/4}t^{1/2}}
+\cdots
\right],
\label{eq:toy-ideal-horizon}
\end{equation}
whose leading term agrees with the exact horizon
\eqref{eq:toy-horizon} at late times.

The comparison becomes even sharper when the bulk is reconstructed through
first order, as in the main text. For a homogeneous conformal FLRW flow,
the acceleration and shear vanish, and the only first-order correction is
the Weyl-connection term associated with the expansion. As shown in
Sec.~\ref{sec: fluid-gravity construction}, including this term gives
precisely the bulk metric \eqref{eq:toy-bulk} for a prescribed scale factor
$a(t)$ and temperature $T=T_0/a$. In particular, the horizon lies exactly at
\begin{equation}
\rho_h=L^2\pi T.
\end{equation}
Thus, in this homogeneous example, the first-order fluid/gravity
reconstruction itself introduces no additional approximation. The
difference between the approximate construction used in the main text and
the fully self-consistent solution arises from replacing the exact boundary
dynamics \eqref{eq:toy-Hamiltonian} by its ideal-fluid limit
\eqref{eq:toy-radiation-Hamiltonian}.

This toy model therefore provides an analytic benchmark for the strategy
used in the main text. It shows explicitly that, when the hydrodynamic
gradient expansion is controlled, the Einstein--ideal-fluid evolution
reproduces the leading boundary dynamics, the fluid/gravity construction
reconstructs the corresponding bulk geometry, and the horizon area
reproduces the boundary thermodynamic entropy.

\end{appendix}

\bibliography{biblio/biblio}
\bibliographystyle{bibstyl}

\end{document}